%% file: main.tex
\pdfoutput=1
\documentclass[a4paper,11pt]{article}
\usepackage{jheppub}
\usepackage{commath}
\usepackage{url}
\usepackage[font=small,labelfont=bf]{caption}
\usepackage{subcaption}
\usepackage{siunitx}
\usepackage{braket}
\usepackage{booktabs}
\usepackage{multirow}
\usepackage{array}
\usepackage{tabularx}
\usepackage{longtable}
\usepackage{cleveref}
\usepackage{xcolor}

\crefname{figure}{figure}{figures}\Crefname{figure}{Figure}{Figures}
\crefname{table}{table}{tables}\Crefname{table}{Table}{Tables}
\crefname{section}{section}{sections}\Crefname{section}{Section}{Sections}
\crefname{subsection}{section}{sections}\Crefname{subsection}{Section}{Sections}
\crefname{subsubsection}{section}{sections}\Crefname{subsubsection}{Section}{Sections}
\crefname{appendix}{appendix}{appendices}\Crefname{appendix}{Appendix}{Appendices}
\crefname{subappendix}{appendix}{appendices}\Crefname{subappendix}{Appendix}{Appendices}
\crefname{appendixsec}{appendix}{appendices}\Crefname{appendixsec}{Appendix}{Appendices}
\crefname{equation}{\mbox{eq.}}{\mbox{eqs.}}\Crefname{equation}{Equation}{Equations}
\crefname{enumi}{item}{items}\Crefname{enumi}{Item}{Items}
\crefformat{equation}{eq.~(#2#1#3)}\crefrangeformat{equation}{eqs.~(#3#1#4)--(#5#2#6)}
\crefmultiformat{equation}{eqs.~(#2#1#3)}{ and~(#2#1#3)}{, (#2#1#3)}{ and~(#2#1#3)}
\usepackage[section]{placeins}

\usepackage{orcidlink}

\newif\ifnotes \notesfalse
\definecolor{notecolor}{rgb}{0.80,0.33,0.0}

\newcommand{\sv}{\ensuremath{\braket{\sigma v}}}
\newcommand{\svfo}{\ensuremath{\braket{\sigma v}_{\rm f.o.}}}
\newcommand{\svz}{\ensuremath{\braket{\sigma_0 v}}}
\newcommand{\Tcrit}{\ensuremath{T_{95}}}
\newcommand{\dlnL}{\ensuremath{\Delta\ln\mathcal{L}}}
\newcommand{\kms}{\ensuremath{\,\mathrm{km\,s^{-1}}}}
\newcommand{\cmcs}{\ensuremath{\,\mathrm{cm^{3}\,s^{-1}}}}
\newcommand{\vR}{\ensuremath{v_R}}
\newcommand{\rhosq}{\ensuremath{\rho^2}}
\newcommand{\SgrA}{Sgr~A$^*$}
\newcommand{\giem}{\textup{\texttt{gll\_iem\_v07}}}

\title{\boldmath Galactic Center constraints disfavor resonant annihilation as the origin of the 20\,GeV halo excess}

\author[a,b]{Bea Noether\,\orcidlink{0000-0002-2947-3210}}\emailAdd{bea\_noether@berkeley.edu}

\affiliation[a]{Leinweber Institute for Theoretical Physics, University of California, Berkeley, CA 94720, USA}
\affiliation[b]{Ernest Orlando Lawrence Berkeley National Laboratory, Berkeley, CA 94720, USA}

\abstract{A narrow resonance above threshold has been proposed to reconcile the annihilation rate implied by the 20\,GeV Fermi-LAT halo excess with freeze-out and dwarf-galaxy limits. I test whether such models survive the Galactic Center. Resonant models are fitted to the halo excess using the dark-matter kinematics of FIRE-2 Milky Way analogs and of analytic halos in baryonic potentials, and each accepted model is confronted, with its signal fixed, with Fermi-LAT data from the Galactic Center under 75 descriptions of the emission there, built on three interstellar-emission models. For the resonance velocities the halo fit accepts, baryons keep the inner halo hot enough that the predicted signal is within a factor of about two of that of velocity-independent annihilation. Analytic halos are excluded at 95\% confidence in all but two of the 45 fits that use the $40^\circ\times40^\circ$ region, whether the signal spectrum is that of the fitted annihilation channel, the measured halo spectrum, or the measured spectrum lowered by one standard deviation. FIRE-2 halos are excluded in all but three of these fits when the signal has the measured halo spectrum. Lowering that spectrum by one standard deviation removes the exclusion in ten more, all of which keep the Galactic plane and include stellar-bulge templates. Halos without baryons, whose cold centers switch the resonance off, largely escape the test.}

\input{sections/numbers_s2}

\input{sections/numbers_prediction}
\input{sections/numbers_s3}
\input{sections/numbers_s4}
\input{sections/numbers_gcresid}
\input{sections/numbers_s5}

\input{sections/numbers_overlap}
\input{sections/numbers_app_model}
\input{sections/numbers_app_halo}
\input{sections/numbers_app_gc}

\input{sections/numbers_app_calib}

\input{sections/numbers_app_verdicts}

\input{sections/numbers_app_further}

\input{sections/numbers_app_acceptance}

\input{sections/numbers_app_validation}
\input{sections/numbers_dec}

\newcommand{\asword}[1]{\ifcase\numexpr#1\relax zero\or one\or two\or three\or four\or five\or six\or seven\or eight\or nine\or ten\else#1\fi}
\newcommand{\Asword}[1]{\ifcase\numexpr#1\relax Zero\or One\or Two\or Three\or Four\or Five\or Six\or Seven\or Eight\or Nine\or Ten\else#1\fi}
\begin{document}
\maketitle
\flushbottom

\input{sections/s1_introduction}
\input{sections/s2_model}
\input{sections/s3_halo}
\input{sections/s4_gctest}

\input{sections/s5_results}
\input{sections/s6_discussion}
\input{sections/s7_conclusions}

\acknowledgments
I thank Hitoshi Murayama and Risshin Okabe for their contributions to an earlier version of this work. I also thank Kailash Raman, Eve Schoen, and Nicholas L. Rodd for helpful discussions and comments. This research used the Savio computational cluster resource provided by the Berkeley Research Computing program at the University of California, Berkeley. B.N. is supported by the NSF grant PHY-2515115 and the UC Dissertation-Year Fellowship. Parts of this work were prepared with the assistance of the AI system Claude under the author's direction; all results were checked against the analysis outputs, and the author takes full responsibility for the content.

\appendix
\crefalias{section}{appendix}\crefalias{subsection}{subappendix}
\input{sections/appendix}

\bibliographystyle{JHEP}
\bibliography{refs}

\end{document}

%% file: sections/numbers_s2.tex
\newcommand{\SAfracmaxBAR}{9\times10^{-6}}

\newcommand{\SAfracmedBAR}{10^{-6}}
\newcommand{\SQfoldplane}{0.5}
\newcommand{\SQmaxANA}{2.20}
\newcommand{\SQmaxANAmask}{1.20}

\newcommand{\SQmaxANAplane}{1.06}

\newcommand{\SQmaxFIRE}{1.09}
\newcommand{\SQmedANA}{0.99}
\newcommand{\SQmedDMO}{0.14}

\newcommand{\SQminANA}{0.89}
\newcommand{\SQminDMO}{0.05}
\newcommand{\SQminFIRE}{0.66}
\newcommand{\Sdwarfwatcut}{8\times10^{-4}}
\newcommand{\Sdwarfwbelow}{3}

\newcommand{\SgammaaccmaxANA}{1.2}
\newcommand{\Sgstat}{1/2}

\newcommand{\SnaccANA}{125}
\newcommand{\SnaccDMO}{264}
\newcommand{\SnaccFIRE}{62}
\newcommand{\Snpairs}{3{,}657}
\newcommand{\SnprofANA}{14}

\newcommand{\SnprofFIRE}{12}

\newcommand{\SnprofaccDMO}{7}
\newcommand{\SnprofaccFIRE}{4}
\newcommand{\Snprofiles}{33}
\newcommand{\Srmindeg}{2.3^\circ\text{--}2.9^\circ}
\newcommand{\Srminrange}{0.32--0.40}

\newcommand{\SsigratANA}{0.78--1.10}
\newcommand{\SsigratDMO}{0.64--0.78}
\newcommand{\SsigratFIRE}{1.00--1.36}
\newcommand{\SsigratmaxBAR}{1.36}
\newcommand{\SvRaccmaxANA}{263}
\newcommand{\SvRaccmaxDMO}{526}
\newcommand{\SvRaccmaxFIRE}{273}

\newcommand{\SvRaccminDMO}{132}

\newcommand{\SvRpeakfactor}{0.82}
\newcommand{\SwidthmaxBAR}{10^{-4}}
\newcommand{\SwidthmaxDMO}{0.47}

%% file: sections/numbers_prediction.tex
\newcommand{\SPIfiveREF}{1.88}
\newcommand{\SPIfivemaxANA}{4.44}

\newcommand{\SPIfivemaxFIRE}{3.21}

\newcommand{\SPIfiveminANA}{1.55}

\newcommand{\SPIfiveminFIRE}{1.04}
\newcommand{\SPnfitANA}{324}

\newcommand{\SPnfitFIRE}{258}
\newcommand{\SPnonresboxmax}{24}
\newcommand{\SPnonresboxmed}{3}

\newcommand{\SPsenstenmax}{0.5}

\newcommand{\SPsphratioabove}{0.42}
\newcommand{\SPsphratiogalprop}{0.62}
\newcommand{\SPsphratiogiem}{0.14}
\newcommand{\SPsphratiomax}{0.66}
\newcommand{\SPsphratioring}{0.66}

%% file: sections/numbers_s3.tex
\newcommand{\SHRbenchdiff}{0.04}

\newcommand{\SHRmidmax}{1.3}
\newcommand{\SHRmidmin}{1.0}
\newcommand{\SHanchaboveEhi}{28.1}
\newcommand{\SHanchaboveElo}{5.00}
\newcommand{\SHanchlastmax}{0.87}
\newcommand{\SHanchlastmin}{0.83}
\newcommand{\SHanchlolastmax}{0.64}
\newcommand{\SHanchlolastmin}{0.60}
\newcommand{\SHanchlorefmax}{1.10}
\newcommand{\SHanchlorefmin}{1.05}
\newcommand{\SHanchmax}{1.28}

\newcommand{\SHanchzeroE}{2.11}
\newcommand{\SHcohshift}{2.8}

\newcommand{\SHfgspreadmax}{2.8}
\newcommand{\SHfgspreadmin}{1.7}

\newcommand{\SHgainmax}{398}
\newcommand{\SHgainmin}{23}

\newcommand{\SHlowsigSUB}{5.7}
\newcommand{\SHlowsigmax}{10.7}
\newcommand{\SHlowsigmin}{10.6}
\newcommand{\SHnbestDMO}{4}
\newcommand{\SHnlowneg}{4}
\newcommand{\SHnmodANA}{324}
\newcommand{\SHnmodDMO}{595}
\newcommand{\SHnmodFIRE}{258}
\newcommand{\SHnrefWZ}{4}
\newcommand{\SHrefmassGG}{217}
\newcommand{\SHrefmassmax}{684}
\newcommand{\SHrefmassmin}{530}

\newcommand{\SHrefsvmaxb}{10.0}

\newcommand{\SHrefsvminb}{6.8}

\newcommand{\SHsiglammax}{0.070}
\newcommand{\SHsiglammin}{0.027}

%% file: sections/numbers_s4.tex
\newcommand{\SGaltdminabs}{7.0}
\newcommand{\SGaltvD}{162 and 173}
\newcommand{\SGaltvmaxm}{82}
\newcommand{\SGaltvmaxw}{72}
\newcommand{\SGancmmax}{684}
\newcommand{\SGancmmin}{530}
\newcommand{\SGbenchmmax}{684}
\newcommand{\SGbenchmmin}{641}
\newcommand{\SGnANAinp}{200}
\newcommand{\SGnANAsub}{124}
\newcommand{\SGnDMOinp}{562}
\newcommand{\SGnDMOsub}{33}
\newcommand{\SGnFIREinp}{225}
\newcommand{\SGnFIREsub}{33}

\newcommand{\SGnaltall}{765}
\newcommand{\SGnaltbelowD}{20}
\newcommand{\SGnaltbelowF}{62}

\newcommand{\SGnaltpairsD}{2}
\newcommand{\SGnaltpairsF}{23}

\newcommand{\SGnbelowone}{1}
\newcommand{\SGnbox}{45}

\newcommand{\SGndesc}{75}
\newcommand{\SGnfits}{29{,}916}
\newcommand{\SGngapcells}{4}
\newcommand{\SGngapmodels}{27}
\newcommand{\SGngapmodelsref}{19}
\newcommand{\SGninp}{15}
\newcommand{\SGnnull}{322}

\newcommand{\SGnsub}{60}
\newcommand{\SGntGalprop}{131}
\newcommand{\SGntGiem}{130}

\newcommand{\SGntRingSub}{145}
\newcommand{\SGsixratio}{3.4}
\newcommand{\SGtboxmax}{1.75}
\newcommand{\SGtboxmed}{1.11}
\newcommand{\SGtboxmin}{0.94}
\newcommand{\SGtcircmax}{4.94}
\newcommand{\SGtcircmed}{2.34}
\newcommand{\SGtcircmin}{1.12}

%% file: sections/numbers_gcresid.tex
\newcommand{\SRfracGal}{7.1}
\newcommand{\SRfracGiem}{3.9}
\newcommand{\SRfracRing}{4.6}
\newcommand{\SRncounts}{235{,}763}
\newcommand{\SRrmszGal}{3.3}
\newcommand{\SRrmszGiem}{1.8}
\newcommand{\SRrmszMock}{1.00}
\newcommand{\SRrmszRing}{2.2}
\newcommand{\SRshareBubbles}{2.8}
\newcommand{\SRshareBulges}{3.6}
\newcommand{\SRshareInterstellar}{81}
\newcommand{\SRshareSources}{12}

%% file: sections/numbers_s5.tex
\newcommand{\SVnsiglamch}{one}
\newcommand{\SVnsiglamanc}{five}
\newcommand{\SVnsiglamlow}{one}
\newcommand{\SVnsiglamcal}{182}
\newcommand{\SVnsiglamcallow}{85}
\newcommand{\SVnboxFring}{15}

\newcommand{\SVnboxFgal}{8}

\newcommand{\SVnboxFgiem}{15}

\newcommand{\SVnboxAgal}{13}

\newcommand{\SVnboxDring}{11}

\newcommand{\SVnboxDgal}{1}

\newcommand{\SVnboxDgiem}{3}

\newcommand{\SVncircRring}{10}

\newcommand{\SVncircRgal}{2}

\newcommand{\SVncircRgiem}{10}

\newcommand{\SVnTsixcirc}{four}

\newcommand{\SVTsixcircmin}{11.9}

\newcommand{\SVratioexclmin}{1.16}
\newcommand{\SVratioexclmax}{4.7}
\newcommand{\SVncalexclbox}{57}
\newcommand{\SVnsixexclbox}{24}
\newcommand{\SVgalPmTfire}{0.59}
\newcommand{\SVgalPmTana}{0.80}
\newcommand{\SVgalkeepTmin}{0.94}
\newcommand{\SVgalkeepTmax}{1.03}
\newcommand{\SVgalkeeppmin}{0.21}
\newcommand{\SVgalkeeppmax}{0.72}
\newcommand{\SVgalinpT}{0.97}
\newcommand{\SVgalinpp}{0.22}
\newcommand{\SVbTthelma}{2.45}
\newcommand{\SVbTmw}{2.85}
\newcommand{\SVbTcoredhi}{5.74}
\newcommand{\SVbTcoredlo}{6.24}
\newcommand{\SVbTref}{4.40}
\newcommand{\SVleastT}{2.10}
\newcommand{\SVleastTcrit}{1.41}
\newcommand{\SVleastp}{0.003}

\newcommand{\SVcircBSFn}{19}

\newcommand{\SVcircBSFT}{3.61}
\newcommand{\SVcircBSFTcrit}{3.60}
\newcommand{\SVcircBSFk}{49}
\newcommand{\SVcircBSFfrac}{50/1001}
\newcommand{\SVcircBSFN}{1000}

\newcommand{\SVresgalF}{11}

\newcommand{\SVresTcritmax}{1.84}

\newcommand{\SVrescircFall}{five}
\newcommand{\SVrescircFres}{two}
\newcommand{\SVrescircFlost}{three}
\newcommand{\SVshRlowmin}{0.81}
\newcommand{\SVshRlowmax}{0.88}
\newcommand{\SVshRexcmin}{$-$0.33}
\newcommand{\SVshRexcmax}{$-$0.18}
\newcommand{\SVshRmidancmin}{0.68}
\newcommand{\SVshRmidancmax}{0.84}
\newcommand{\SVshRmidlowmin}{0.95}
\newcommand{\SVshRmidlowmax}{1.05}
\newcommand{\SVshPmmin}{0.39}
\newcommand{\SVshPmmax}{0.76}

\newcommand{\SVnchF}{38}
\newcommand{\SVnancF}{42}
\newcommand{\SVnlowF}{32}

\newcommand{\SVnchA}{43}

\newcommand{\SVringkeeplown}{six}

\newcommand{\SVringkeeplowpmin}{0.11}
\newcommand{\SVringkeeplowpmax}{0.20}

\newcommand{\SVringSMancp}{0.064}
\newcommand{\SVringSMancT}{1.35}
\newcommand{\SVringSMancTcrit}{1.37}

\newcommand{\SVgalfourancpmin}{0.003}
\newcommand{\SVgalfourancpmax}{0.007}

\newcommand{\SVgalfourlown}{four}

\newcommand{\SVgalfourlowpmin}{0.12}
\newcommand{\SVgalfourlowpmax}{0.26}

\newcommand{\SVancpmaxA}{0.007}
\newcommand{\SVlowpmaxA}{0.017}

\newcommand{\SVncancFring}{2}
\newcommand{\SVncancFgal}{3}

\newcommand{\SVnclowFring}{1}
\newcommand{\SVnclowFgal}{1}

\newcommand{\SVncchAring}{6}
\newcommand{\SVncchAgal}{1}

\newcommand{\SVncancAring}{4}
\newcommand{\SVncancAgal}{2}

\newcommand{\SVnclowAring}{2}
\newcommand{\SVnclowAgal}{2}

\newcommand{\SVncancAringsub}{two}
\newcommand{\SVcnearanc}{three}
\newcommand{\SVcanctot}{five}
\newcommand{\SVcnearpmin}{0.045}
\newcommand{\SVcnearpmax}{0.049}
\newcommand{\SVcnearlowp}{0.046}
\newcommand{\SVncmaxother}{six}
\newcommand{\SVnFdiffbox}{12}
\newcommand{\SVconFringch}{fifteen}
\newcommand{\SVconFringanc}{fourteen}
\newcommand{\SVconFringlow}{eight}
\newcommand{\SVconFgalch}{eight}
\newcommand{\SVconFgalanc}{thirteen}
\newcommand{\SVconFgallow}{nine}
\newcommand{\SVconFcircmax}{five}
\newcommand{\SVconDnot}{52}

\newcommand{\SVxdlratmin}{0.5}
\newcommand{\SVxdlratmax}{0.8}
\newcommand{\SVxpmin}{0.003}

\newcommand{\SVxRAfegiem}{0.380}

\newcommand{\SVxRPfegiem}{0.260}

\newcommand{\SVxIFp}{0.11}
\newcommand{\SVxIFT}{1.74}
\newcommand{\SVxIFTcrit}{1.11}
\newcommand{\SVxIFlam}{0.31}

\newcommand{\SVxIAp}{0.003}
\newcommand{\SVxIAT}{3.62}

\newcommand{\SVxIAlam}{0.14}

\newcommand{\SVxGFp}{0.15}
\newcommand{\SVxGFT}{1.73}
\newcommand{\SVxGFTcrit}{1.10}
\newcommand{\SVxGFlam}{0.23}

\newcommand{\SVxGAp}{0.007}

\newcommand{\SVxGAlam}{0.25}

\newcommand{\SVconlamringmin}{0.14}
\newcommand{\SVconlamringmax}{0.77}
\newcommand{\SVxGMT}{0.94}
\newcommand{\SVxGMTcrit}{1.10}
\newcommand{\SVxGMringp}{0.33}

\newcommand{\SVxGMgiemlam}{1.18}

\newcommand{\SVxGMsphp}{0.007}

\newcommand{\SVenbox}{15}
\newcommand{\SVepowR}{0.79}
\newcommand{\SVepowRps}{0.75}
\newcommand{\SVepowG}{0.92}

\newcommand{\SVeqFF}{0.003}
\newcommand{\SVelamFF}{0.25}
\newcommand{\SVeqFM}{0.017}
\newcommand{\SVelamFM}{0.22}
\newcommand{\SVeqAPm}{0.033}

\newcommand{\SVeqFRps}{0.010}

\newcommand{\SVeFFlo}{2.7}
\newcommand{\SVeFFhi}{12.5}
\newcommand{\SVeIGn}{9}
\newcommand{\SVeIGlammin}{0.20}
\newcommand{\SVeIGlammax}{0.96}
\newcommand{\SVeGcirclam}{1.9}
\newcommand{\SVeinpT}{28.5}
\newcommand{\SVeinphi}{21.7}
\newcommand{\SVsqFF}{0.007}
\newcommand{\SVsnFF}{2}

\newcommand{\SVsqFM}{0.023}
\newcommand{\SVsnFM}{7}

\newcommand{\SVsnrows}{five}
\newcommand{\SVsN}{300}

\newcommand{\SVnobulgedl}{1{,}667}

\newcommand{\SVnbwithoutthelma}{23.1}

\newcommand{\SVnbwithoutcored}{11.7}

\newcommand{\SVnbwithoutmw}{1.77}
\newcommand{\SVnblammw}{0.34}

\newcommand{\SVnbwithoutref}{1.23}
\newcommand{\SVnblamref}{0.75}
\newcommand{\SVrsfitmin}{0.87}
\newcommand{\SVrsfitmax}{1.24}
\newcommand{\SVrsmaskmin}{7.8}
\newcommand{\SVrsmaskmax}{10.5}
\newcommand{\SVrscircringmin}{1.44}
\newcommand{\SVrscircringmax}{2.27}
\newcommand{\SVrscircgalmin}{0.56}
\newcommand{\SVrscircgalmax}{0.89}
\newcommand{\SVdmnot}{52}

\newcommand{\SVdmngluon}{seven}
\newcommand{\SVdmn}{eight}
\newcommand{\SVdmvrmin}{445}
\newcommand{\SVdmvrmax}{526}

\newcommand{\SVleastvR}{81.7}
\newcommand{\SVleastm}{828}
\newcommand{\SVresDring}{11}
\newcommand{\SVresDgal}{2}
\newcommand{\SVresDgiem}{11}

%% file: sections/numbers_overlap.tex
\newcommand{\SOovlthelma}{0.34}

\newcommand{\SOovlcored}{0.44}
\newcommand{\SOovlref}{0.67}

%% file: sections/numbers_app_model.tex
\newcommand{\XAIfiveoneANAcusp}{0.04--0.28}
\newcommand{\XAIfiveoneANAcuspmed}{0.11}

\newcommand{\XAIfiveoneCzero}{0.57--0.97}

\newcommand{\XAIfiveonevarmin}{0.24}

\newcommand{\XAIonemax}{2.52}

\newcommand{\XAItwomax}{1.24}

\newcommand{\XAQmaskANArange}{1.06--1.18}
\newcommand{\XAQmaskFIRE}{0.66--1.10}
\newcommand{\XAQmaxANAcutA}{2.16}
\newcommand{\XAQmaxANAcutB}{2.03}
\newcommand{\XAQmaxANAholdhi}{1.07}
\newcommand{\XAQmaxANAholdlo}{1.12}

\newcommand{\XAQplaneANAfit}{1.06}
\newcommand{\XAQsecANA}{2.14}

\newcommand{\XAQthirdANA}{1.98}
\newcommand{\XAQtopANA}{2.20}
\newcommand{\XAQtopANAgamma}{1.2}

\newcommand{\XAQtopANAvR}{51}

\newcommand{\XAQvarmax}{1}
\newcommand{\XAboxfoldmax}{10^{-3}}

\newcommand{\XAcutA}{10^{-3}}
\newcommand{\XAcutB}{10^{-2}}
\newcommand{\XAenvmax}{0.50}
\newcommand{\XAenvmin}{0.29}
\newcommand{\XAenvsafety}{1.5}

\newcommand{\XAgcNgal}{1000}
\newcommand{\XAgcNrest}{300}

\newcommand{\XAgcTmaxalt}{13.9}
\newcommand{\XAgcTmaxstd}{3.05}
\newcommand{\XAgcnalt}{4}
\newcommand{\XAgcncal}{6}
\newcommand{\XAgcndesc}{3}

\newcommand{\XAgcnmodels}{3}
\newcommand{\XAgcpgal}{0.042}
\newcommand{\XAgcprestmax}{0.007}
\newcommand{\XAgcprestmin}{0.003}
\newcommand{\XAgcratioGalM}{0.98--1.09}
\newcommand{\XAgcratioRingF}{0.61--1.35}
\newcommand{\XAgcratioRingM}{1.06--4.56}

\newcommand{\XAgcratiomaxvR}{51.5}
\newcommand{\XAgcvRalt}{81.7}
\newcommand{\XAgcvRgal}{142.3}

\newcommand{\XAhalofoldDMO}{3\times10^{-3}}

\newcommand{\XAholdhi}{0.40}
\newcommand{\XAholdlo}{0.32}

\newcommand{\XAlosrmin}{10^{-4}}
\newcommand{\XAlowbin}{1.19--1.58}

\newcommand{\XAnQinf}{238}

\newcommand{\XAnfitsFIRE}{258}
\newcommand{\XAnhostsinner}{4}
\newcommand{\XAnpairsANA}{125}
\newcommand{\XAnpairsDMO}{264}
\newcommand{\XAnpairsFIRE}{62}

\newcommand{\XAoutonelow}{17}

\newcommand{\XArenormANA}{0.8}

\newcommand{\XAresshiftANAmax}{$+9$}

\newcommand{\XAresshiftDMOmax}{21}

\newcommand{\XArhalomin}{1.39}

\newcommand{\XArvir}{402}
\newcommand{\XAsigslopeloc}{0.04--0.20}

\newcommand{\XAuntrANA}{0.4}
\newcommand{\XAuntrDMO}{49}
\newcommand{\XAuntrFIRE}{0.9}

\newcommand{\XAvRinfQmin}{576}
\newcommand{\XAvescDMOeight}{494--555}

\newcommand{\XAvescrA}{8}

\newcommand{\XAwrelthird}{0.008}

%% file: sections/numbers_app_halo.tex
\newcommand{\XBEonehi}{3.31}
\newcommand{\XBEonelo}{1.96}
\newcommand{\XBFIREhosts}{m12c, m12m, m12w and Thelma}

\newcommand{\XBaratstdmax}{0.70}
\newcommand{\XBaratstdmin}{0.61}
\newcommand{\XBbinratio}{1.69}

\newcommand{\XBcandcut}{$-$14}

\newcommand{\XBdataend}{2 August 2024}
\newcommand{\XBdatastart}{4 August 2008}
\newcommand{\XBdatayears}{16}

\newcommand{\XBgiemzero}{19}
\newcommand{\XBgridstep}{6.6}
\newcommand{\XBmaskEmin}{1}
\newcommand{\XBmaskflux}{$3\times10^{-9}$}
\newcommand{\XBmaskradius}{1.0}

\newcommand{\XBmineWWm}{565}

\newcommand{\XBmratstdmax}{0.83}
\newcommand{\XBmratstdmin}{0.77}

\newcommand{\XBnbench}{four}
\newcommand{\XBnbins}{thirteen}

\newcommand{\XBncells}{300}

\newcommand{\XBnegonemax}{1.8}
\newcommand{\XBnexclnot}{one}
\newcommand{\XBnflip}{seventeen}

\newcommand{\XBnflipDMO}{ten}

\newcommand{\XBnnegone}{two}
\newcommand{\XBnnegzero}{four}
\newcommand{\XBnnotexcl}{sixteen}

\newcommand{\XBnopenrows}{five}

\newcommand{\XBnwhysame}{seven}

\newcommand{\XBpixdeg}{0.125}
\newcommand{\XBpubWWm}{553}
\newcommand{\XBpubbbm}{716}

\newcommand{\XBrepWWallm}{671}
\newcommand{\XBrepWWhi}{576}
\newcommand{\XBrepWWlo}{523}
\newcommand{\XBrepWWm}{552.7}
\newcommand{\XBrepbbhi}{771}
\newcommand{\XBrepbblo}{690}
\newcommand{\XBrepbbm}{729}

\newcommand{\XBrsaccmax}{four}
\newcommand{\XBrsdeltamax}{4.3}

\newcommand{\XBshiftElo}{3.31}

\newcommand{\XBshifthighEhi}{626}

\newcommand{\XBshifthighmean}{2.8}

\newcommand{\XBshifthighnb}{ten}

\newcommand{\XBshiftlowEhi}{77}

\newcommand{\XBshiftlowmean}{2.4}

\newcommand{\XBzenith}{100}

%% file: sections/numbers_app_gc.tex
\newcommand{\XCRzero}{8}
\newcommand{\XCbbandhi}{20}
\newcommand{\XCbbandlo}{10}
\newcommand{\XCbcutlcen}{10}

\newcommand{\XCbcuttwo}{2}

\newcommand{\XCboxsize}{40}
\newcommand{\XCcirckeptmax}{93}
\newcommand{\XCcirckeptmin}{27}
\newcommand{\XCcircrad}{10}

\newcommand{\XCcocminb}{7.1}
\newcommand{\XCcontain}{95}

\newcommand{\XCcountstotal}{3{,}418{,}892}

\newcommand{\XCefluxhi}{100}
\newcommand{\XCefluxlo}{0.1}

\newcommand{\XCfcut}{10^{-9}}

\newcommand{\XCflatminb}{4.1}
\newcommand{\XCfluxhi}{100}
\newcommand{\XCfluxlo}{1}

\newcommand{\XCgamma}{1.2}

\newcommand{\XCinpratio}{2.8}
\newcommand{\XCirf}{\texttt{P8R3\_ULTRACLEANVETO\_V3}}
\newcommand{\XCmargin}{5}
\newcommand{\XCmaskrad}{1}

\newcommand{\XCnBubSub}{3}
\newcommand{\XCnExt}{12}
\newcommand{\XCnFloat}{120}
\newcommand{\XCnFloatSrc}{121}

\newcommand{\XCnMargin}{226}
\newcommand{\XCnPop}{560}
\newcommand{\XCnROI}{681}

\newcommand{\XCncoincide}{8}
\newcommand{\XCndistinct}{67}

\newcommand{\XCnpredANA}{324}
\newcommand{\XCnpredFIRE}{258}

\newcommand{\XCnsphcellsGiemAll}{130}

\newcommand{\XCnsphdistinct}{28}
\newcommand{\XCnsphfits}{12}
\newcommand{\XCnsphfitsall}{30}

\newcommand{\XCpsiref}{5}
\newcommand{\XCrmax}{2.0}
\newcommand{\XCrmin}{0.4}
\newcommand{\XCrs}{20}
\newcommand{\XCsgrab}{-0.040}
\newcommand{\XCsgral}{-0.056}

\newcommand{\XCsphRingBSFfrom}{5.0}

\newcommand{\XCsphbelowEGal}{11.9}

\newcommand{\XCsphbelowmedE}{11.9}

\newcommand{\XCsphnzGiemAll}{86}

\newcommand{\XCsphratioAboveAllGal}{1.68}
\newcommand{\XCsphratioAboveAllGiem}{0.62}
\newcommand{\XCsphratioAboveAllRing}{1.03}
\newcommand{\XCsphratioRefAllGal}{1.51}
\newcommand{\XCsphratioRefAllGiem}{0.32}
\newcommand{\XCsphratioRefAllRing}{1.34}

\newcommand{\XCsupport}{10^{-3}}
\newcommand{\XCwindex}{2}
\newcommand{\XCyears}{16}

%% file: sections/numbers_app_calib.tex
\newcommand{\XDNlamruns}{six}
\newcommand{\XDlammedmin}{0.67}
\newcommand{\XDlammedmax}{0.90}
\newcommand{\XDlambelowmin}{84}
\newcommand{\XDlambelowmax}{100}

\newcommand{\XDnTabove}{321}

\newcommand{\XDNbase}{300}
\newcommand{\XDNfull}{1000}

\newcommand{\XDseone}{0.013}
\newcommand{\XDsethree}{0.007}
\newcommand{\XDpextlo}{0.02}
\newcommand{\XDpexthi}{0.10}
\newcommand{\XDnthousand}{99}
\newcommand{\XDnfailone}{five}
\newcommand{\XDninrange}{50}
\newcommand{\XDnthousandother}{49}
\newcommand{\XDanfail}{three}
\newcommand{\XDanextskip}{fourteen}

\newcommand{\XDanext}{26}
\newcommand{\XDancal}{294}

\newcommand{\XDaltD}{67}

\newcommand{\XDrsdev}{-15}
\newcommand{\XDrsoscmin}{0.40}
\newcommand{\XDrsoscmax}{1.59}

\newcommand{\XDstackn}{28{,}828}
\newcommand{\XDstackflag}{1{,}505}
\newcommand{\XDstacknrefit}{304}
\newcommand{\XDstackboxmax}{0.07}
\newcommand{\XDstackcircmax}{14}
\newcommand{\XDstackfac}{1.5}
\newcommand{\XDnaref}{136}

\newcommand{\XDnanew}{158}
\newcommand{\XDrealpassmax}{0.2}

\newcommand{\XDmidF}{96.9}
\newcommand{\XDvloF}{51.5}
\newcommand{\XDvhiF}{142.3}

\newcommand{\XDmidA}{238.1}
\newcommand{\XDvloA}{223.0}
\newcommand{\XDvhiA}{253.3}

\newcommand{\XDninpanc}{1{,}635}
\newcommand{\XDninpall}{6{,}375}

\newcommand{\XDndenseana}{104}
\newcommand{\XDndenseother}{seventeen}
\newcommand{\XDonen}{twenty}
\newcommand{\XDonedatasp}{12.6}
\newcommand{\XDonedatade}{4.4}
\newcommand{\XDonemedsp}{7.1}
\newcommand{\XDonemedde}{1.4}
\newcommand{\XDnspboth}{102}
\newcommand{\XDnspten}{38}
\newcommand{\XDsptenpct}{10}
\newcommand{\XDspmax}{33}
\newcommand{\XDnval}{40}
\newcommand{\XDnvalrec}{20}
\newcommand{\XDvalmax}{1.4}

\newcommand{\XDedgeresn}{five}
\newcommand{\XDedgeresmax}{four}
\newcommand{\XDedgeresN}{1000}

\newcommand{\XDselrsmax}{1.8}

\newcommand{\XDnskyruns}{29}
\newcommand{\XDnskylow}{3}

%% file: sections/numbers_app_verdicts.tex
\newcommand{\XEndiffanc}{three}
\newcommand{\XEdiffanclist}{1.74, 2.66 and 2.85}
\newcommand{\XEpbandlo}{0.036}
\newcommand{\XEpbandhi}{0.064}
\newcommand{\XEperr}{0.007}
\newcommand{\XEncalch}{198}
\newcommand{\XEnnearch}{8}
\newcommand{\XEnnearchex}{6}
\newcommand{\XEnnearchnot}{2}
\newcommand{\XEnnearchbar}{1}
\newcommand{\XEncalanc}{117}
\newcommand{\XEnnearanc}{5}

\newcommand{\XEncallow}{116}
\newcommand{\XEnnearlow}{1}

\newcommand{\XEnthreeh}{two}
\newcommand{\XEnsubcal}{23}
\newcommand{\XEsubcalpmin}{0.08}
\newcommand{\XEncircsix}{four}
\newcommand{\XEcircsixTmin}{11.9}

\newcommand{\XEtcircmax}{4.94}
\newcommand{\XEndiffch}{33}
\newcommand{\XEnshareddesc}{eight}

%% file: sections/numbers_app_further.tex
\newcommand{\XFlowbinmin}{0.10}
\newcommand{\XFlowbinmax}{0.18}

\newcommand{\XFupexcmin}{$-$0.18}
\newcommand{\XFupexcmax}{$-$0.07}

\newcommand{\XFgalFlowmin}{$-$0.83}
\newcommand{\XFgalFlowmax}{$-$0.57}
\newcommand{\XFgalFtop}{2.99}
\newcommand{\XFnbins}{13}
\newcommand{\XFncalres}{198}
\newcommand{\XFnnearres}{17}
\newcommand{\XFnnearresex}{10}
\newcommand{\XFnnearresnot}{7}
\newcommand{\XFnnearresbar}{3}

\newcommand{\XFrestcircmax}{4.44}
\newcommand{\XFeLow}{1.19}

\newcommand{\XFeTwoOne}{2.11}

\newcommand{\XFeSix}{6.67}

\newcommand{\XFeFifteen}{15.8}

\newcommand{\XFeThirtySeven}{37.5}

\newcommand{\XFbarratmin}{0.53}
\newcommand{\XFbarratmax}{1.10}
\newcommand{\XFbarTmin}{1.55}
\newcommand{\XFbardlmin}{63}
\newcommand{\XFbardlmax}{107}
\newcommand{\XFnfwFmin}{31.6}
\newcommand{\XFnfwFmax}{43.5}

\newcommand{\XFnfwdlF}{$-$1{,}290}
\newcommand{\XFnfwdlM}{$-$334}
\newcommand{\XFcircrefmax}{0.83}
\newcommand{\XFcircTmin}{1.16}
\newcommand{\XFcircTmax}{12.3}
\newcommand{\XFmoreancmin}{1.14}
\newcommand{\XFmorelowbelow}{0.92}

%% file: sections/numbers_app_acceptance.tex
\newcommand{\XGQbandhi}{21.1}
\newcommand{\XGQbandlo}{15.8}

\newcommand{\XGbasebesthost}{m12w}
\newcommand{\XGbasebestvR}{1}

\newcommand{\XGflatDMO}{398}

\newcommand{\XGflatafracmax}{1.00}
\newcommand{\XGflatafracmin}{0.91}
\newcommand{\XGflatbestmax}{387}
\newcommand{\XGflatbestmin}{347}
\newcommand{\XGflatdmax}{$+$50.3}
\newcommand{\XGflatdmin}{$+$11.1}

\newcommand{\XGgvrmax}{526}
\newcommand{\XGgvrmin}{445}
\newcommand{\XGlowafracmax}{0.01}
\newcommand{\XGmidafracmax}{0.41}
\newcommand{\XGmidafracmin}{0.40}
\newcommand{\XGnbestDMO}{four}

\newcommand{\XGndec}{eight}
\newcommand{\XGndecgluon}{seven}

\newcommand{\XGnfits}{75}
\newcommand{\XGnfitsflat}{13}

\newcommand{\XGniiDMOmax}{26}
\newcommand{\XGniiDMOmin}{3}
\newcommand{\XGniiFIREbase}{four}

\newcommand{\XGnlowafracfits}{five}
\newcommand{\XGnlowafracmods}{two}
\newcommand{\XGnmidafracfits}{34}

\newcommand{\XGnnot}{52}
\newcommand{\XGnnotbox}{30}
\newcommand{\XGnnotcirc}{22}

\newcommand{\XGoQ}{0.68}
\newcommand{\XGoTcritmax}{3.96}
\newcommand{\XGoTcritmin}{3.61}
\newcommand{\XGoTmax}{3.23}
\newcommand{\XGoTmin}{1.98}

\newcommand{\XGon}{three}
\newcommand{\XGopmax}{0.64}
\newcommand{\XGopmin}{0.11}
\newcommand{\XGotherbestmax}{90}
\newcommand{\XGovr}{183}

\newcommand{\XGsubbestmax}{26}
\newcommand{\XGsubbestmin}{10}

%% file: sections/numbers_app_validation.tex
\newcommand{\XHnyears}{eight}
\newcommand{\XHnsrc}{473}
\newcommand{\XHnfloat}{120}

\newcommand{\XHntmpl}{143}

\newcommand{\XHpubnsrc}{487}

\newcommand{\XHgamma}{1.2}
\newcommand{\XHrs}{26}
\newcommand{\XHrc}{1}

\newcommand{\XHRsun}{8.5}

\newcommand{\XHmedNFWex}{1.82}
\newcommand{\XHpNFWex}{4.47}
\newcommand{\XHmaxNFWex}{5.7}
\newcommand{\XHmedNFWsa}{1.29}
\newcommand{\XHpNFWsa}{2.27}
\newcommand{\XHmedNFWsb}{1.03}
\newcommand{\XHpNFWsb}{1.62}
\newcommand{\XHmedReadex}{1.00}
\newcommand{\XHpReadex}{1.02}

\newcommand{\XHnbinsRead}{12}
\newcommand{\XHtopElo}{37.5}

\newcommand{\XHsiga}{0.25}
\newcommand{\XHsigb}{0.5}

\newcommand{\XHEinsideNFW}{3.75}

\newcommand{\XHtsmaxNFWex}{15.3}

\newcommand{\XHgamlo}{1.0}
\newcommand{\XHgamhi}{1.4}
\newcommand{\XHratlo}{1.3}
\newcommand{\XHrathi}{2.8}

\newcommand{\XHspreadNFW}{1.6}

\newcommand{\XHnvariants}{six}

\newcommand{\XHresNbench}{four}
\newcommand{\XHresBenchF}{2}
\newcommand{\XHresBenchM}{4}
\newcommand{\XHresBenchPm}{10}

\newcommand{\XHrefPFsa}{4.3}
\newcommand{\XHrefPFsb}{7.2}

\newcommand{\XHrefMmax}{19}
\newcommand{\XHresNbins}{13}
\newcommand{\XHsgraGain}{10}
\newcommand{\XHcostZero}{280}
\newcommand{\XHcostSiga}{366}

%% file: sections/numbers_dec.tex
\newcommand{\XNbaboxcored}{1.8}
\newcommand{\XNbaboxmw}{2.7}
\newcommand{\XNbaboxref}{11.9}
\newcommand{\XNbaboxthelma}{5.3}

\newcommand{\XNrmN}{300}
\newcommand{\XNrmPTn}{2.08}
\newcommand{\XNrmPTw}{2.10}

\newcommand{\XNrmPcritn}{1.32}
\newcommand{\XNrmPcritw}{1.41}

\newcommand{\XNrmPpw}{0.003}

%% file: sections/s1_introduction.tex
\section{Introduction}\label{sec:intro}

The Fermi-LAT data contain an excess of gamma rays with the morphology of a dark-matter (DM) halo around the Galactic Center (GC), whose spectrum peaks near 20\,GeV and is consistent with zero below 2\,GeV~\cite{totani202520gevhalolikeexcess}. An analysis at the level of single pixels has confirmed it~\cite{Stenhouse:2026nve}. If the excess is the annihilation of a weakly interacting massive particle with a mass of several hundred GeV, the annihilation rate must be about $10^{-24}\cmcs$~\cite{Stenhouse:2026nve}, more than forty times the rate that gives the observed relic abundance by thermal freeze-out~\cite{Steigman:2012nb}. A rate of this size is in conflict with other observations. It is about ten times larger than the limits from dwarf spheroidal galaxies allow~\cite{Circiello:2026}, and the antiproton data limit the rate to a value about forty times smaller~\cite{WangDuan:2025}.

Ref.~\cite{murayama2025resonantannihilationwimpdark} proposed that the annihilation proceeds through a narrow resonance whose mass lies just above twice the DM mass. The cross section is then large only for pairs of particles that approach each other at a resonance velocity $\vR$ fixed by the masses, and $\vR$ can lie among the velocities of the DM in the Milky Way halo. The particles in the plasma at freeze-out are much faster and those in dwarf galaxies much slower, so that the relic abundance and the dwarf limits can be satisfied while the halo of the Milky Way shines. The enhancement of annihilation by a Breit--Wigner resonance near threshold had been studied before~\cite{Ibe:2008ye,Guo:2009aj}, and ref.~\cite{Stenhouse:2026nve} notes that only a resonance above threshold removes the conflict with the dwarf galaxies.

What such a model predicts for the GC has not been worked out. Ref.~\cite{AbazajianLiMacias:2026} states that the rate required by the halo excess conflicts with the constraints from the GC, and argues that a dependence of the rate on the dynamics cannot remove the conflict, because the GC and the halo excess belong to one and the same halo. The argument is qualitative. The velocity dispersion of the DM varies with radius inside a halo, so a narrow resonance could in principle suppress the signal of the inner Galaxy relative to that of the outer halo, or enhance it. Which of the two happens, and by how much, depends on how the dispersion in the inner few kiloparsecs compares with $\vR$, and ref.~\cite{murayama2025resonantannihilationwimpdark} gives no prediction for the GC.

This paper computes that prediction and tests it against the data. The dispersion of the DM as a function of radius is taken from two descriptions of the Milky Way that include its baryons: Milky Way analogs of the FIRE-2 simulations~\cite{Hopkins:2017ycn,Wetzel:2016wro,GarrisonKimmel:2019bnd} and analytic halos in equilibrium in a baryonic potential~\cite{McMillan:2017,Bovy:2015}. Halos without baryons serve as a contrast. For each halo and each $\vR$ the resonant model is fitted to the halo excess, with five models of the foreground, and it is accepted if it describes the excess about as well as velocity-independent annihilation does. An accepted model predicts the signal at the GC with nothing left to adjust. The prediction is tested against Fermi-LAT data from the GC under \SGndesc\ descriptions of the emission there, which combine three models of the interstellar emission with different templates for the Fermi bubbles and for the GC excess and with different regions and masks. The test is made with three signal spectra: that of the fitted annihilation channel, the spectrum measured in the halo, and that spectrum lowered by one standard deviation in every energy bin. Every verdict is calibrated with simulated skies, and further simulations show what a fit returns when the true sky differs from the description used in the fit.

The outcome is the following. At the resonance velocities that the halo fit accepts, the halos with baryons have no center cold enough, or hot enough, to hide the GC: the predicted signal is within a factor of about two of that of velocity-independent annihilation in the same halo. The GC data exclude the analytic halos with baryons in all but two of the 45 fits that use the $40^\circ\times40^\circ$ region, with each of the three spectra. For the FIRE-2 halos the verdict depends on the description of the GC emission and on the spectrum, and I report it for every description.

\Cref{sec:model} introduces the model, the three classes of halo and the ratio of the GC signal to the halo signal. \Cref{sec:halo} describes the halo fit, the accepted models and the signal they predict at the GC. \Cref{sec:gctest} defines the GC test and its calibration, and \cref{sec:results} gives the results. \Cref{sec:discussion} discusses their meaning and limitations, and \cref{sec:conclusions} concludes. The appendices contain the details of the model, of the two fits and of the calibration, the verdicts of every fit, and a validation against published limits.

%% file: sections/s2_model.tex
\section{Resonant annihilation in the Milky Way}\label{sec:model}

\subsection{Model and freeze-out}\label{sec:bw}

The annihilation rate that the halo excess requires, if the cross section does not depend on the velocity, is in conflict with the limits from dwarf galaxies. Ref.~\cite{murayama2025resonantannihilationwimpdark} proposes an annihilation that is fast only at the velocities of the Milky Way halo: a DM particle $\chi$ of mass $m_\chi$ annihilates through an $s$-channel resonance of mass $M$, spin $J$ and width $\Gamma$ lying just above threshold. Near the resonance the cross section has the Breit--Wigner form
\begin{equation}
\sigma = \frac{2J+1}{(2S_1+1)(2S_2+1)}\,\frac{4\pi\hbar^2}{k^2}\,\frac{\Gamma^2/4}{(E-E_R)^2+\Gamma^2/4}\,B_{\rm in}B_{\rm out},
\label{eq:bw}
\end{equation}
with $k$ the momentum of each particle in the center-of-momentum frame, $E$ the total energy, $E_R=Mc^2$, $S_{1,2}$ the DM spins and $B_{\rm in}$, $B_{\rm out}$ the branching fractions of the resonance. This is the form for distinguishable particles, as written in ref.~\cite{murayama2025resonantannihilationwimpdark}; for two identical DM particles, with $B_{\rm in}$ the branching fraction into the pair, the cross section is twice as large. The resonance is reached when each particle moves at the resonance velocity
\begin{equation}
\vR^2 \equiv c^2\,\frac{M-2m_\chi}{m_\chi}
\label{eq:vR}
\end{equation}
in that frame. In addition to the resonance, the model has a non-resonant $s$-wave annihilation with cross section $\sigma_0$, for which $\sigma_0 v$ does not depend on the velocity. For a narrow resonance the total cross section is then
\begin{equation}
\sigma_{\rm tot} \approx \sigma_0 + \sigma_R\,\frac{\pi\Gamma}{2}\,\delta(E-E_R),
\qquad
\sigma_R = g\,\frac{4\pi\hbar^2 B_{\rm in}B_{\rm out}}{m_\chi^2 \vR^2},\qquad g=\frac{2J+1}{(2S_1+1)(2S_2+1)}.
\label{eq:nwa}
\end{equation}
For identical DM particles $g$ is twice this value, by the factor named after \cref{eq:bw}. The term $\sigma_0$ is a separate contribution, with a coupling of its own, and is the one that sets the relic abundance in ref.~\cite{murayama2025resonantannihilationwimpdark}. It is not \cref{eq:bw} evaluated away from the resonance; that tail is negligible (\cref{app:relic}).

The annihilation rate then depends on how many pairs move at $\vR$. For an isotropic Maxwellian with one-dimensional dispersion $\sigma_{\rm 1D}(r)\equiv v_0(r)$ the velocity-averaged rate is
\begin{equation}
\sv(r) = \svz + A\,w(r),\qquad
A \equiv c\,\sigma_R\Gamma,\qquad
w(r) = \frac{2\sqrt\pi\,c\,\vR^2}{m_\chi c^2\,v_0(r)^3}\,e^{-\vR^2/v_0(r)^2}.
\label{eq:svMB}
\end{equation}
The resonant weight $w$ is exponentially small where the dispersion is far below $\vR$, falls as $v_0^{-3}$ where it is far above, and is largest at $v_0=\sqrt{2/3}\,\vR\simeq\SvRpeakfactor\,\vR$ (\cref{fig:mechanism}b). This shape is not the line shape of the resonance, which is narrow and symmetric in energy. It is the fraction of pairs in a Maxwellian of width $v_0$ that move at $\vR$: for $v_0<\vR$ the resonance lies in the exponential tail of the distribution, and for $v_0>\vR$ it lies in the core, whose phase-space density falls as $v_0^{-3}$. This window is what the model uses. Dwarf galaxies, with dispersions of $5$--$15\kms$, lie below it, the plasma at freeze-out lies far above it, and a halo whose dispersion is comparable to $\vR$ lies inside it. The fits use the form of $w$ for a Maxwellian truncated at the local escape speed (\cref{app:weight}).

The relic abundance fixes one combination of the two rate coefficients. At freeze-out the DM is in thermal equilibrium at a temperature $T_f$, so its dispersion is $v_0=c/\sqrt{x_f}$ with $x_f\equiv m_\chi c^2/k_BT_f$. The total rate at that time must have the value $\svfo$ that gives the observed abundance, so that
\begin{equation}
\svz = \svfo - A\,w_{\rm f.o.},\qquad 0\le A\le A_{\max}\equiv\svfo/w_{\rm f.o.},
\label{eq:A}
\end{equation}
with $w_{\rm f.o.}$ the weight of \cref{eq:svMB} at $v_0=c/\sqrt{x_f}$. I use $x_f=20$ and $\svfo = 2.2\times10^{-26}\cmcs$, as in ref.~\cite{murayama2025resonantannihilationwimpdark}. For an $s$-wave Majorana relic heavier than about 10\,GeV, ref.~\cite{Steigman:2012nb} finds the required rate to be $2.2\times10^{-26}\cmcs$ with a feeble dependence on the mass; its freeze-out condition gives $x_f\simeq23$--24 for the masses fitted here. A model is then specified by $\vR$, the annihilation channel, $m_\chi$ and one rate parameter $A$. For the annihilation products I consider $b\bar b$, $t\bar t$, $gg$, $W^+W^-$, and transversely polarized $W$ and $Z$ bosons in the ratio $2:1$~\cite{Nomura:2026}, written $W_TZ_T$ in the tables.

For the halos with baryons the results depend little on these two inputs. In the models that reproduce the halo excess (\cref{sec:halo}), $A$ is never more than $\SAfracmaxBAR$ of $A_{\max}$. The resonance then plays no role at freeze-out, and the relic abundance is set by $\sigma_0$ alone. The value of $\svfo$ enters today's signal only through the non-resonant term, which is a small part of the predicted GC flux; the rest is fitted to the halo, and a change of $\svfo$ by 10 percent changes the predicted GC signal by at most \SPsenstenmax\ percent. For the same models the resonance is narrow enough for \cref{eq:nwa} to hold, and what \cref{eq:bw} contributes away from the resonance is negligible compared with $\sigma_0$ (\cref{app:relic}).

The weight $w$ depends on the mass only through the factor $1/m_\chi$ in \cref{eq:svMB}. I therefore compute it once, at a reference mass $m_{\rm ref}=100$\,GeV, and carry the mass in the coefficient
\begin{equation}
A'\equiv A\,\frac{m_{\rm ref}}{m_\chi},\qquad A\,w(r;m_\chi)=A'\,w(r;m_{\rm ref}).
\label{eq:Aprime}
\end{equation}
This is bookkeeping only. The present-day signal of a model is a combination of two spatial templates (\cref{sec:Q}) with coefficients $\svz$ and $A'$.

\subsection{Kinematics: three classes of halo}\label{sec:kin}

Because the rate depends on the local dispersion, a prediction needs the density $\rho(r)$ and the dispersion $\sigma_{\rm 1D}(r)$ of the same halo. I use \Snprofiles\ halo profiles in three classes.

The first class is the FIRE-2 halos: the density and dispersion profiles of the DM measured in the FIRE-2 zoom simulations of Milky Way-mass galaxies, which include gas and stars~\cite{Hopkins:2017ycn,Wetzel:2016wro,GarrisonKimmel:2019bnd,wetzel2025secondpublicdatarelease}. I use \SnprofFIRE\ hosts: the isolated galaxies m12b, m12c, m12f, m12i, m12m and m12w, and the paired galaxies Romeo and Juliet, Romulus and Remus, and Thelma and Louise. The dispersion is $\sigma_{\rm 1D}=\sigma_{\rm 3D}/\sqrt3$, with $\sigma_{\rm 3D}$ the three-dimensional dispersion of the DM at radius $r$, and the velocity distribution is taken to be the isotropic Maxwellian of \cref{eq:svMB}. The profiles are used as measured, without rescaling to a local density, and the observer is placed at a distance $R_0=8$\,kpc from the center, as for the analytic halos below. The profiles are resolved down to \Srminrange\,kpc, which is $\Srmindeg$ from the GC. Inside that radius I hold the density and the dispersion at their innermost resolved values and replace the resonant weight by a lower bound that allows for a dispersion that keeps rising inward (\cref{app:fireinner}). The prediction then does not rely on an extrapolated cusp.

The second class is analytic halos in a baryonic potential. The density is a generalized NFW profile,
\begin{equation}
\rho_\gamma(r)=\frac{\rho_s}{(r/r_s)^{\gamma}\,(1+r/r_s)^{3-\gamma}},
\label{eq:gnfw}
\end{equation}
with inner slope $\gamma=1.0$, 1.1, \ldots, 1.5, of which $\gamma=1.0$ is the NFW profile, or a cored profile whose enclosed mass is that of the NFW profile multiplied by $\tanh(r/r_c)$, with a core radius $r_c=1$\,kpc~\cite{Read:2016}. All have a scale radius $r_s=21$\,kpc and the same local density, $0.42\,{\rm GeV\,cm^{-3}}$ at $R_0=8$\,kpc, which fixes $\rho_s$. The dispersion follows from the isotropic Jeans equation in the total potential,
\begin{equation}
\rho(r)\,\sigma_{\rm 1D}^2(r) = \int_r^\infty \rho(r')\,\frac{G\,[M_{\rm DM}(<r') + M_b(<r')]}{r'^2}\,dr',
\label{eq:jeans}
\end{equation}
where $M_{\rm DM}$ is the enclosed DM mass and the baryonic mass $M_b$ is taken from one of two models of the Milky Way, that of ref.~\cite{McMillan:2017} (McMillan 2017) or MWPotential2014 of ref.~\cite{Bovy:2015}. Seven densities in two potentials give \SnprofANA\ profiles.

The third class is the same seven analytic densities with $M_b=0$: halos without baryons. They are not a description of the Milky Way. I keep them as a contrast class, because they show what the test is sensitive to. Two approximations of \cref{sec:bw} fail for some of the models of this class that reproduce the halo excess. In many of them the resonance contributes to the rate at freeze-out, and some need $A=A_{\max}$. Their relic abundance is then set by the resonance itself, and \cref{eq:A} is only a rough substitute for a solution of the Boltzmann equation through and after freeze-out~\cite{Ibe:2008ye,Guo:2009aj}. The width of the resonance, relative to its distance above threshold, reaches \SwidthmaxDMO\ in these models (for $g=\Sgstat$, identical DM particles of spin $1/2$ and a resonance of spin zero, and $4B_{\rm in}B_{\rm out}=1$), and the narrow-width form of \cref{eq:nwa} is then no longer accurate (\cref{app:relic}). I have not pursued either point, since the class serves only as a contrast.

\begin{figure}[t]
\centering
\includegraphics{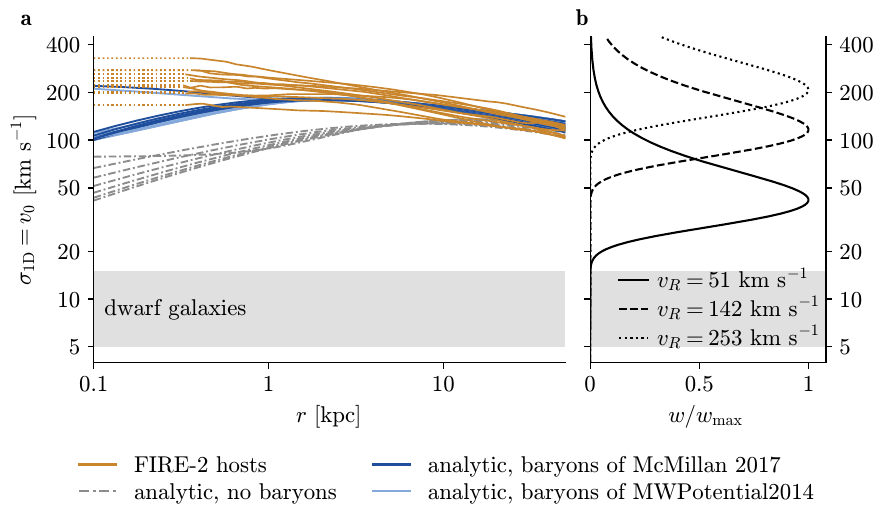}
\caption{The mechanism. (a) One-dimensional velocity dispersion of the DM against radius for the \Snprofiles\ halo profiles. FIRE-2 profiles are dotted inside their innermost resolved radius, where they are held constant. The two shades of blue are the two baryonic potentials. The gray band, drawn across both panels, marks the dispersions of dwarf galaxies. (b) Resonant weight of \cref{eq:svMB}, relative to its maximum, for the resonance velocities of the models of \cref{tab:bench}. The weight is plotted horizontally, against the dispersion on the logarithmic vertical axis of panel (a). On that axis the curves for different $\vR$ are copies of one curve, shifted, because the ratio depends only on $v_0/\vR$. A halo radiates through the resonance where its curve in (a) lies inside the window in (b).}
\label{fig:mechanism}
\end{figure}

\Cref{fig:mechanism} shows what separates the classes. In the FIRE-2 hosts the dispersion is flat or rises toward the center: its value at 0.4\,kpc is \SsigratFIRE\ times that at 2\,kpc. In the analytic halos with baryons the cored profiles behave in the same way, while the cusped ones cool by up to a fifth over the same range (the ratio is \SsigratANA\ for the class). Without baryons the center is cold: the ratio is \SsigratDMO, and the dispersion keeps falling further inside. Read against panel (b), a halo with baryons has nearly the same dispersion at the radii that dominate the halo region and within a few degrees of the GC, so the two regions are inside the resonance window, or outside it, together. A halo without baryons can have its outer parts inside the window and its center below it. That is the configuration in which a resonance can produce a halo signal and hide the GC.

I scan $\vR$ between 1 and $1000\kms$ in steps of about $10\kms$ for each of the \Snprofiles\ profiles, \Snpairs\ (profile, $\vR$) pairs in total, and use only the scan values from $51.5\kms$ upward, written $\vR\ge51\kms$ below. This is the lowest value at which the resonant weight at a dispersion of $15\kms$ is below $10^{-3}$ of its maximum ($\Sdwarfwatcut$); it is smaller still in colder dwarfs. At the next lower value of the scan, $41\kms$, it is already \Sdwarfwbelow\ percent, and the model starts to lose the suppression in dwarf galaxies that motivates it.

\subsection{The Galactic Center signal relative to the halo}\label{sec:Q}

The emissivity of a model is $\rho^2(r)\,[\svz + A'\,w(r)]$, so its sky map is a combination of two templates,
\begin{equation}
t(\psi) = \svz\,J_0(\psi) + A'\,K(\psi),\quad
J_0(\psi)=\int_{\rm l.o.s.}\!ds\,\rho^2,\quad K(\psi)=\int_{\rm l.o.s.}\!ds\,\rho^2\,w(r;m_{\rm ref}),
\label{eq:templates}
\end{equation}
where $\psi$ is the angle from the GC and the integrals run along the line of sight. $J_0$ is the familiar template of velocity-independent annihilation and $K$ is its resonant counterpart. Multiplied by the photon yield of the channel and by $1/8\pi m_\chi^2$, $t$ is the photon flux of the model (\cref{eq:halosignal}).

The halo excess is measured in the region $|l|\le60^\circ$, $10^\circ\le|b|\le60^\circ$ of Galactic longitude $l$ and latitude $b$ (\cref{sec:halodata}). The question for the GC is how much brighter or fainter the resonant template is there, relative to the halo region, than the velocity-independent one. I define
\begin{equation}
Q(E) \equiv \frac{\langle K\otimes P_E\rangle_{\rm GC}}{\langle J_0\otimes P_E\rangle_{\rm GC}}\bigg/\frac{\langle K\rangle_{\rm halo}}{\langle J_0\rangle_{\rm halo}},
\label{eq:Q}
\end{equation}
where $\langle\cdot\rangle$ is a solid-angle average over the GC analysis region or over the halo region, and $t\otimes P_E$ is a template convolved with the point-spread function $P_E$ of the energy bin. The GC region is the box $|l|,|b|\le20^\circ$ unless a mask is named. The convolution matters only where the GC region has a mask, and then mostly at low energies; in the halo region it would change $Q$ by less than one percent and is omitted (\cref{app:Q}). $Q=1$ means that a resonant model normalized to the halo predicts the same GC flux as velocity-independent annihilation in the same density profile; $Q\ll1$ means that the resonance hides the GC. The comparison is with the same halo: the \rhosq\ reference of \cref{sec:halo} is velocity-independent annihilation in the NFW profile.

\begin{figure}[t]
\centering
\includegraphics{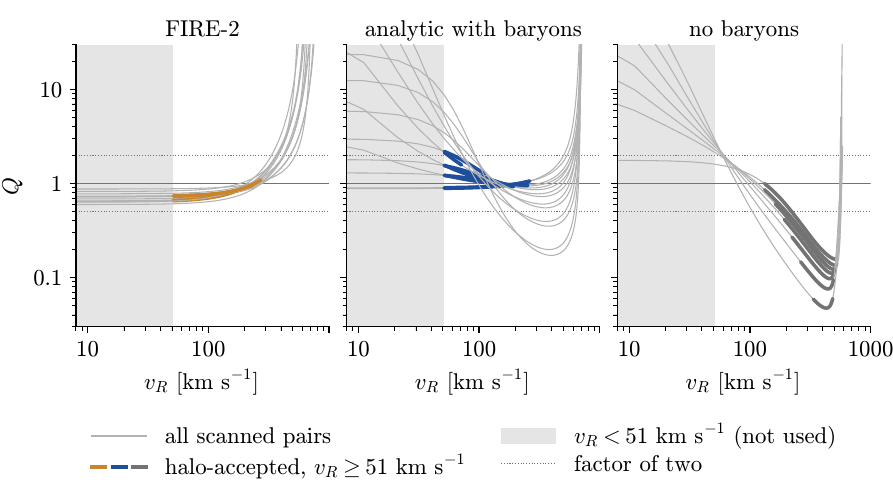}
\caption{GC-to-halo ratio $Q$ of \cref{eq:Q} against the resonance velocity, at 15.8--21.1\,GeV, the GC energy bin that contains 20\,GeV, and for the $40^\circ\times40^\circ$ box. Each thin gray curve is one halo profile over the full scan. The thick segments (orange, blue and dark gray in the three panels) are the pairs accepted by the halo fit of \cref{sec:halo} with at least one of its foreground models. The shaded range of $\vR$ is not used, and the dotted lines mark a factor of two around $Q=1$. At the upper end of the scan the curves leave the plotted range: the resonance is then above the dispersion of the whole halo, $Q$ is a ratio of two exponentially small weights, and at the highest $\vR$ the weight vanishes in the halo region, where $\vR$ exceeds the escape speed (\cref{app:weight}).}
\label{fig:Q}
\end{figure}

\Cref{fig:Q} shows $Q$ for every scanned pair. For the FIRE-2 halos and low $\vR$ the dispersion exceeds $\vR$ throughout the halo, the weight follows $v_0^{-3}$, and a center hotter than the outer halo is fainter per unit $\rho^2$, which puts $Q$ somewhat below one. $Q$ rises toward one as $\vR$ approaches the dispersion. For the cusped analytic halos with baryons the same $v_0^{-3}$ scaling makes their cooler centers brighter, and $Q$ exceeds one at low $\vR$. In both classes $Q$ stays within a factor of about two of one, except for the steepest cusps and at $\vR$ of several hundred $\kms$. Halos without baryons behave differently. Where the outer halo is inside the resonance window and the center is below it, $Q$ falls far below one. This is the suppression of the GC that a resonance can in principle provide. It requires a center much colder than the outer halo, which the halos with baryons do not have. A center much hotter than the outer halo is suppressed as well, but only by the cube of the ratio of the two dispersions, and in the halos with baryons the dispersion at 0.4\,kpc is at most \SsigratmaxBAR\ times that at 2\,kpc. Whether a model lies in one of these ranges of $\vR$ is decided by the halo fit of \cref{sec:halo}, and \cref{sec:prediction} gives $Q$ and the predicted GC signal of the models that it accepts.

%% file: sections/s3_halo.tex
\section{The halo fit}\label{sec:halo}

\subsection{Data, likelihood and foregrounds}\label{sec:halodata}

The halo analysis uses the pixel-level likelihood of ref.~\cite{Stenhouse:2026nve} on \XBdatayears\ years of Fermi-LAT data, from \XBdatastart\ to \XBdataend, in the region $|l|\le60^\circ$, $10^\circ\le|b|\le60^\circ$, with its selection and binning: 13 logarithmic energy bins between 1.16 and 1058\,GeV. The brighter point sources of FL16Y, the 16-year Fermi-LAT source list~\cite{FL16Y:2026} that is also used at the GC, are masked (\cref{app:halo}). In energy bin $i$ and in each pixel a model adds the counts
\begin{equation}
s_i = \frac{N_i({\rm ch},m_\chi)}{8\pi m_\chi^2}\,\big[\svz\,J_{0,i}+A'\,K_i\big],
\label{eq:halosignal}
\end{equation}
where $N_i$ is the photon yield of the channel in the bin~\cite{Marco_Cirelli_2011}, the factor $1/8\pi m_\chi^2$ is that of a self-conjugate particle, and $J_{0,i}$, $K_i$ are the templates of \cref{eq:templates} in that pixel, folded with the instrument response. The non-resonant rate $\svz$ is fixed by \cref{eq:A}, so the free parameters of a model are the channel, $m_\chi$ and $A$. All other components of the fit and their bounds are those of ref.~\cite{Stenhouse:2026nve}.

The halo excess depends on what is assumed for the foreground, so every fit is made with five foreground models, following the range explored in ref.~\cite{Stenhouse:2026nve}:
\begin{itemize}\setlength{\itemsep}{0pt}
\item \emph{baseline}: the model of refs.~\cite{totani202520gevhalolikeexcess,Stenhouse:2026nve}, with gas and inverse-Compton emission from GALPROP~\cite{Strong:1998}, a two-shell model of Loop~I, and the Fermi bubbles described by the positive and negative residual templates constructed in ref.~\cite{totani202520gevhalolikeexcess};
\item \giem\ \emph{only}: the \giem\ interstellar-emission model~\cite{Abdollahi:2019,Acero:2016} as the only large-scale diffuse component;
\item \emph{flat bubbles}: the baseline with the residual templates of the bubbles replaced by a single flat template inside the boundary of the bubbles~\cite{totani202520gevhalolikeexcess};
\item \emph{no Loop~I}: the baseline without the Loop~I templates;
\item \emph{substructured bubbles}: the flat template replaced by the three components of ref.~\cite{Cholis:2026}, each free in every bin.
\end{itemize}
Between 4 and 170\,GeV the amplitude of the excess differs by factors of \SHfgspreadmin--\SHfgspreadmax\ between these foregrounds (\cref{fig:halospec}a). Every model is therefore fitted in each foreground separately, and each of these fits is tested at the GC on its own (\cref{sec:spectra}).

\subsection{Energy range of the fit}\label{sec:halorange}

\begin{figure}[t]
\centering
\includegraphics{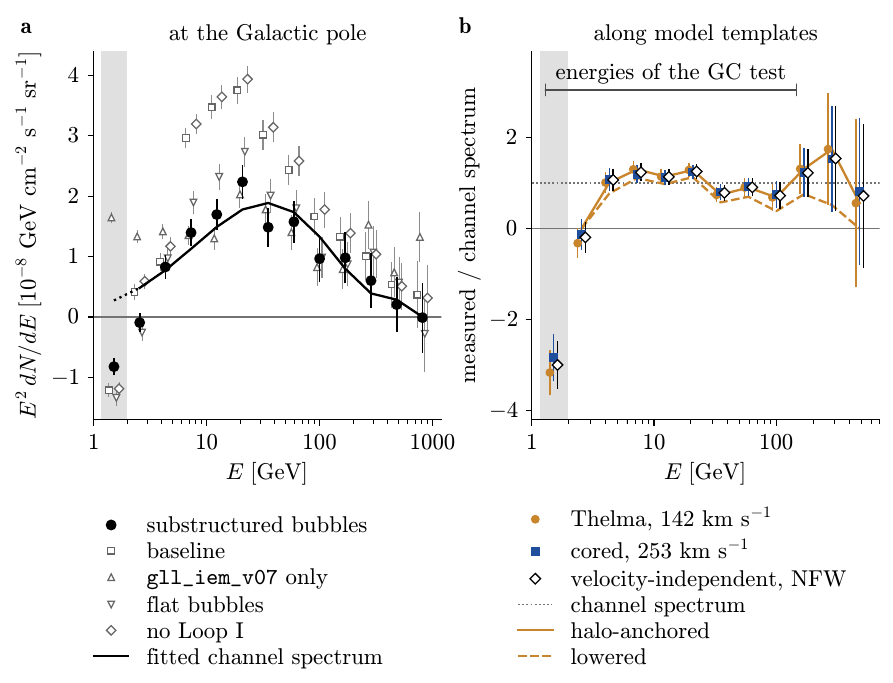}
\caption{The spectrum of the halo excess. In both panels the shaded bin is excluded from the halo fit. (a) Amplitude of the NFW \rhosq\ template fitted freely in each energy bin, expressed as the intensity of the template toward the Galactic pole, in the five foreground models. The foreground with substructured bubbles (filled symbols) is the one of the models in panel (b). The line is the channel spectrum of its \rhosq\ reference, fitted to the bins above 1.96\,GeV and dotted where it is continued into the excluded bin. (b) Halo amplitude measured in each bin along the spatial template of a model, divided by the model's channel spectrum, for two benchmark models and the \rhosq\ reference (\cref{tab:bench}); the other two benchmark models follow the one of their class to within \SHRbenchdiff, and the highest bin is not constrained and is omitted. The solid line is the halo-anchored spectrum of the first model and the dashed line its lowered spectrum (\cref{sec:halofix}). The bar marks the energy range of the GC test. Errors are statistical.}
\label{fig:halospec}
\end{figure}

\Cref{fig:halospec}a shows the spectrum of the halo component, measured by fitting the amplitude of the \rhosq\ template separately in each energy bin. In the bin 1.16--1.96\,GeV the amplitude is negative in \SHnlowneg\ of the five foregrounds, by \SHlowsigSUB\ standard deviations with substructured bubbles and by \SHlowsigmin--\SHlowsigmax\ in three others (statistical errors only). No annihilation spectrum can follow a negative point, and a fit that includes it is driven to higher masses, which carry less flux at low energy. Ref.~\cite{totani202520gevhalolikeexcess} likewise does not fit an annihilation spectrum to a halo spectrum whose lowest bin is negative. I exclude this bin in all five foregrounds and fit the 12 bins between 1.96 and 1058\,GeV. The mass published in ref.~\cite{Stenhouse:2026nve} is reproduced when the bin is left out (\cref{app:halorepro}). \Cref{app:haloallbins} repeats the halo fit and the GC test with the channel spectrum with all 13 bins: \XBnflip\ of the \XBncells\ verdicts (\cref{sec:results}) differ, \XBnnotexcl\ of them because a class that is not excluded with all 13 bins is excluded without the lowest one.

\subsection{Reference fit, acceptance rule and accepted models}\label{sec:haloacc}

A (profile, $\vR$) pair is fitted in each foreground over the channel, $m_\chi$ and $A$. I compare it with velocity-independent annihilation in an NFW profile, \cref{eq:halosignal} with $A=0$ and $\svz$ free, fitted over channel and mass in the same foreground. This is the description of the excess fitted in refs.~\cite{totani202520gevhalolikeexcess,Stenhouse:2026nve}. The rate it needs is in conflict with the limits from dwarf galaxies, which is what motivates the resonance, and I use it only as a yardstick for the quality of a fit, the \rhosq\ reference:
\begin{equation}
d \equiv 2\big[\ln\mathcal{L}_{\rm halo}({\rm model})-\ln\mathcal{L}_{\rm halo}(\rhosq)\big].
\label{eq:d}
\end{equation}
A pair is \emph{halo-accepted} in a foreground if $d\ge-4$ there: it describes the halo excess at least about as well as velocity-independent annihilation does. Because a class of halos will count as excluded only if every accepted model of the class is (\cref{sec:stat}), a stricter rule could only add exclusions (\cref{app:acceptance}). A pair accepted in several foregrounds enters the GC test once for each, with the channel, mass and rate of its best fit in that foreground. I call each such combination an accepted model. For part of the pairs, other channels and masses whose halo fit lies within 4 of the best fit of the pair, in the measure of \cref{eq:d}, are used in the additional tests of \cref{sec:spectra}.

\begin{table}[t]
\centering
\small\setlength{\tabcolsep}{3.8pt}
\input{sections/tab_halo}
\caption{The halo fit in the five foreground models, without the 1.16--1.96\,GeV bin. \rhosq\ reference: best channel, mass in GeV, and $\sv$ in $10^{-25}\cmcs$. Largest $d$: largest value of $d$ (\cref{eq:d}) among the pairs with $\vR\ge51\kms$. Accepted pairs: number of pairs with $\vR\ge51\kms$ and $d\ge-4$ in each class. The row ``sum'' is the number of accepted models, and the last row counts the pairs accepted in at least one foreground. $\sigma_\lambda$: median over the accepted models of the uncertainty of the halo normalization (\cref{sec:halofix}).}
\label{tab:halo}
\end{table}

\Cref{tab:halo} summarizes the fit. The \rhosq\ reference is transversely polarized $W$ and $Z$ at \SHrefmassmin--\SHrefmassmax\,GeV with $\sv=(\SHrefsvminb$--$\SHrefsvmaxb)\times10^{-25}\cmcs$ in \SHnrefWZ\ foregrounds, close to the 0.55\,TeV and about $10^{-24}\cmcs$ found for $W^+W^-$ in ref.~\cite{Stenhouse:2026nve}. In the \giem-only foreground, where the low-energy amplitude is positive, it is gluons at \SHrefmassGG\,GeV. Many resonant models fit the halo better than the reference does: the largest $d$ is between \SHgainmin\ and \SHgainmax, depending strongly on the foreground. These values are not corrected for the number of models scanned, and I do not use them as evidence for a resonance. They do show which models the halo data prefer: in \SHnbestDMO\ of the five foregrounds the best fit over all scanned models is a halo without baryons (\cref{app:acceptance}). The test of this paper asks whether models that describe the halo at least about as well as the \rhosq\ reference survive the GC. It does not ask whether they are the best description of the halo, and the acceptance rule is the same for all three classes.

In at least one foreground the fit accepts \SnaccFIRE\ FIRE-2 pairs, \SnaccANA\ analytic pairs with baryons and \SnaccDMO\ pairs without baryons, which give \SHnmodFIRE, \SHnmodANA\ and \SHnmodDMO\ accepted models. The FIRE-2 pairs belong to \SnprofaccFIRE\ of the \SnprofFIRE\ hosts (\XBFIREhosts) and have $\vR\le\SvRaccmaxFIRE\kms$. The analytic pairs with baryons have $\gamma\le\SgammaaccmaxANA$ or a core, and $\vR\le\SvRaccmaxANA\kms$. All \SnprofaccDMO\ profiles without baryons are accepted, at $\vR=\SvRaccminDMO$--$\SvRaccmaxDMO\kms$ (\cref{app:halo}).

Four accepted models with baryons, all fitted with substructured bubbles, serve as examples in figures and in tests that were not run for every model. I call them the benchmark models (\cref{tab:bench}): two FIRE-2 halos and the cored analytic halo at two resonance velocities, between 51.5 and $253\kms$. The \rhosq\ reference of the same foreground is listed with them.

\begin{table}[t]
\centering
\input{sections/tab_bench}
\caption{The benchmark models: four accepted models with baryons fitted with substructured bubbles, and the \rhosq\ reference of that foreground. They are used as examples and in the tests of \cref{sec:halofix,sec:allmodels}; all verdicts of \cref{sec:results} use the full set of accepted models. Columns: $\vR$ in $\kms$; $d$ of \cref{eq:d}, positive when the model fits the halo better than the reference; uncertainty $\sigma_\lambda$ of the halo normalization (\cref{sec:halofix}); $Q$ of \cref{eq:Q} for the $40^\circ$ box; and predicted intensity $I=E^2dN/dE$ at $5^\circ$ from the GC at 15.8--21.1\,GeV with the channel spectrum, in $10^{-6}\,{\rm GeV\,cm^{-2}\,s^{-1}\,sr^{-1}}$.}
\label{tab:bench}
\end{table}

\subsection{What an accepted model carries to the Galactic Center}\label{sec:halofix}

The halo fit determines the normalization of each accepted model. If the fitted signal is multiplied by a factor $\lambda$, the halo likelihood, with the foreground refitted, has a width $\sigma_\lambda$ of \SHsiglammin--\SHsiglammax\ depending on the foreground (\cref{tab:halo}). This is a statistical uncertainty; the dependence of the rate on the foreground is taken into account by testing the fit of each foreground separately. The GC test is therefore a test of a fixed prediction and not of a free amplitude.

The fitted channel and mass give one description of the spectrum of a model, its \emph{channel spectrum}. A second description does not rely on any channel. Fitting the amplitude of the model's own spatial template in each halo energy bin separately gives the spectrum that the halo data assign to that morphology. I call it the \emph{halo-anchored} spectrum; where the measured amplitude is negative it is set to zero. Lowering the measured amplitude by one standard deviation in every bin gives a third spectrum, the \emph{lowered} spectrum, with less signal at every energy. It is deliberately favorable to the models: all bins are lowered together, which shifts the overall level of the measured spectrum by \SHcohshift\ standard deviations (\cref{app:haloshift}), so a model excluded with it is excluded even if the halo measurement is too high in every bin at once.

\Cref{fig:halospec}b compares the three. The ratio of the measured amplitude to the channel spectrum is nearly the same for the four benchmark models, which share the channel and have masses of \SGbenchmmin--\SGbenchmmax\,GeV (\cref{tab:bench}); it reflects the data and not the halo profile. It is negative in the excluded bin and consistent with zero in the next one: the channel spectrum of an annihilation to heavy particles carries flux at a few GeV, where the halo shows none. Between 3.3 and 27\,GeV the ratio is \SHRmidmin--\SHRmidmax, and above it scatters around one with growing errors. I measured the ratio for the four benchmark models, with substructured bubbles, and give every other model with baryons the ratio of the benchmark model of its class that is nearest in $\vR$ (\cref{app:calib:spectra}). To apply it at the GC, whose energy bins differ from those of the halo fit (\cref{sec:gcdata}), the ratio is interpolated linearly in $\ln E$ between the centers of the halo bins, averaged over each GC bin, and multiplies the channel spectrum. For a model whose channel or mass differs from that of its benchmark the product is not the measured spectrum; it differs from it by the ratio of the two channel spectra. The best fits of all models to which the two spectra are applied have the channel of the benchmarks and masses of \SGancmmin--\SGancmmax\,GeV, so this concerns the added channels and masses of \cref{sec:spectra}. The anchored and lowered spectra are then zero in the two GC bins below \SHanchzeroE\,GeV.

The GC test of \cref{sec:gctest} covers 1.19--158\,GeV, and so extends below 1.96\,GeV, the lowest energy that the halo fit uses. With the channel spectrum the model is extrapolated to those energies. The extrapolation is not arbitrary, since an annihilation spectrum that describes the halo above 2\,GeV necessarily has photons below it, but the halo data do not support it: the amplitude measured there is negative. A GC limit that rested on those energies would test the channel spectrum and not the halo excess. The anchored and lowered spectra remove this dependence. With them a model has no signal in the GC bins below \SHanchzeroE\,GeV and is tested only where the halo excess is measured. \Cref{sec:energies} shows which energies carry each exclusion.

\subsection{The predicted Galactic Center signal}\label{sec:prediction}

\begin{figure}[t]
\centering
\includegraphics{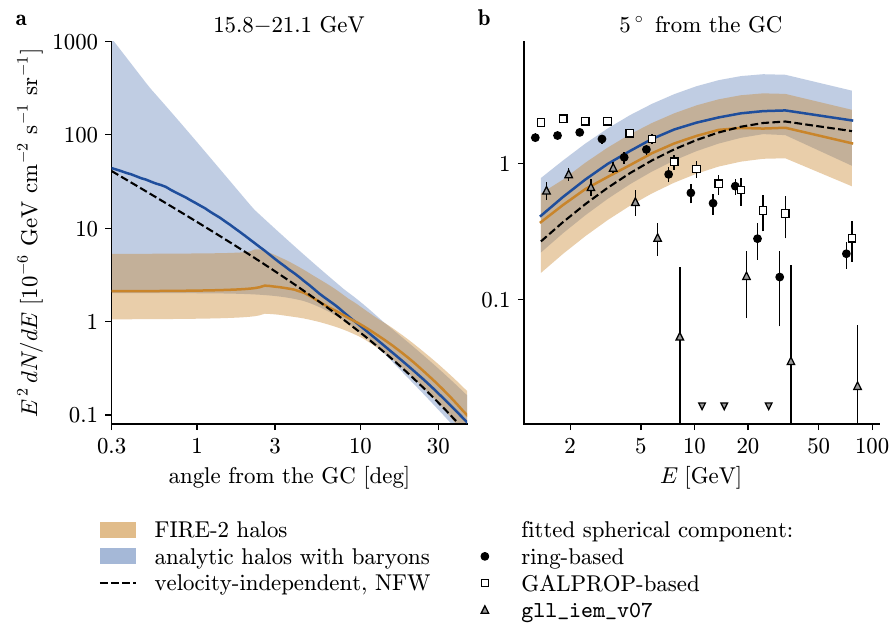}
\caption{Predicted GC signal of the accepted models with baryons, with their channel spectra. (a) Intensity at 15.8--21.1\,GeV against angle from the GC. Each band spans all accepted models of a class and the line is their median. The dashed line is the \rhosq\ reference, velocity-independent annihilation in an NFW halo, fitted to the halo excess with substructured bubbles. FIRE-2 profiles are held constant inside $\Srmindeg$. (b) Spectrum at $5^\circ$ from the GC. The markers show the intensity at $5^\circ$ of the spherical template in fits of the GC without the resonant signal, for the three interstellar-emission models of \cref{sec:gcmodels}. For each emission model and energy the largest value is shown among the four fits with the $40^\circ$ box that contain this template and keep the plane (the template alone or with both bulges; \SgrA\ fitted or the inner $1^\circ$ masked), with its $1\sigma$ uncertainty where this exceeds the size of the marker. A small downward triangle at the lower edge, filled like the marker of its emission model, marks an energy at which none of the four fits assigns a spherical component.}
\label{fig:prediction}
\end{figure}

\Cref{tab:Q} gives the range of the ratio $Q$ of \cref{eq:Q} over the accepted pairs, which are the thick segments of \cref{fig:Q}. For the FIRE-2 halos $Q$ lies between \SQminFIRE\ and \SQmaxFIRE\ in the $40^\circ$ box. For the analytic halos with baryons the median is \SQmedANA\ and the range is \SQminANA--\SQmaxANA. Values above about 1.2 occur only for cusped profiles at $\vR$ below about $110\kms$, and much of that excess comes from the innermost degree: with the inner $1^\circ$ masked the largest value is \SQmaxANAmask, and with the plane masked it is \SQmaxANAplane. In every GC region of \cref{tab:Q}, then, a model with baryons that fits the halo predicts a GC signal within a factor of about two of what velocity-independent annihilation in the same halo would give. The statement is conditional on the halo fit: the pairs for which $Q$ leaves this band in \cref{fig:Q} are not accepted.

\begin{table}[ht]
\centering
\input{sections/tab_Q}
\caption{Range of $Q$ at 15.8--21.1\,GeV, with the median in parentheses, over the pairs with $\vR\ge51\kms$ accepted by the halo fit, in four of the five GC regions of \cref{sec:gcmodels}. The second header row gives the number of accepted pairs in each class. The last row is computed without the convolution with the point-spread function, which changes the row above it by less than \SQfoldplane\ percent; $Q$ was not computed for the fifth region, the same circle with point sources masked.}
\label{tab:Q}
\end{table}

Halos without baryons are accepted at $\vR=\SvRaccminDMO$--$\SvRaccmaxDMO\kms$, where the outer halo is inside the resonance window and the center is below it, and $Q$ falls to \SQminDMO, with a median of \SQmedDMO.

\Cref{fig:prediction} gives the prediction in physical units for every accepted model with baryons, \SPnfitFIRE\ for the FIRE-2 halos and \SPnfitANA\ for the analytic ones. Beyond about $10^\circ$ the bands of panel (a) run together and follow the velocity-independent NFW prediction, because every model is normalized to the same halo excess. Inside, they separate according to the density profile. The FIRE-2 predictions are flat inside the innermost resolved radius, and the analytic ones follow their cusps. At $5^\circ$ the intensity at 15.8--21.1\,GeV is \SPIfiveminFIRE--\SPIfivemaxFIRE\ for the FIRE-2 models and \SPIfiveminANA--\SPIfivemaxANA\ for the analytic ones, in units of $10^{-6}\,{\rm GeV\,cm^{-2}\,s^{-1}\,sr^{-1}}$, against \SPIfiveREF\ for the velocity-independent reference.

Panel (b) compares the predicted spectrum at $5^\circ$ with what fits of the GC find there. Some of the descriptions of the GC emission in \cref{sec:gcmodels} contain a spherical template whose normalization is free in each energy bin. Fitted without the resonant signal, this template is where a spherical signal of unknown spectrum would appear. At a few GeV it is the familiar GC excess, and under the GALPROP-based interstellar-emission model, and under the ring-based one where it replaces the bulge templates, it is brighter than most of the predictions. It then falls with energy, while the predicted spectrum, like the halo excess, keeps rising to above 20\,GeV. In the fits that keep the Galactic plane it lies below the faintest prediction above \XCsphbelowEGal\,GeV under all three emission models; in the fits that mask the plane it is less constrained and exceeds the faintest prediction in some of them (\cref{sec:literature,app:gc:spherical}). The comparison is only indicative, because the template does not have the morphology of the predicted signal and is read off at a single angle. The test of \cref{sec:gctest} uses the map of each model.

%% file: sections/tab_halo.tex
\begin{tabular}{lcccccccc}
\toprule
 & \multicolumn{3}{c}{\rhosq\ reference} & largest & \multicolumn{3}{c}{accepted pairs} & \\
\cmidrule(lr){2-4}\cmidrule(lr){6-8}
foreground & channel & $m_\chi$ & $\sv$ & $d$ & FIRE-2 & analytic & no baryons & $\sigma_\lambda$ \\
\midrule
baseline & $W_TZ_T$ & 565 & 10.0 & 39.4 & 59 & 40 & 78 & 0.029 \\
\giem\ only & $gg$ & 217 & 1.6 & 48.7 & 62 & 49 & 141 & 0.042 \\
flat bubbles & $W_TZ_T$ & 641 & 7.9 & 397.8 & 48 & 61 & 242 & 0.043 \\
no Loop I & $W_TZ_T$ & 530 & 10.0 & 90.4 & 56 & 50 & 101 & 0.027 \\
substructured bubbles & $W_TZ_T$ & 684 & 6.8 & 22.8 & 33 & 124 & 33 & 0.070 \\
\midrule
sum & & & & & 258 & 324 & 595 & \\
at least one foreground & & & & & 62 & 125 & 264 & \\
\bottomrule
\end{tabular}

%% file: sections/tab_bench.tex
\begin{tabular}{llccccc}
\toprule
class & halo & $\vR$ & $d$ & $\sigma_\lambda$ & $Q$ & $I(5^\circ)$ \\
\midrule
FIRE-2 & Thelma & 142.3 & $+4.23$ & 0.070 & 0.81 & 1.06 \\
FIRE-2 & m12w & 51.5 & $-0.59$ & 0.070 & 0.66 & 1.46 \\
analytic & cored, MWPotential2014 & 253.3 & $-3.27$ & 0.071 & 1.04 & 1.55 \\
analytic & cored, MWPotential2014 & 223.0 & $+0.34$ & 0.070 & 1.01 & 1.58 \\
\multicolumn{2}{l}{\rhosq\ reference (NFW)} & -- & $0$ & 0.070 & 1 & 1.88 \\
\bottomrule
\end{tabular}

%% file: sections/tab_Q.tex
\begin{tabular}{lccc}
\toprule
GC region & FIRE-2 & analytic with baryons & no baryons \\
 & 62 pairs & 125 pairs & 264 pairs \\
\midrule
$40^\circ\times40^\circ$ box & 0.66--1.09 (0.78) & 0.89--2.20 (0.99) & 0.05--1.00 (0.14) \\
box, inner $1^\circ$ masked & 0.66--1.10 (0.79) & 0.89--1.20 (0.99) & 0.14--1.00 (0.19) \\
box, $|b|<2^\circ$ masked & 0.68--1.10 (0.80) & 0.90--1.06 (0.97) & 0.17--1.01 (0.28) \\
$10^\circ$ circle, $|b|<2^\circ$ masked & 0.59--1.12 (0.72) & 0.87--1.09 (0.99) & 0.05--0.97 (0.09) \\
\bottomrule
\end{tabular}

%% file: sections/s4_gctest.tex
\section{The Galactic Center test}\label{sec:gctest}

The test takes a halo-accepted model with the rate and the spectrum that the halo fit gave it, adds its predicted signal to a model of the emission of the inner Galaxy, and asks whether the data allow the sum. Nothing about the signal is fitted at the GC. What is varied is the description of everything else.

\subsection{Data and likelihood}\label{sec:gcdata}

The GC analysis uses the same event class, instrument response functions and time window as the halo fit, the 16 years of data covered by the FL16Y source catalog, from 4 August 2008 to 2 August 2024, with its own selection and binning (\cref{app:gc}). The region is $|l|,|b|\le20^\circ$ in pixels of $0.1^\circ$, and events with zenith angles above $90^\circ$ are removed. There are 13 energy bins between 1.19 and 158\,GeV: twelve logarithmic bins, eight per decade, up to 37.5\,GeV, and one bin from 37.5 to 158\,GeV. These are 13 of the 15 bins of ref.~\cite{Abazajian_2020}; \cref{app:validation} compares the fit with the limits published there, on the data of that work.

In energy bin $b$ and pixel $p$ the expected number of counts is
\begin{equation}
\mu_{bp}(\lambda,\boldsymbol\theta_b)=\sum_k\theta_{bk}\,B_{bkp}+\lambda\,s_{bp},\qquad\theta_{bk}\ge0,
\label{eq:mu}
\end{equation}
where $B_{bkp}$ is the $k$-th background template in counts, $\theta_{bk}$ is its dimensionless normalization in bin $b$, and $s_{bp}$ is the signal of one accepted model, also in counts. Every normalization is free, non-negative and independent from bin to bin, so that no spectrum is imposed on any background component. The signal is that of \cref{eq:halosignal}, the sky map of \cref{eq:templates} with the channel, mass and rate of the halo fit, folded with the exposure and with the point-spread function of the bin in the same way as the background templates. The single parameter $\lambda$ multiplies it, and $\lambda=1$ is the model as the halo requires it, its halo-fixed strength. With $n_{bp}$ the observed counts, the likelihood of a bin is the Poisson likelihood of all its pixels,
\begin{equation}
\ln\mathcal{L}_b(\lambda,\boldsymbol\theta_b)=\sum_p\big[n_{bp}\ln\mu_{bp}-\mu_{bp}\big]+{\rm const}.
\label{eq:like}
\end{equation}

The background templates are of five kinds: interstellar emission from gas and from inverse-Compton scattering; the Fermi bubbles and Loop~I; an isotropic component; the sources of the FL16Y catalog~\cite{FL16Y:2026}, of which the brightest have a template each and the others share two; and templates for the GC excess. The number of templates per bin depends on the choices described next. With both bulge templates and the bubbles in three components it is \SGntRingSub\ for the ring-based interstellar model, \SGntGalprop\ for the GALPROP-based model and \SGntGiem\ for \giem\ (\cref{app:gc}). Before a signal is fitted, the templates to which the fit without the signal assigns zero normalization in a bin are removed from that bin, as are templates that a mask leaves with almost no counts in the region (\cref{app:gc:masks}). This is part of the definition of the fit and is applied to the data and to every simulated sky alike; it has little effect on the tension (\cref{app:calib:bias}).

\subsection{Descriptions of the Galactic Center emission}\label{sec:gcmodels}

\begin{figure}[t]
\centering
\includegraphics{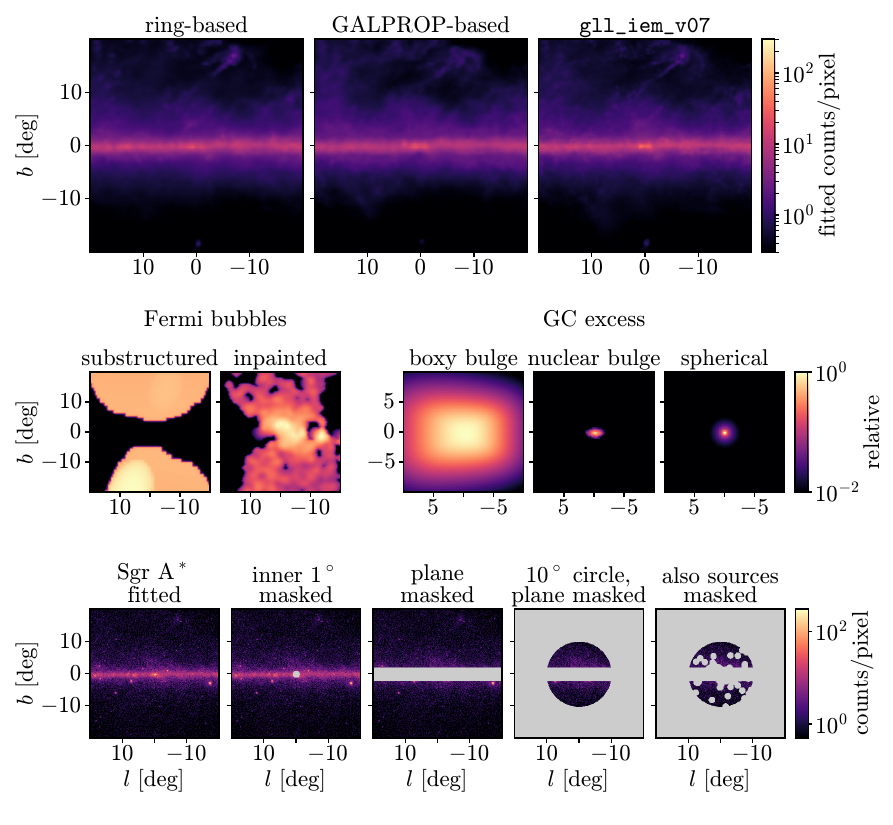}
\caption{The choices that define a description of the GC emission, at 3.75--5.00\,GeV. The rows show what the interstellar emission looks like, where the bubbles and the excess templates place their emission relative to the plane and the center, and which pixels each region keeps. Top: the interstellar emission fitted to the data under each of the three models, with substructured bubbles, both bulges and \SgrA\ fitted. Middle: the two descriptions of the Fermi bubbles and the three templates of the GC excess, folded with the point-spread function and shown relative to their maxima; the substructured bubbles are the fitted sum of their components, and the excess templates are shown in the inner $20^\circ\times20^\circ$. Bottom: the observed counts in the five regions, with masked pixels in gray. In the last panel the sources are masked out to $1.0^\circ$, the 95\% containment radius of this bin.}
\label{fig:gcmaps}
\end{figure}

The emission of the inner Galaxy is not known well enough to be subtracted. Rather than choose one description of it, I repeat the test under every combination of the following choices and report the outcome of each.
\begin{itemize}\setlength{\itemsep}{0pt}
\item \emph{Interstellar emission.} The \emph{ring-based} model of ref.~\cite{Pohl:2022} has 16 templates: atomic and molecular gas in four Galactocentric rings each, two dust-residual maps, and inverse-Compton emission in six rings. The \emph{GALPROP-based} model replaces them by the two GALPROP maps of the baseline halo foreground~\cite{Strong:1998,Stenhouse:2026nve}, one for the gas and one for inverse-Compton emission. The third model replaces them by the single map of \giem~\cite{Abdollahi:2019,Acero:2016}. I name the three in this order throughout and do not rank them.
\item \emph{Fermi bubbles.} Either the three components with substructure of ref.~\cite{Cholis:2026}, as in the last halo foreground of \cref{sec:halodata}, or the single template that ref.~\cite{Ackermann:2017jbi} derived from a spectral-component analysis, in the version of ref.~\cite{Macias:2019omb} that is inpainted over the point-source mask. I call the two the substructured and the inpainted bubbles.
\item \emph{GC excess.} The stellar-bulge templates, namely the boxy bulge~\cite{Coleman:2020} and the nuclear bulge~\cite{Nishiyama:2013}; the boxy bulge alone; a spherical template, the line-of-sight integral of the square of a generalized NFW density with $\gamma=1.2$ and a scale radius of 20\,kpc (\cref{app:gc:bubbles}); or the two bulges together with the spherical template.
\item \emph{Region and mask.} The $40^\circ\times40^\circ$ box with a point source fitted at the position of \SgrA; the same box with the pixels within $1^\circ$ of \SgrA\ masked; the box with the plane $|b|<2^\circ$ masked; a circle of radius $10^\circ$ around the GC with the plane masked; and the same circle with, in addition, the brighter catalog sources masked out to the 95\% containment radius of the point-spread function (\cref{app:gc:masks}).
\end{itemize}
\Cref{fig:gcmaps} shows these choices in one energy bin. The inpainted bubbles are combined with the two bulge templates only. This gives five combinations of bubbles and excess templates for each of three interstellar-emission models and five regions, \SGndesc\ descriptions in all, \SGnbox\ of which use the $40^\circ$ box (\cref{tab:gcmodels}). I call a description applied to the data a GC fit, or simply a fit where the halo fit cannot be meant; the counts of \cref{sec:results} are counts of these \SGndesc\ fits. In every one of them the GC excess is part of the background, through the bulge templates, the spherical template or both. The test therefore asks whether the resonant signal at its halo-fixed strength fits on top of a background that already contains the GC excess.

What does such a test leave out? The excess templates are free and non-negative like all others, so they do not force an excess on the fit. Where the data prefer it, the resonant signal can take the place of part or all of the excess, and the maximization over the background normalizations in \cref{sec:stat} allows for this at every signal strength. The case in which the resonant signal \emph{is} the GC excess, with the morphology that the halo model predicts, is therefore contained in every description. Two cases are not. One is an excess whose shape none of the four template choices can follow. The other is a dark-matter signal with a morphology different from the predicted one, for instance that of the excess itself, which is a different model from the one fitted to the halo. Two variants that bear on these cases were run for the benchmark models of \cref{tab:bench} and are reported in \cref{sec:allmodels}, together with a list of the other descriptions studied with these models only: fits in which no excess template is offered at all, and fits in which the signal is given the morphology of the excess.

\input{sections/tab_gc}

\Cref{tab:gcmodels} also gives the likelihood of each description without the resonant signal. The likelihoods differ by thousands between the interstellar-emission models in the $40^\circ$ box and by hundreds in the $10^\circ$ circle, and by up to about a thousand between the excess templates within one model. I do not select or weight descriptions on this basis: every verdict is reported for the description under which it was obtained. Eight of the fits coincide with another one, because the template that distinguishes them has zero normalization in every energy bin (\cref{app:gc:masks}). They are marked in \cref{tab:gcmodels}, share the calibrations of their twin, and are counted as fits of their own in \cref{sec:results}.

\subsection{Models and signal spectra tested}\label{sec:spectra}

A model is tested in the GC fits whose description of the bubbles is closest to that of its halo foreground. Models fitted to the halo with the substructured bubbles are tested in the \SGnsub\ fits with substructured bubbles, and models from the other four halo foregrounds in the \SGninp\ fits with the inpainted bubbles. A fit with substructured bubbles thus tests \SGnFIREsub\ FIRE-2 models, \SGnANAsub\ analytic models with baryons and \SGnDMOsub\ without, and a fit with the inpainted bubbles tests \SGnFIREinp, \SGnANAinp\ and \SGnDMOinp\ (\cref{tab:halo}). The \rhosq\ reference is tested in the same way, as the comparison with velocity-independent annihilation: that of the foreground with substructured bubbles in the former fits and that of the flat-bubbles foreground in the latter.

Each accepted model has the channel and mass of its best halo fit. For \SGnaltpairsF\ of the \SGnFIREsub\ FIRE-2 pairs fitted with substructured bubbles (all pairs of Thelma, those of m12w up to $\SGaltvmaxw\kms$ and those of m12m up to $\SGaltvmaxm\kms$) and for \asword{\SGnaltpairsD} pairs without baryons (the cored halo at \SGaltvD\,km\,s$^{-1}$) I also test other channels and masses: those whose halo fit lies within 4 of the best fit of the pair, in the measure of \cref{eq:d}. This adds \SGnaltall\ models to the FIRE-2 class and \XDaltD\ to the halos without baryons; no such models were tested for the analytic class. The rule is relative to the best fit of the pair and not to the \rhosq\ reference, so \SGnaltbelowF\ of the added FIRE-2 models and \SGnaltbelowD\ of the others have $d<-4$ (down to $-\SGaltdminabs$), with $d$ estimated from the second-order expansion of the halo likelihood by which they were selected. All added models are tested in the three fits with substructured bubbles, both bulges and \SgrA\ fitted, and the twenty with the lowest tension there, counted over both classes together, are tested in each of the other fits with the same interstellar-emission model (\cref{app:calib:rule}). They count as models of their class in the rule of \cref{sec:stat}. In total the test evaluates \SGnfits\ combinations of a model and a fit.

Every model is tested with its channel spectrum in all \SGndesc\ fits. For the reason given in \cref{sec:halofix}, the models with baryons are also tested with the halo-anchored spectrum and with the lowered spectrum, again in all \SGndesc\ fits. The halos without baryons and the \rhosq\ reference, which serve as contrast and as comparison, are tested with the channel spectrum only.

A change of spectrum requires no new fit to the data. The energy bins are fitted independently and the sky map of a model in a bin does not depend on its spectrum, so if the signal in bin $b$ is multiplied by $r_b$, the likelihood profile of that bin (\cref{eq:Sb}) becomes $S_b(r_b\lambda)$ exactly. Fits made with the modified signal reproduce the rescaled profiles (\cref{app:calib:spectra}). The calibration of \cref{sec:stat} is repeated in full, with realizations drawn from the model with the spectrum under test.

The ratios $r_b$ were measured with the substructured bubbles in the halo foreground, which is the flat-bubbles foreground with its bubbles template split into three components. The other foregrounds whose models are tested in the fits with the inpainted bubbles differ from it in further components. In those fits the anchored and lowered spectra are therefore applied to the models of the flat-bubbles foreground only, and the verdict of a class with these spectra rests on that part of the class (\cref{app:calib:spectra}).

\subsection{The tension, its calibration and the verdict of a class}\label{sec:stat}

For each energy bin and each $\lambda\ge0$ I maximize the likelihood over the background normalizations and measure the result from its maximum over $\lambda$,
\begin{equation}
S_b(\lambda)=\ln\mathcal{L}_b\big(\hat\lambda_b,\hat{\boldsymbol\theta}_b(\hat\lambda_b)\big)-\ln\mathcal{L}_b\big(\lambda,\hat{\boldsymbol\theta}_b(\lambda)\big),
\label{eq:Sb}
\end{equation}
where $\hat{\boldsymbol\theta}_b(\lambda)$ are the normalizations that maximize the likelihood at fixed $\lambda$ and $\hat\lambda_b$ is the best-fit signal strength of the bin. I call $S_b$ the likelihood profile of the bin. The bins share no parameter, so their likelihoods multiply. I add the $S_b$ and measure the sum from its own minimum,
\begin{equation}
S(\lambda)=\sum_b S_b(\lambda)-\min_{\lambda'}\sum_b S_b(\lambda'),
\label{eq:stack}
\end{equation}
so that the stacked profile $S$ vanishes at the best-fit strength of all bins together, $\hat\lambda$, and grows away from it. The limit $\lambda_{95}$ is defined by $S(\lambda_{95})=1.355$, that is $2S=2.71$, the value that marks a one-sided 95\% upper limit for one parameter with Gaussian errors. When $\hat\lambda>0$ the equation has a second solution below $\hat\lambda$, and $\lambda_{95}$ is the one above it. The \emph{tension} of a model with the GC data is
\begin{equation}
T\equiv1/\lambda_{95}.
\label{eq:T}
\end{equation}
$T=2$ means that the data allow at most half of the signal that the halo requires. $T$ is a statement about all bins together: with $T<1$ the combined limit lies above the halo-fixed strength, even if single bins prefer less signal.

If the limit had exact coverage, $T>1$ would be an exclusion at 95\% confidence. It does not have exact coverage, because many background normalizations sit at their lower bound. In the fit with the ring-based model, substructured bubbles, both bulges and \SgrA\ fitted, between 9 and 67 of the 145 templates of a bin have zero normalization. A template at zero can absorb an upward fluctuation of the data but not a downward one. The signal takes up the downward fluctuations instead, so the fitted strength is biased low and the limit is too tight (\cref{app:calib:bias}).

Every verdict is therefore calibrated. For the model under test, the description of the fit is fitted to the data with the model's signal held at $\lambda=1$, and Poisson realizations are drawn from the result. Each is analyzed exactly as the data, which gives the distribution that $T$ would have if the model were true (\cref{app:calib:rule}). If $k$ of $N$ realizations have $T$ at least as large as the value found on the data, the $p$-value is
\begin{equation}
p=\frac{k+1}{N+1},
\label{eq:p}
\end{equation}
and the model is excluded at 95\% confidence if $p<0.05$. I write \Tcrit\ for the 95th percentile of $T$ over the realizations, the threshold that the tension found on the data has to exceed.

A class of halos is excluded in a given fit if every accepted model of the class is, and the verdict of a class in a fit, for one signal spectrum, is this statement: excluded or not excluded. I call the model of a class with the lowest $T$ in a fit its least-excluded model. Because the threshold differs from model to model, the model with the largest $p$ can be a different one; I call it the deciding model, and the class is excluded if the deciding model has $p<0.05$. To find it I calibrate the least-excluded model, and then every further model whose $T$ lies below the largest threshold found so far in that fit. The class is not excluded as soon as one of its models has $p\ge0.05$. The \rhosq\ reference is given a verdict in the same way and is listed with the classes.

I use $N=300$, and $N=1000$ where a calibration that decides a verdict gives $0.02\le p\le0.10$ with the first 300. With $N$ realizations $p$ has a sampling error of $\sqrt{p(1-p)/N}$, which is \XEperr\ at $p=0.05$ and $N=1000$. A verdict whose deciding model has $p$ within two sampling errors of 0.05, $\XEpbandlo\le p\le\XEpbandhi$, is described as being at the resolution of the test and is set in parentheses in the tables of \cref{app:verdicts}.

The \SGnnull\ calibrations of the channel spectrum give thresholds between \SGtboxmin\ and \SGtboxmax\ in the fits with the $40^\circ$ box, with a median of \SGtboxmed. In the $10^\circ$ circle they are larger and differ more from model to model, between \SGtcircmin\ and \SGtcircmax\ with a median of \SGtcircmed. The anchored and lowered spectra have \XDancal\ calibrations of their own (\cref{app:calib:rule}).

Three shortcuts save calibrations. A model whose $T$ exceeds every threshold found in its fit is counted as excluded without a calibration of its own, on the assumption that its own threshold would not be larger (\cref{app:calib:rule} lists the models for which this holds only within their class). A model with $T<1$ is counted as not excluded, since the limit itself allows it; this can only withhold an exclusion, and only where the threshold is below one, which is the case for \SGnbelowone\ of the \SGnnull\ calibrations. In the fits with the $40^\circ$ box, a class whose lowest tension exceeds 6, which is \SGsixratio\ times the largest threshold calibrated there, is counted as excluded. In the $10^\circ$ circle a class is counted as excluded without calibration only if its lowest tension exceeds every threshold calibrated in the circle; this applies to \SVnTsixcirc\ classes, with $T\ge\SVTsixcircmin$.

\subsection{Simulations that test what a verdict means}\label{sec:checks}

Three further sets of simulations ask what a verdict means.

The first set gives the expectation without the resonant signal. For 18 combinations of a fit and a model, listed in \cref{tab:calib-expected}, I draw realizations of the best-fit background, with the GC excess but without the resonant signal, and analyze them as the data (\cref{fig:expected}). They give the distributions of $T$ and of the best-fit strength $\hat\lambda$ that the test would return if the model were absent. Two numbers are read off for $T$: the fraction of such skies in which the model would be excluded, and the quantile, the fraction of them with a tension below the one found on the data.

The second set concerns selection. The least-excluded model of a class is selected on the data. For five combinations of fit and class I therefore compute, in every realization without the signal, the tension of every model of the class, and compare the minimum found on the data with the distribution of the minimum.

The third set assumes a different true sky. The calibration takes the emission model of the fit to be correct. To test this assumption I draw realizations from a \emph{different} description fitted to the data, with the resonant signal present or absent, and analyze them with the description of the fit; there are \XDnskyruns\ such runs with the channel spectrum and \asword{\XDnskylow} with the lowered spectrum (\cref{fig:mismatch,tab:calib-sky}). The alternative skies differ in the interstellar-emission model, in an added spherical template, or in the shape of the bulge, for which the stellar bar of ref.~\cite{Freudenreich:1998} replaces the boxy bulge. Three quantities are read off. The first is $p_\times$, the $p$-value of \cref{eq:p} for the tension found on the data when the realizations are those of the alternative sky with the signal. An exclusion persists under the alternative sky if $p_\times<0.05$, and it then does not rest on the emission model of the calibration. The second is the rate at which the threshold of the fit would exclude a model that is in fact present in the alternative sky. The third is the distribution of $\hat\lambda$ with and without the signal. How well each alternative describes the data is measured by the difference in $\ln\mathcal{L}$ between the two descriptions, compared on the data and on realizations of the alternative (\cref{app:calib:sky}).

%% file: sections/tab_gc.tex
\begin{table}[t]
\centering
\small
\setlength{\tabcolsep}{3pt}
\begin{tabular}{lllrrrrr}
\toprule
 & & & \multicolumn{3}{c}{$40^\circ\times40^\circ$ box} & \multicolumn{2}{c}{$10^\circ$ circle} \\
\cmidrule(lr){4-6}\cmidrule(lr){7-8}
interstellar & & & \SgrA & inner $1^\circ$ & plane & plane & plane, sources \\
emission & bubbles & GC excess & fitted & masked & masked & masked & masked \\
\midrule
ring-based & substruct. & bulges & 0 & 0 & 0 & 0 & 0 \\
 & substruct. & boxy bulge & $-$1{,}313 & $-$139 & 0 & 0 & 0 \\
 & substruct. & spherical & $-$1{,}053 & $-$335 & $-$108 & $-$6 & $+$2 \\
 & substruct. & bulges + sph. & $+$28 & 0 & $+$4 & $+$3 & $+$7 \\
 & inpainted & bulges & $+$729 & $+$715 & $-$37 & $+$103 & $+$73 \\
\midrule
GALPROP-based & substruct. & bulges & $-$12{,}415 & $-$11{,}962 & $-$2{,}011 & $-$714 & $-$295 \\
 & substruct. & boxy bulge & $-$13{,}256 & $-$11{,}962 & $-$2{,}011 & $-$714 & $-$295$^\dagger$ \\
 & substruct. & spherical & $-$12{,}113 & $-$11{,}763 & $-$1{,}590$^\dagger$ & $-$554$^\dagger$ & $-$223 \\
 & substruct. & bulges + sph. & $-$11{,}961 & $-$11{,}762 & $-$1{,}590 & $-$554 & $-$222 \\
 & inpainted & bulges & $-$11{,}726 & $-$11{,}232 & $-$1{,}713 & $-$399 & $-$137 \\
\midrule
\giem & substruct. & bulges & $+$3{,}960 & $+$3{,}918 & $+$2{,}173 & $+$196 & $+$72 \\
 & substruct. & boxy bulge & $+$3{,}960$^\dagger$ & $+$3{,}918$^\dagger$ & $+$2{,}173$^\dagger$ & $+$196$^\dagger$ & $+$72$^\dagger$ \\
 & substruct. & spherical & $+$3{,}934 & $+$3{,}901 & $+$2{,}196 & $+$173 & $+$65 \\
 & substruct. & bulges + sph. & $+$3{,}980 & $+$3{,}922 & $+$2{,}198 & $+$197 & $+$75 \\
 & inpainted & bulges & $+$4{,}212 & $+$4{,}159 & $+$2{,}328 & $+$243 & $+$106 \\
\bottomrule
\end{tabular}
\caption{The \SGndesc\ descriptions of the GC emission under which the test is made: three interstellar-emission models, five combinations of bubbles (substructured or inpainted) and excess templates (sph.: spherical), and five regions. The entries are the log-likelihood of the fit without the resonant signal, summed over the energy bins, relative to the first row of the same column; positive is a better fit. Entries in different columns refer to different data and cannot be compared, and the values are not used to select or weight descriptions. A dagger marks a description that coincides with another one in the same column (\cref{app:gc:masks}); other entries that are equal as printed differ by less than one.}
\label{tab:gcmodels}
\end{table}

%% file: sections/s5_results.tex
\section{Results}\label{sec:results}

The outcome depends on the description of the GC emission, on the region and on the spectrum given to the signal, and I summarize it for all of them before the details. In the 45 fits with the $40^\circ$ box, the analytic halos with baryons are excluded in \SVnchA\ fits with each of the three spectra; the two exceptions are GALPROP-based fits without a spherical template that mask the plane. The FIRE-2 halos are excluded in \SVnchF\ of the 45 fits with the channel spectrum, in \SVnancF\ with the halo-anchored spectrum and in \SVnlowF\ with the lowered one; the fits that do not exclude them are GALPROP-based with the channel spectrum, and GALPROP-based or ring-based with the other two. In the 30 fits with the $10^\circ$ circle, which is a weaker test, both classes are excluded in all ten fits with \giem\ and every spectrum, and in between none and \SVncmaxother\ of the ten fits with each of the other two emission models. Halos without baryons are not excluded in most fits. \Cref{sec:verdicts} gives these verdicts, \cref{sec:energies} the energies that produce them, \cref{sec:expected,sec:mismatch} the simulations that say what a verdict means, and \cref{sec:allmodels} the further descriptions of the GC that were studied with a few models only.

\subsection{Verdicts}\label{sec:verdicts}

\begin{figure}[p]
\centering
\includegraphics{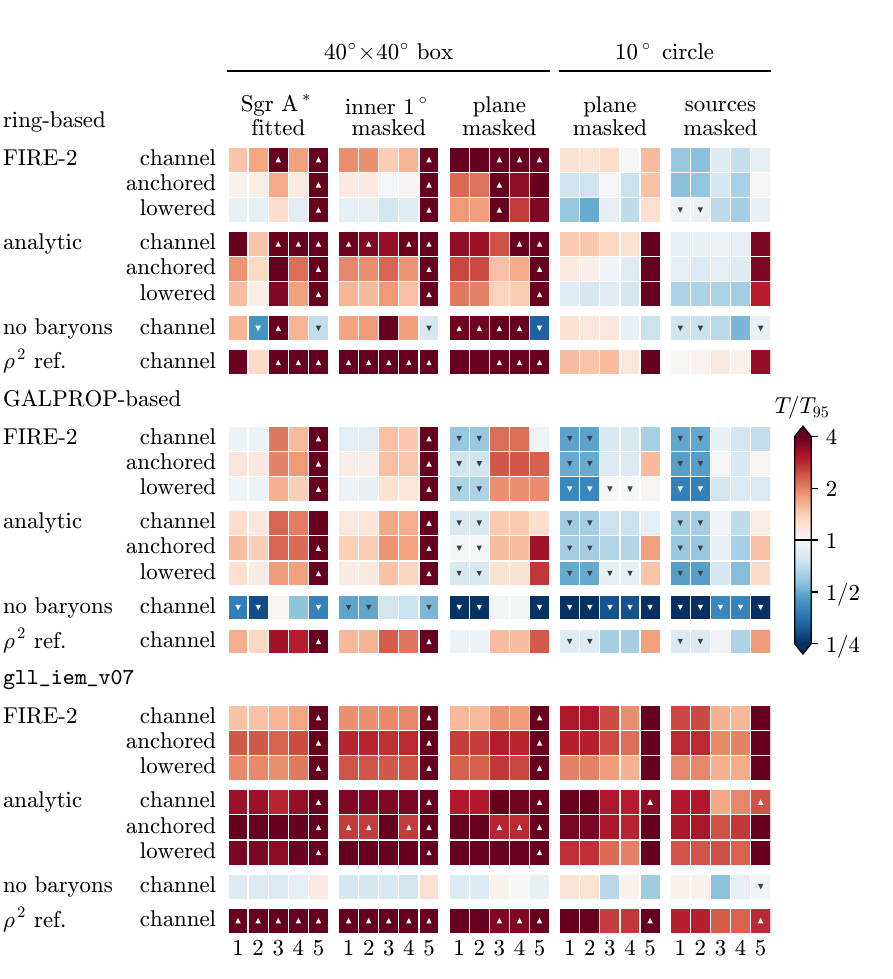}
\caption{Outcome of every fit. Each cell is one class of halos in one description of the GC emission, for one signal spectrum (channel, halo-anchored, and anchored lowered by one standard deviation; the last two are applied to the two classes with baryons only). The color is $T/\Tcrit$ of the deciding model of the class (\cref{sec:stat}); the class is excluded where $T/\Tcrit>1$ (red). The three blocks are the three interstellar-emission models, the five groups of columns the five regions, and within a group the columns are: (1) both bulges, (2) boxy bulge only, (3) spherical template only, (4) both bulges and the spherical template, all with substructured bubbles, and (5) both bulges with the inpainted bubbles. In the last group the plane and the bright sources are masked. Triangles mark cells without a calibration of their own: where $T<1$ the color shows $T$ itself (triangle down), and where $T>6$ it shows $T$ divided by the largest threshold calibrated in the same region (triangle up). The large tensions of the fifth column are discussed in \cref{sec:expected}.}
\label{fig:verdicts}
\end{figure}

\input{sections/tab_counts}

\Cref{fig:verdicts} shows the outcome of every fit, and \cref{tab:counts} counts the fits that exclude each class. The color of a cell is the ratio $T/\Tcrit$ for the deciding model of the class, which in most cells is its least-excluded model (\cref{sec:stat,app:verdicts}). The class is excluded at 95\% confidence where the ratio exceeds one. For \XEnnearch\ of the calibrated verdicts with the channel spectrum, \XEnnearanc\ with the anchored and \XEnnearlow\ with the lowered one, $p$ lies within two sampling errors of 0.05 (\cref{sec:stat}); they are marked in \cref{app:verdicts}, and footnotes give the numbers for those that the text refers to individually.

I begin with the channel spectrum in the $40^\circ$ box. Both classes with baryons are excluded in all \SVnboxFring\ fits with the ring-based model and in all \SVnboxFgiem\ fits with \giem. With the GALPROP-based model the analytic class is excluded in \SVnboxAgal\ of the 15 fits and the FIRE-2 class in \SVnboxFgal. Six of the seven GALPROP-based fits that do not exclude FIRE-2 have substructured bubbles and no spherical template. In the two of them that mask the plane the limit itself allows both classes ($T=\SVgalPmTfire$ for FIRE-2 and \SVgalPmTana\ for the analytic class). In the four that keep the plane the analytic class is excluded and FIRE-2 is not, with $T$ between \SVgalkeepTmin\ and \SVgalkeepTmax\ and $p$ between \SVgalkeeppmin\ and \SVgalkeeppmax. The seventh is the fit with the inpainted bubbles and the plane masked ($T=\SVgalinpT$, $p=\SVgalinpp$).

Of the 90 cells of these two classes in the $40^\circ$ box, \SVncalexclbox\ are excluded by a calibration, with $T/\Tcrit$ between \SVratioexclmin\ and \SVratioexclmax, and \SVnsixexclbox\ by a tension above 6. One model recurs in the following subsections: the least-excluded FIRE-2 model of the first description of \cref{tab:gcmodels}, with the ring-based model, substructured bubbles, both bulges and \SgrA\ fitted. It is Thelma at $\vR=\SVleastvR\kms$ with transversely polarized $W$ and $Z$ at \SVleastm\,GeV, and it has $T=\SVleastT$ against a threshold of $\Tcrit=\SVleastTcrit$ and $p=\SVleastp$, the smallest value that 300 realizations can give. In the same fit the four benchmark models of \cref{tab:bench} have $T$ between \SVbTthelma\ and \SVbTcoredlo, and the \rhosq\ reference has $T=\SVbTref$.\footnote{With \SgrA\ fitted the tension of the \rhosq\ reference depends on the resolution of its map: smoothing the map by a Gaussian of width $\XHsiga^\circ$ or $\XHsigb^\circ$ raises it by factors of \XHrefPFsa\ and \XHrefPFsb, because the unsmoothed cusp exchanges counts with the \SgrA\ source. The tensions of the resonant models change by at most \XHresBenchF\% there (\cref{app:validation:resolution}).}

The other two spectra test a model only at the energies at which the halo excess is measured (\cref{sec:halofix}). A class that is excluded with the anchored spectrum and not with the lowered one is excluded at the measured halo flux, and allowed only if the halo flux is lower than measured by one standard deviation in every bin, a shift of its overall level by \SHcohshift\ standard deviations.

For the analytic class the spectrum makes no difference in the $40^\circ$ box: the same \SVnchA\ fits exclude it with each of the three, and where the verdict rests on a calibration, $p\le\SVancpmaxA$ with the anchored spectrum and $p\le\SVlowpmaxA$ with the lowered one. For FIRE-2 it makes none with \giem, where all 15 fits exclude with all three spectra. With the other two emission models the verdict for FIRE-2 changes with the spectrum in \SVnFdiffbox\ fits, most of which form two families. The first consists of the \SVringkeeplown\ ring-based fits with substructured bubbles and bulge templates (both bulges, the boxy bulge only, or both bulges and the spherical template) that keep the plane, with \SgrA\ fitted or masked. They exclude FIRE-2 with the channel and with the anchored spectrum, and not with the lowered one ($p=\SVringkeeplowpmin$--$\SVringkeeplowpmax$). The second consists of the \SVgalfourlown\ GALPROP-based fits with substructured bubbles and without a spherical template that keep the plane, named above. They do not exclude FIRE-2 with the channel spectrum, exclude it with the anchored spectrum ($p=\SVgalfourancpmin$--$\SVgalfourancpmax$) and do not exclude it with the lowered one ($p=\SVgalfourlowpmin$--$\SVgalfourlowpmax$). Two single fits complete the list. The ring-based fit with the spherical template only and the inner $1^\circ$ masked excludes FIRE-2 with the channel spectrum only.\footnote{With the anchored spectrum this verdict is at the resolution of the test: $T=\SVringSMancT$ against $\Tcrit=\SVringSMancTcrit$, $p=\SVringSMancp$.} The GALPROP-based fit with the inpainted bubbles and the plane masked excludes FIRE-2 with the two anchored spectra and not with the channel spectrum; its least-excluded model with the channel spectrum comes from a halo fit with a different foreground, to which the anchored spectra are not applied (\cref{sec:spectra}). In every other fit with the $40^\circ$ box the three spectra give the same verdict for FIRE-2.

The $10^\circ$ circle is a weaker test: the region is smaller and the thresholds are larger (\cref{sec:stat}). With \giem\ both classes are excluded in all ten fits with each spectrum. With the ring-based model the channel spectrum excludes FIRE-2 in the five fits that keep the sources\footnote{In one of the five, with both bulges and the spherical template, the exclusion is at the resolution of the test (\cref{sec:stat}): all \SVcircBSFn\ calibrated models have $p<0.05$, and for the one with the largest $p$, \SVcircBSFk\ of \SVcircBSFN\ realizations reach its tension ($T=\SVcircBSFT$, $\Tcrit=\SVcircBSFTcrit$, $p=\SVcircBSFfrac$).} and in none of the five that mask them, and the analytic class in \SVncchAring\ fits. The anchored spectrum excludes FIRE-2 in \SVncancFring\ ring-based fits and the lowered one in \SVnclowFring; for the analytic class the numbers are \SVncancAring\ and \SVnclowAring. These exclusions occur mainly with the inpainted bubbles: with the substructured bubbles the anchored spectrum excludes FIRE-2 in none of the eight ring-based fits and the analytic class in \SVncancAringsub, and the lowered spectrum excludes neither class. With the GALPROP-based model FIRE-2, which no fit excludes with the channel spectrum, is excluded in \SVncancFgal\ fits with the anchored spectrum and in \SVnclowFgal\ with the lowered one, and the analytic class in \SVncchAgal, \SVncancAgal\ and \SVnclowAgal\ fits with the three spectra; all but one of these exclusions belong to the two fits with the inpainted bubbles, in which the anchored and lowered spectra are applied to the models of one halo foreground only (\cref{sec:spectra}). Several of the verdicts with the anchored and lowered spectra are at the resolution of the test: \SVcnearanc\ of the \SVcanctot\ exclusions of FIRE-2 with the anchored spectrum in the fits with these two emission models have $p$ between \SVcnearpmin\ and \SVcnearpmax, and one of the two with the lowered spectrum has $p=\SVcnearlowp$.

The fits with the inpainted bubbles, the fifth column of each group in \cref{fig:verdicts}, give the largest tensions. The one of them that was simulated without the signal, the ring-based fit with \SgrA\ fitted, returns a tension above every realization (\cref{sec:expected}). Its large tension reflects a residual of the data with the shape of the signal and not the sensitivity of the fit, and the other tensions of that column should be read with this in mind.

The \rhosq\ reference has no resonance and serves as the comparison with a conventional annihilation signal of the same halo. It is excluded in the same fits with the $40^\circ$ box as the analytic class, and in \SVncircRring, \SVncircRgal\ and \SVncircRgiem\ of the ten fits with the $10^\circ$ circle for the three emission models. Halos without baryons are excluded in \SVnboxDring, \SVnboxDgal\ and \SVnboxDgiem\ of the 15 fits with the $40^\circ$ box, and are not excluded in \SVdmnot\ of the 75 fits. The reason is the one given in \cref{sec:Q,sec:prediction}: at the resonance velocities that the halo accepts, their cold centers are below the resonance window, and the GC signal is a small fraction of the \rhosq\ expectation. The verdicts of this class are decided by \SVdmn\ models, \SVdmngluon\ of which annihilate to gluons at $\vR=\SVdmvrmin$--$\SVdmvrmax\kms$ (\cref{app:accdmo}).

\subsection{Which energies decide}\label{sec:energies}

\begin{figure}[t]
\centering
\includegraphics{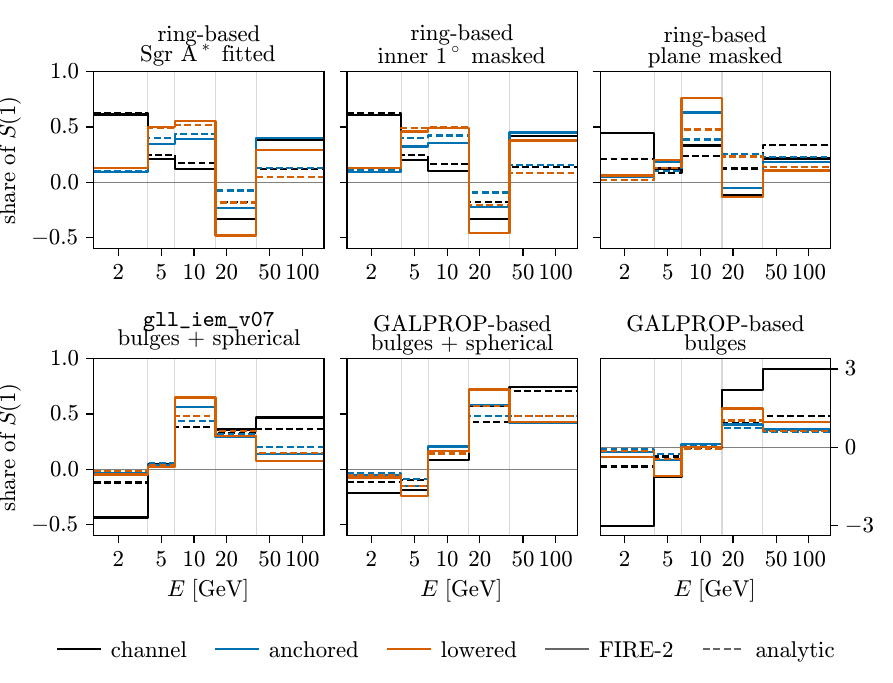}
\caption{Share of five energy bands in $S(1)$, the stacked log-likelihood difference between the halo-fixed and the best-fit signal strength, for the three signal spectra (colors) and for the model of each class that is least excluded with the channel spectrum (solid: FIRE-2; dashed: analytic). The bands are 1.19--3.75, 3.75--6.67, 6.67--15.8, 15.8--37.5 and 37.5--158\,GeV. All six fits have the $40^\circ$ box and substructured bubbles. Upper row: ring-based fits with both bulges, in three regions. Lower row: fits with \SgrA\ fitted and the templates named in the titles. Negative shares are bands that are fitted better with the halo-fixed strength; the shares of a fit sum to one, and where positive and negative contributions nearly cancel, individual shares exceed one in size, as in the last panel, which has its own vertical scale.}
\label{fig:energies}
\end{figure}

The stacked profile of \cref{eq:stack} is a sum over energy bins, so an exclusion can be traced to the bins that produce it. Its value at the halo-fixed strength, $S(1)=\sum_b[S_b(1)-S_b(\hat\lambda)]$, measures how strongly all bins together disfavor that strength relative to the best fit $\hat\lambda$. I call the part of the sum that comes from a group of bins, divided by $S(1)$, the share of those bins. A negative share belongs to bins that are fitted better by the halo-fixed strength than by $\hat\lambda$. \Cref{fig:energies} shows the shares in six fits, for the model of each class that is least excluded with the channel spectrum.

In the ring-based fits that keep the plane, the channel spectrum is excluded by the energies below 6.67\,GeV. These bins carry \SVshRlowmin--\SVshRlowmax\ of $S(1)$, while the bins at 15.8--37.5\,GeV, which contain the halo excess, have a negative share (\SVshRexcmin\ to \SVshRexcmax). The models are thus excluded by the flux that the channel spectrum places at a few GeV, where the halo shows no excess (\cref{sec:halofix}), and not at the energies of the excess. This is the reason for testing the anchored spectra. With them, the same fits exclude from 3.75--15.8\,GeV: this range has a share of \SVshRmidancmin--\SVshRmidancmax\ with the anchored spectrum and \SVshRmidlowmin--\SVshRmidlowmax\ with the lowered one, and 15.8--37.5\,GeV remains negative. In the ring-based fit with the plane masked, 6.67--15.8\,GeV alone carries \SVshPmmin--\SVshPmmax\ with the anchored spectra. With \giem\ and with the GALPROP-based model the tension comes from above 6.67\,GeV with all three spectra, and with the GALPROP-based model the bins below 6.67\,GeV have negative shares.

The role of the two GC bins below 2.11\,GeV, which lie below the energies used by the halo fit and carry no signal with the anchored spectra, can be tested directly. The profiles $S_b$ are stored for each bin, for the data and for every realization, so the channel-spectrum test can be repeated without these two bins and calibrated on the same realizations (\cref{app:restricted}). In the $40^\circ$ box no exclusion of a class with baryons is lost, and some are gained: FIRE-2 is then excluded in \SVresgalF\ GALPROP-based fits instead of \SVnboxFgal, and halos without baryons in \SVresDring, \SVresDgal\ and \SVresDgiem\ of the 15 fits with the three emission models instead of \SVnboxDring, \SVnboxDgal\ and \SVnboxDgiem. This is the direction that \cref{fig:energies} suggests for the GALPROP-based fits, where the lowest bins have negative shares: they favor the halo-fixed strength, and the limit is stronger without them. In the $10^\circ$ circle the change goes the other way, and the lowest bins carry the exclusions: without them FIRE-2 is excluded in \SVrescircFres\ of the ten ring-based fits instead of \SVrescircFall.

\subsection{Expected limits without the signal}\label{sec:expected}

\begin{figure}[t]
\centering
\includegraphics{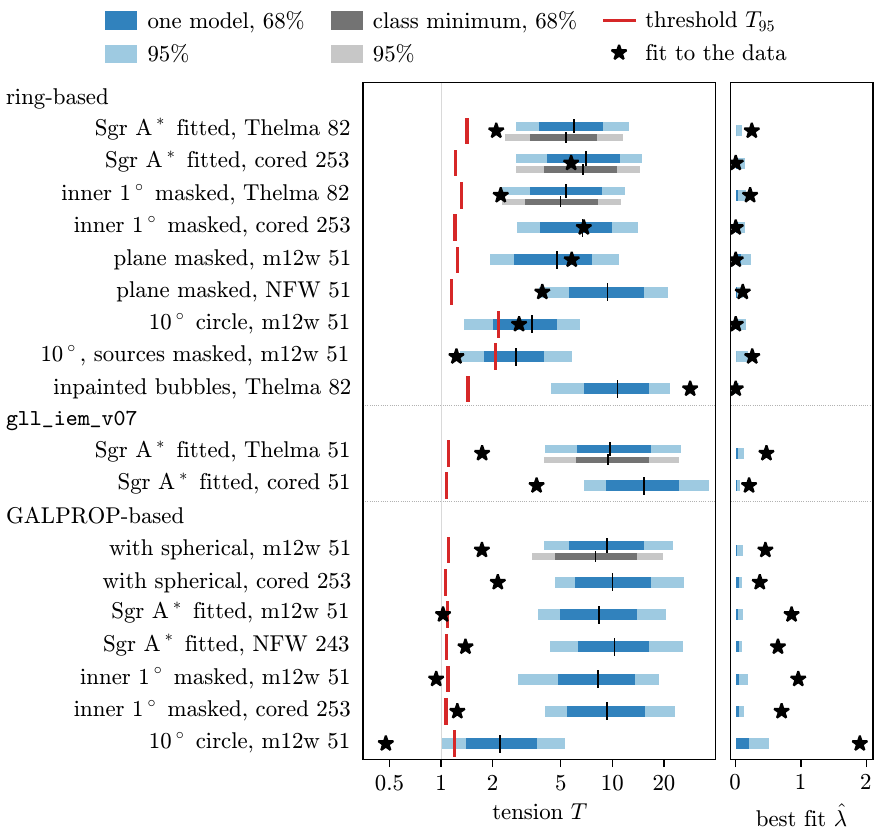}
\caption{Expected and observed limits. Blue bands: 68\% and 95\% ranges of the tension (left) and of the best-fit signal strength (right) in realizations without the resonant signal, for one model per row; the black tick is the median. A row is labeled by its region or templates and by its model, given as halo and $\vR$ in km\,s$^{-1}$: Thelma and m12w are FIRE-2 halos, ``cored'' and ``NFW'' analytic halos with baryons (full specification in \cref{tab:calib-expected}). Gray bands: the same for the smallest tension within the class, shown in the \SVsnrows\ rows for which every model of the class was fitted to each realization. The red line is the threshold $\Tcrit$ calibrated with the signal present, and the star is the value obtained in the fit to the Fermi-LAT data. Rows are grouped by interstellar-emission model; all fits have both bulges, and substructured bubbles unless noted. The \giem\ fits and the GALPROP-based fits labeled ``with spherical'' include the spherical template and have \SgrA\ fitted.}
\label{fig:expected}
\end{figure}

\Cref{fig:expected} compares the tension found on the data with the distribution expected if the resonant signal is absent, obtained from realizations of the best-fit background of each fit, GC excess included (\cref{sec:checks}). A tension in the lower tail of this distribution means a limit that is weaker than the fit would typically give without a signal, and a tension above it means that the data disfavor the signal more strongly than noise allows. The numbers for every row are in \cref{tab:calib-expected}.

The test has the power to exclude. In all \SVenbox\ runs with the $40^\circ$ box the model would be excluded in every realization without the signal. In the three runs with the $10^\circ$ circle it would be excluded in \SVepowR, \SVepowRps\ and \SVepowG\ of them.

In the ring-based fits with substructured bubbles most tensions found on the data are typical of a sky without the resonant signal. Three rows lie in the lower tail: the analytic model of the plane-masked fit (quantile \SVeqAPm), m12w in the $10^\circ$ circle with the sources masked (\SVeqFRps), and the least-excluded FIRE-2 model. With \SgrA\ fitted its tension of \SVleastT\ compares with an expected range of \SVeFFlo--\SVeFFhi\ (95\%), which puts it at the quantile \SVeqFF, with a best fit of $\hat\lambda=\SVelamFF$; with the inner $1^\circ$ masked the quantile is \SVeqFM\ and $\hat\lambda=\SVelamFM$. This model was selected as the minimum over its class, so the comparison is repeated with the smallest tension of the class in each realization. This requires fitting every model of the class to each realization and was done for \SVsnrows\ rows of \cref{fig:expected} (gray bands). The quantiles become \SVsqFF\ (\SVsnFF\ of \SVsN\ realizations) and \SVsqFM\ (\SVsnFM\ of \SVsN). For FIRE-2 in these two fits, which share most of their data, the limit is therefore weaker than expected without the resonant signal, at quantiles of one to two percent. The halo-fixed strength is excluded in both ($p=\SVleastp$), and the best fit is about a quarter of it. I report this as a property of these fits and do not interpret it as evidence for a signal.

With \giem\ and with the GALPROP-based model the tension found on the data lies below all \SVsN\ realizations without the signal in each of the \SVeIGn\ runs, and the best fit is at $\hat\lambda=\SVeIGlammin$--$\SVeIGlammax$ in the $40^\circ$ box and at \SVeGcirclam\ in the $10^\circ$ circle. \Cref{sec:mismatch} shows that a mismatch of the emission model produces limits of this kind, and I do not interpret the positive $\hat\lambda$ as a detection either.

The ring-based fit with the inpainted bubbles shows the opposite. Its tension of \SVeinpT\ lies above all realizations without the signal, 95\% of which are below \SVeinphi. The data there disfavor the signal more strongly than the noise allows, which points to a negative residual with the shape of the signal.

\subsection{A different true sky}\label{sec:mismatch}

\begin{figure}[p]
\centering
\includegraphics{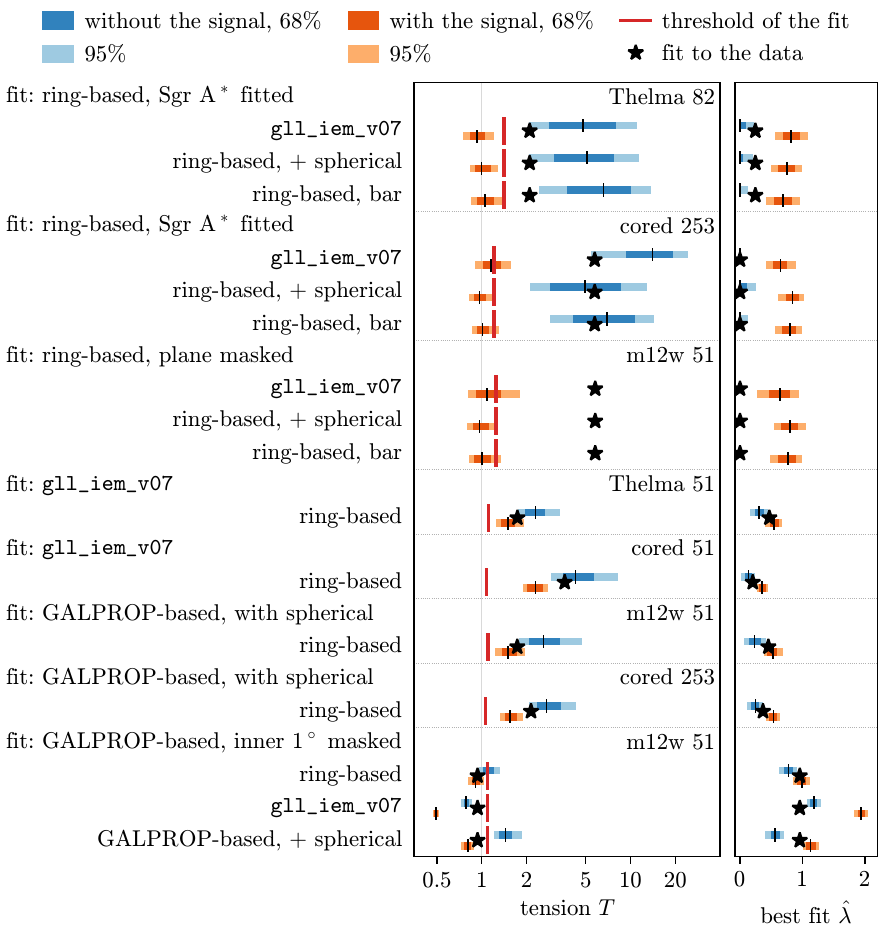}
\caption{Fits to realizations of a different true sky. Each group is one fit (heading on the left) and one model (inside the panel, named as in \cref{fig:expected}), and each row is one alternative sky from which the realizations are drawn. The bands contain 68\% and 95\% of the realizations without (blue) and with (orange) the resonant signal, and the black ticks are the medians. Left: tension; right: best-fit signal strength. The star is the value obtained in the fit to the Fermi-LAT data, the tension on the left and the best-fit strength $\hat\lambda$ on the right, and the red line is the threshold calibrated in the fit itself. The alternative sky \giem\ contains both bulges and the spherical template; ``+ spherical'' adds the spherical template to the description of the fit, and ``bar'' replaces the boxy bulge by a stellar bar. For the plane-masked fit only realizations with the signal were drawn.}
\label{fig:mismatch}
\end{figure}

The calibration takes the emission model of the fit to be the true one. \Cref{fig:mismatch} shows what a fit returns when it is not: realizations are drawn from another description fitted to the data, with the resonant signal absent or present at $\lambda=1$, and analyzed with the description of the fit (\cref{sec:checks}). An exclusion persists under the alternative sky if $p_\times<0.05$, with $p_\times$ the $p$-value of the tension found on the data among the realizations that contain the signal. The models are the least-excluded models of their class in the fit concerned, except where a benchmark of \cref{tab:bench} is named.

The outcome is the following. The exclusions obtained with the ring-based model persist under each of the three alternative skies tested, for both classes. The exclusions of FIRE-2 obtained with \giem\ and with the GALPROP-based model do not persist under the one alternative sky tested for them, a ring-based one, while those of the analytic class do. The GALPROP-based fit tested that does not exclude FIRE-2 would not exclude it under a \giem\ sky without the signal either. The three analyses were thus not tested against the same skies, and the statements rest on one or two models per analysis and on alternative skies that are smooth models fitted to the data. They bound the effect of the mismatches tested, not of every possible one. \Cref{tab:calib-sky} lists $p_\times$, the rate at which the threshold of the fit excludes a model that is present, and the best-fit strengths for every run.
The first analysis is the ring-based one, with substructured bubbles and both bulges. With \SgrA\ fitted, the least-excluded FIRE-2 model and the cored halo at $253.3\kms$ were tested against three alternative skies: \giem\ with both bulges and the spherical template, the ring-based model with the spherical template added, and the ring-based model with a stellar bar in place of the boxy bulge. With the plane masked, m12w was tested against the same three, with the channel and with the lowered spectrum. In all cases the exclusion persists, with $p_\times=\SVxpmin$. Under the \giem\ sky the threshold of the fit is too low for the cored halo and for m12w: it would exclude a model that is present in \SVxRAfegiem\ and \SVxRPfegiem\ of the realizations instead of 0.05. The tensions found on the data nevertheless lie far above the whole distribution (\cref{fig:mismatch}).

The second analysis is the one with \giem, both bulges, the spherical template and \SgrA\ fitted, tested against the ring-based sky with both bulges. Its least-excluded FIRE-2 model has $T=\SVxIFT$ against a threshold of \SVxIFTcrit. If the sky is ring-based and contains the signal, a tension as large as the one found occurs with $p_\times=\SVxIFp$: the exclusion does not persist, and the threshold of the fit would exclude the model in every realization. For the least-excluded analytic model ($T=\SVxIAT$) the exclusion persists, with $p_\times=\SVxIAp$. A ring-based sky without the resonant signal makes this fit return a positive signal, with a median $\hat\lambda$ of \SVxIFlam\ for the FIRE-2 model and \SVxIAlam\ for the analytic one.

The third analysis is the GALPROP-based one. With both bulges, the spherical template and \SgrA\ fitted, the result against the ring-based sky is the same as for \giem: the exclusion of the least-excluded FIRE-2 model ($T=\SVxGFT$, threshold \SVxGFTcrit) does not persist ($p_\times=\SVxGFp$), that of the cored halo at $253.3\kms$ does ($p_\times=\SVxGAp$), and without the signal the median $\hat\lambda$ is \SVxGFlam\ and \SVxGAlam. The GALPROP-based fit with both bulges and the inner $1^\circ$ masked does not exclude FIRE-2 ($T=\SVxGMT$ against \SVxGMTcrit). This outcome does not distinguish a sky with the signal from one without. A ring-based sky with the signal is compatible with it ($p_\times=\SVxGMringp$). A \giem\ sky without any resonant signal makes the fit return a median $\hat\lambda$ of \SVxGMgiemlam, and the fit then excludes the model in no realization. Under a GALPROP-based sky with the spherical template added, the tension found on the data lies between the two cases: below every realization without the signal, and at $p_\times=\SVxGMsphp$ with it.

The difference in log-likelihood between the alternative description and that of the fit can be compared on the data and in the realizations (\cref{tab:calib-sky}). For the alternative skies with a different interstellar-emission model, the data give between \SVxdlratmin\ and \SVxdlratmax\ of the difference found in realizations of that sky, or a difference of the opposite sign. None of these skies reproduces the data in this respect, and I use them to bound the effect of a mismatch and not to choose between the emission models.

\subsection{Further descriptions of the Galactic Center}\label{sec:allmodels}

Besides the 75 descriptions tested with every accepted model, further descriptions were studied with the four benchmark models of \cref{tab:bench} and the \rhosq\ reference only, and without calibration, so that their tensions are not verdicts. \Cref{tab:allmodels} lists all of them. For scale, the thresholds calibrated with the channel spectrum in the $40^\circ$ box lie between \SGtboxmin\ and \SGtboxmax. Two kinds answer questions that the 75 descriptions leave open (\cref{sec:gcmodels}), and I report them here; the others are compared with the matching descriptions in \cref{app:moredesc}.

\begin{table}[t]
\centering
\small\setlength{\tabcolsep}{4pt}
\begin{tabular}{p{0.43\textwidth}lll}
\toprule
description of the GC emission & excess & halo models & results \\
\midrule
the 75 descriptions of \cref{tab:gcmodels} & yes & all accepted & \cref{fig:verdicts}, \cref{app:verdicts} \\
\midrule
stellar bar in place of the boxy bulge~\cite{Freudenreich:1998,Dwek:1995} (ring-based, $40^\circ$ box) & yes & benchmarks & \cref{app:moredesc} \\
no bulges, NFW ($\gamma=1.0$) excess template (ring-based, $40^\circ$ box) & yes & benchmarks & \cref{app:moredesc} \\
GALPROP-based, $10^\circ$ circle with the plane kept & yes & benchmarks & \cref{app:moredesc} \\
\midrule
ring-based, $40^\circ$ box, both bulges removed & no & benchmarks & this section \\
\midrule
signal with the morphology of an NFW profile as the only excess component (ring-based, $40^\circ$ box) & the signal & benchmarks & this section \\
signal with the morphology of the spherical template as the only excess component ($10^\circ$ circle, plane masked) & the signal & benchmarks & this section \\
\bottomrule
\end{tabular}
\caption{Every description of the GC emission studied, with the set of halo models it was tested with. The second column says whether a template for the GC excess is part of the background. ``Benchmarks'' are the models of \cref{tab:bench} and the \rhosq\ reference, tested without calibration; the descriptions of the last two blocks were fitted without the cored halo at $223.0\kms$. The descriptions of the second block are compared with the matching descriptions of \cref{tab:gcmodels} in \cref{app:moredesc}.}
\label{tab:allmodels}
\end{table}

The first kind is a fit without any template for the GC excess. In the ring-based fit with substructured bubbles and \SgrA\ fitted, removing both bulge templates lowers the log-likelihood of the background fit by \SVnobulgedl. What happens to the tension depends on the model. It rises from \SVbTthelma\ to \SVnbwithoutthelma\ for Thelma and from \SVbTcoredhi\ to \SVnbwithoutcored\ for the cored halo at $253.3\kms$. It falls from \SVbTmw\ to \SVnbwithoutmw\ for m12w and from \SVbTref\ to \SVnbwithoutref\ for the \rhosq\ reference, with best fits of $\hat\lambda=\SVnblammw$ and \SVnblamref: in these two fits the signal takes over part of the emission that the bulge templates had described (\cref{app:moredesc}). Removing the excess template therefore neither weakens nor strengthens the exclusion in general.

The second kind gives the signal itself the morphology of the GC excess and includes no other excess template. This tests a different hypothesis from the one of this paper, in which the morphology of the signal at the GC follows from the halo profile and the resonance (\cref{sec:Q}). With the morphology of an NFW profile in the ring-based fit with the $40^\circ$ box, the four models fitted have $T=\SVrsfitmin$--$\SVrsfitmax$ with \SgrA\ fitted and $T=\SVrsmaskmin$--$\SVrsmaskmax$ with the inner $1^\circ$ masked. A signal of this shape at the halo-fixed strength is thus about as large as the limit when \SgrA\ is fitted, and several times larger than the limit when the inner $1^\circ$ is masked; \cref{app:validation:resolution} shows for the \rhosq\ reference that a cusp and the source at the center exchange counts when the source is fitted. With the morphology of the spherical template in the $10^\circ$ circle with the plane masked, the models have $T=\SVrscircringmin$--$\SVrscircringmax$ with the ring-based model and $T=\SVrscircgalmin$--$\SVrscircgalmax$ with the GALPROP-based one.

%% file: sections/tab_counts.tex
\begin{table}[t]
\centering
\small\setlength{\tabcolsep}{4pt}
\begin{tabular}{llcccccccc}
\toprule
 & & \multicolumn{4}{c}{$40^\circ\times40^\circ$ box} & \multicolumn{4}{c}{$10^\circ$ circle} \\
\cmidrule(lr){3-6}\cmidrule(lr){7-10}
class & spectrum & ring & GALPROP & \giem & all & ring & GALPROP & \giem & all \\
\midrule
FIRE-2 & channel & 15 & 8 & 15 & 38 & 5 & 0 & 10 & 15 \\
 & anchored & 14 & 13 & 15 & 42 & 2 & 3 & 10 & 15 \\
 & lowered & 8 & 9 & 15 & 32 & 1 & 1 & 10 & 12 \\
\midrule
analytic & channel & 15 & 13 & 15 & 43 & 6 & 1 & 10 & 17 \\
 & anchored & 15 & 13 & 15 & 43 & 4 & 2 & 10 & 16 \\
 & lowered & 15 & 13 & 15 & 43 & 2 & 2 & 10 & 14 \\
\midrule
\multicolumn{2}{l}{without baryons} & 11 & 1 & 3 & 15 & 3 & 0 & 5 & 8 \\
\multicolumn{2}{l}{\rhosq\ reference} & 15 & 13 & 15 & 43 & 10 & 2 & 10 & 22 \\
\bottomrule
\end{tabular}
\caption{Number of fits that exclude each class at 95\% confidence, for each signal spectrum: the channel spectrum, the halo-anchored spectrum, and the anchored spectrum lowered by one standard deviation. The last two are applied to the two classes with baryons only (analytic: analytic halos with baryons); the rows for halos without baryons and for the \rhosq\ reference are for the channel spectrum. Left: the 45 fits with the $40^\circ$ box, 15 for each interstellar-emission model (ring: ring-based; GALPROP: GALPROP-based). Right: the 30 fits with the $10^\circ$ circle, 10 for each model.}
\label{tab:counts}
\end{table}

%% file: sections/s6_discussion.tex
\section{Discussion}\label{sec:discussion}

\subsection{What the results mean for the resonant explanation}\label{sec:meaning}

A resonance hides the GC only in a halo whose center is much colder or much hotter than its outer parts (\cref{sec:Q}). Below the resonance window the weight is exponentially small; above it the weight falls only as the inverse cube of the dispersion, so that a tenfold suppression needs a center more than twice as hot as the outer halo. The halos with baryons considered here have neither kind of center (\cref{sec:change}), and every accepted model with baryons predicts a GC signal within a factor of about two of that of velocity-independent annihilation in the same halo (\cref{sec:prediction}). For these halos the resonance removes the conflict with dwarf galaxies but not the signal at the GC, and the question becomes whether the GC data allow a signal of that size.

For the analytic halos with baryons they do not: the class is excluded in all but two of the 45 fits with the $40^\circ$ box, with each of the three signal spectra (\cref{tab:counts}). For the FIRE-2 halos the answer depends on the description of the GC emission and on the spectrum. With \giem\ they are excluded in every fit. With the ring-based model and the $40^\circ$ box they are excluded with the channel spectrum, in all but one fit with the halo-anchored spectrum, and in about half of the fits with the lowered one. With the GALPROP-based model they are excluded in about half of its fits with the channel spectrum and in most with the halo-anchored one. The tests with a different true sky qualify this (\cref{sec:mismatch}): the exclusions obtained with the ring-based model persist under the alternative skies tried, while the FIRE-2 exclusions obtained with the other two models do not persist under a ring-based sky. The $10^\circ$ circle is a weaker test. Halos without baryons are not excluded in most fits; they are the case in which a resonance does hide the GC, and they do not describe the Milky Way.

\subsection{Emission above 10 GeV at the Galactic Center: published analyses and the fits of this paper}\label{sec:literature}

A resonant model that fits the halo predicts a definite signal at the GC: a component centered on the GC whose spectrum, like that of the halo excess, rises to about 20\,GeV, with the intensity shown in \cref{fig:prediction}. Whether the GC emission contains a component above 10\,GeV has been studied for a decade in the context of the GC excess at a few GeV. The published analyses do not agree on it, and the difference follows largely from the treatment of the Fermi bubbles at low latitudes. Ref.~\cite{Calore:2014xka} found that the spectrum of the excess does not drop to zero above 10\,GeV, also with bubbles templates that reach the GC, and ref.~\cite{Macias:2019omb} reported a component above about 10\,GeV associated with a bulge-shaped excess. Ref.~\cite{Ackermann:2017jbi} found that the excess above 10\,GeV is taken up by the bubbles once a template for them at low latitudes is included; that template is derived on the assumption that the bubbles have the same spectrum at low and at high latitudes between 1 and 10\,GeV. Ref.~\cite{DiMauro:2026}, part of whose interstellar-emission models use these bubbles templates, found the excess to be negligible above about 10\,GeV. Ref.~\cite{Macias:2019omb} also reported residuals at the level of 30\% at 11.8--158\,GeV and noted that they may come from a bubbles template derived from data at 1--10\,GeV, and ref.~\cite{ZhongCholis:2024} found little statistical difference above 10\,GeV between a spherical profile and the boxy bulge of ref.~\cite{Coleman:2020}, for lack of photons. The morphology of the bubbles within about $10^\circ$ of the plane has not been identified~\cite{Cholis:2026}. The test of this paper uses two of these descriptions of the bubbles, the components of ref.~\cite{Cholis:2026} and the template of ref.~\cite{Ackermann:2017jbi} in the version of ref.~\cite{Macias:2019omb} (\cref{sec:gcmodels}).

In the fits of this paper that keep the Galactic plane, the spherical template, fitted without the resonant signal, stays below the faintest prediction of a halo with baryons at the energies of the halo excess: at $5^\circ$ from the GC it reaches at most \SPsphratiomax\ of that prediction at 15.8--21.1\,GeV, under any of the three interstellar-emission models. With the plane masked it is less constrained and exceeds the faintest prediction in some fits (\cref{app:gc:spherical}).

The exclusions of \cref{sec:results} do not rest on this comparison. They use the map of each model over the whole energy range of the test, and in the ring-based fits that keep the plane they come from below 15.8\,GeV, while the bins at 15.8--37.5\,GeV, which contain the halo excess, are fitted better with the halo-fixed strength than with the best-fit strength of all bins (\cref{sec:energies}). The bubbles matter as well. The fits with the inpainted bubbles return the largest tensions, and in the one of them that was simulated without the signal the data have a deficit with the shape of the signal (\cref{sec:expected}); in the ring-based fits with substructured bubbles and both bulges that keep the plane, the least-excluded FIRE-2 model has instead a best-fit strength of about a quarter of the halo-fixed one. The two kinds of fit also test models from different halo foregrounds (\cref{sec:spectra}), so the difference is not one of the template alone. The energies that decide and the dependence on the bubbles both show that the templates used here do not pin down the emission near 20\,GeV at low latitudes.

\subsection{Limitations of the test}\label{sec:limitations}

The first group of limitations concerns the prediction. The rate assumes an isotropic Maxwellian velocity distribution with the local dispersion. A narrow resonance probes the distribution at one relative velocity, so that anisotropy or a non-Maxwellian tail would change the resonant weight, most strongly where $\vR$ lies in the tail of the distribution. What the test relies on is less than the exact shape. It is that the relative-velocity distribution within a few degrees of the GC is neither much colder nor much hotter than at the radii that dominate the halo region (\cref{sec:change}). The FIRE-2 profiles are not resolved inside $\Srmindeg$ from the GC, where the prediction uses a constant density and a lower bound on the resonant weight. For \asword{\XAgcnmodels} FIRE-2 models, continuing the density inward changes the tension by factors of \XAgcratioRingF, \XAgcratioRingM\ and \XAgcratioGalM\ in the three fits tried; the \asword{\XAgcncal} cases that were calibrated are excluded, and the verdicts of the class rest on the profiles of the fits (\cref{app:fireinner}). For the cuspiest analytic profiles $Q$ in the unmasked $40^\circ$ box depends on how the innermost profile is treated, and much less so with the inner $1^\circ$ or the plane masked (\cref{app:Q}).

The second group concerns the normalization to the halo. The uncertainty of the measured halo spectrum is statistical. The lowered spectrum covers a coherent statistical shift (\cref{sec:halofix}), but not a change of the foreground model of the halo analysis beyond the five that are used. The tensions with the channel and anchored spectra carry no allowance for the uncertainty $\sigma_\lambda$ of the halo normalization. Of the \SVnsiglamcal\ exclusions of the two classes with baryons that rest on a calibration with these two spectra, \SVnsiglamch\ with the channel spectrum and \SVnsiglamanc\ with the anchored spectrum have a deciding model whose tension exceeds its threshold by less than \SHsiglammax, the largest $\sigma_\lambda$ (\cref{tab:halo}); of the \SVnsiglamcallow\ with the lowered spectrum, \SVnsiglamlow\ does. The halo-anchored and lowered spectra are measured for the four benchmark models in one foreground and assigned to the other models by class and $\vR$, and in the fits with the inpainted bubbles they are applied to the models of one foreground only (\cref{sec:spectra}). The halo fit leaves out its lowest energy bin; with that bin, \XBnnotexcl\ of the \XBncells\ class verdicts with the channel spectrum would change from excluded to not excluded (\cref{sec:halorange}). The models are accepted relative to the \rhosq\ reference of their foreground and not relative to its best fit: in \XGnbestDMO\ of the five foregrounds, and before any correction for the number of models scanned, the halo data prefer some model without baryons to every model with baryons (\cref{app:acceptance}).

The third group concerns the GC test. It uses three models of the interstellar emission, and in the one energy bin examined for this purpose, 3.75--5.00\,GeV, none of them describes the data within the Poisson fluctuations (\cref{app:gc:resid}). Every verdict is conditional on the description of its fit. The tests of \cref{sec:mismatch} bound the effect of a wrong description only for the alternatives tried, with one or two models per analysis and with alternative skies that are smooth fitted models, and their outcome cuts both ways: a fit that does not exclude a class cannot by itself distinguish a signal from a mismatch of the emission model, and the FIRE-2 exclusions obtained with two of the three emission models do not persist under the one alternative sky tried for them.

The verdicts also carry the limits of the calibration. With the channel, anchored and lowered spectra, \asword{\XEnnearch}, \asword{\XEnnearanc} and \asword{\XEnnearlow} verdicts have $p$ within two sampling errors of 0.05 (\cref{app:verdicts}), among them \SVcnearanc\ of the \SVcanctot\ exclusions of FIRE-2 with the anchored spectrum in the $10^\circ$ circle outside the \giem\ fits. Classes with a tension above 6 in the $40^\circ$ box, and models whose tension exceeds every threshold calibrated in their fit, count as excluded without a calibration of their own (\cref{sec:stat}). In the $10^\circ$ circle, \SVrescircFlost\ of the \SVrescircFall\ ring-based exclusions of FIRE-2 with the channel spectrum are lost without the two energy bins below \SHanchzeroE\,GeV, which extend below the range of the halo fit (\cref{sec:energies}), and with the anchored spectrum the ring-based fits exclude FIRE-2 there only with the inpainted bubbles.

\subsection{What would change the conclusions}\label{sec:change}

Two things could change the conclusions for halos with baryons. One is a description of the GC emission that contains a spherical component of the predicted size near 20\,GeV and describes the data as well as the description it replaces. The freedom for it lies at low latitudes, in the bubbles and the bulge, where the published templates differ. That a verdict can change with the description is seen with the channel spectrum in the fits with substructured bubbles, bulge templates and no spherical template that keep the plane: the ring-based ones exclude FIRE-2 and the GALPROP-based ones do not (\cref{sec:verdicts}). The variants studied with the benchmark models show how far the tested alternatives go; the numbers that follow are for the channel spectrum (\cref{sec:allmodels,app:moredesc}). With a stellar bar in place of the boxy bulge no benchmark tension falls below \XFbarTmin, and without any excess template the tension of one resonant benchmark model falls, to \SVnbwithoutmw, while those of the other two tested rise. Only when the signal is given the morphology of the excess itself, a different hypothesis from the one tested here, do the tensions fall to about one or below, and not in every fit.

The other is an inner halo that is colder, relative to the outer halo, than any model with baryons considered here, or more than about twice as hot. For the halos with baryons the dispersion at 0.4\,kpc is \SsigratFIRE\ (FIRE-2) and \SsigratANA\ (analytic) times that at 2\,kpc. For the halos without baryons the ratio is \SsigratDMO, and $Q$ falls to a median of \SQmedDMO\ (\cref{sec:kin,sec:prediction}). This is how that class escapes. It is not thereby a consistent alternative: some of the models that decide its verdicts have the largest rate parameter that the relic abundance allows, where the approximations of \cref{sec:bw} fail (\cref{sec:kin,app:accdmo}). Neither the simulations nor the analytic halos used here have such a center once baryons are included.

A lower halo flux than measured would not change the picture for the analytic class, whose verdicts in the $40^\circ$ box are the same with all three spectra. For FIRE-2 it matters chiefly in two families of fits (\cref{sec:verdicts}): the six ring-based and the four GALPROP-based fits with substructured bubbles and bulge templates that keep the plane, the latter without a spherical template, exclude the class with the halo-anchored spectrum and not with the lowered one.

%% file: sections/s7_conclusions.tex
\section{Conclusions}\label{sec:conclusions}

A narrow resonance above threshold can reconcile the annihilation rate of the 20\,GeV halo excess with freeze-out and with the dwarf galaxies. Whether it can also reconcile it with the Galactic Center depends on the kinematics of the inner Galaxy. I have fitted resonant models to the halo excess, computed the signal that each accepted model predicts at the GC, and tested it under \SGndesc\ descriptions of the GC emission. The conclusions are the following.

First, in a halo with baryons the resonance does not hide the GC. At the resonance velocities that the halo fit accepts, the GC signal relative to the halo signal is \SQminFIRE--\SQmaxFIRE\ times that of velocity-independent annihilation in the same halo for the FIRE-2 halos, and \SQminANA--\SQmaxANA\ times for the analytic halos with baryons, in the $40^\circ\times40^\circ$ box. The baryons keep the dispersion at 0.4\,kpc at \SsigratANA\ (analytic) and \SsigratFIRE\ (FIRE-2) times that at 2\,kpc, and a resonance suppresses the center strongly only where its dispersion is far below $\vR$ or several times that of the outer halo.

Second, the analytic halos with baryons are excluded at 95\% confidence in \SVnchA\ of the 45 fits with the $40^\circ$ box. The same fits exclude them with the channel spectrum, with the spectrum measured in the halo, and with that spectrum lowered by one standard deviation in every bin; the two exceptions are GALPROP-based fits with bulge templates only and the plane masked. In the cases tested, the exclusion persists when the simulated skies are drawn from a different description of the GC emission.

Third, for the FIRE-2 halos the verdict depends on the description of the GC emission and on the spectrum. With \giem\ they are excluded in every fit with every spectrum. With the ring-based model and the $40^\circ$ box they are excluded in all \SVconFringch\ fits with the channel spectrum, in \SVconFringanc\ with the halo-anchored spectrum and in \SVconFringlow\ with the lowered one; with the GALPROP-based model the numbers are \SVconFgalch, \SVconFgalanc\ and \SVconFgallow. In the $10^\circ$ circle these two models exclude FIRE-2 in at most \SVconFcircmax\ of ten fits. The ring-based exclusions that were tested persist under three alternative skies. The exclusions of FIRE-2 obtained with \giem\ and with the GALPROP-based model that were tested do not persist under a ring-based sky.

Fourth, a fit that does not exclude a class does not show that the signal is present, and a best-fit signal is not evidence for one. The GALPROP-based fit tested that does not exclude FIRE-2 is compatible with a ring-based sky that contains the signal, and it returns a best-fit strength above the halo-fixed one for a \giem\ sky that contains no resonant signal. Ring-based skies without the signal, analyzed with the other two models, give median best-fit strengths of \SVconlamringmin--\SVconlamringmax\ of the halo-fixed one, while the ring-based fits tested return none under the alternative skies without the signal. In the ring-based fits with substructured bubbles and both bulges that keep the plane, the limit on the least-excluded FIRE-2 model is weaker than expected without a signal, at quantiles of one to two percent, with a best fit of about a quarter of the halo-fixed strength, which is itself excluded. I report these as properties of the fits.

These statements concern models that describe the halo excess about as well as velocity-independent annihilation in an NFW halo; a stricter requirement could only add exclusions. Halos without baryons, in which the resonance does hide the GC, are not excluded in \SVconDnot\ of the \SGndesc\ fits, but they do not describe the Milky Way.

%% file: sections/appendix.tex
\input{sections/app_model}

\input{sections/app_halo}

\input{sections/app_gc}
\input{sections/app_calib}

\input{sections/app_verdicts}

\input{sections/app_further}

\input{sections/app_acceptance}
\input{sections/app_validation}

%% file: sections/app_model.tex
\section{Model details: width of the resonance, resonant weight, inner FIRE-2 profiles and the GC-to-halo ratio}\label{app:model}

Statements about accepted pairs in this appendix refer to the pairs accepted in at least one halo foreground (\cref{sec:haloacc}): \XAnpairsFIRE\ FIRE-2 pairs, \XAnpairsANA\ analytic pairs with baryons and \XAnpairsDMO\ pairs without baryons.

\subsection{Relic abundance and width of the resonance}\label{app:relic}

For the accepted halos with baryons, $A$ is of order $\SAfracmedBAR$ of $A_{\max}$ and never more than $\SAfracmaxBAR$. The resonance then plays no role at freeze-out for any $x_f$ in the range named in \cref{sec:bw}, the relic abundance is set by $\sigma_0$ alone, and a full solution of the freeze-out equations would return the same $\svz$. The value of $\svfo$ enters only through the non-resonant term of today's signal, which is a median of \SPnonresboxmed\ percent and at most \SPnonresboxmax\ percent of the predicted flux from the $40^\circ\times40^\circ$ box around the GC. The rest comes from the term $A\,w(r)$, whose size is fitted to the halo, so a change in $\svfo$ is largely absorbed by $A$: changing $\svfo$ by 10 percent changes the predicted GC signal by at most \SPsenstenmax\ percent, which is well below the uncertainty of the halo normalization (\cref{sec:halofix}).

The rate parameter fixes the width of the resonance through \cref{eq:nwa},
\begin{equation}
\epsilon\equiv\frac{\Gamma}{m_\chi\vR^2} = \frac{A\,m_\chi}{4\pi g\,B_{\rm in}B_{\rm out}\,\hbar^2 c}.
\label{eq:width}
\end{equation}
The narrow-width form of \cref{eq:nwa} requires $\epsilon\ll1$: the line must be narrow compared with its distance above threshold, $E_R-2m_\chi c^2=m_\chi\vR^2$. For the accepted halos with baryons and $g=\Sgstat$ (identical DM particles of spin $1/2$ and a resonance of spin zero, with the factor of two of \cref{sec:bw}), $\epsilon$ is at most $\SwidthmaxBAR/(4B_{\rm in}B_{\rm out})$, so the approximation holds unless the product of branching fractions is very small. The same ratio measures what \cref{eq:bw} contributes away from the resonance. If the entrance width has the $s$-wave threshold behavior, $\Gamma B_{\rm in}\propto k$, then \cref{eq:bw} tends for $v\ll\vR$ to the velocity-independent rate $\sigma v_{\rm rel}=\tfrac12\,\epsilon^2\sigma_R\vR$, which is smaller than the maximum of the resonant term in \cref{eq:svMB} by a factor $\epsilon/3$. It cannot supply $\sigma_0$, and I neglect it. Inside the velocity average the narrow-width form also requires the line to be narrow compared with the scale on which the pair distribution changes, $\epsilon\ll(v_0/\vR)^2$. Where this is stronger than $\epsilon\ll1$ the weight is small (\XAwrelthird\ of its maximum at $v_0=\vR/3$), so both conditions amount to $\epsilon\ll1/9$, which the halos with baryons satisfy. For the accepted halos without baryons $\epsilon$ reaches \SwidthmaxDMO\ for $4B_{\rm in}B_{\rm out}=1$.

\subsection{Resonant weight of a Maxwellian truncated at the escape speed}\label{app:weight}

At radius $r$ each DM particle follows
\begin{equation}
f(\vec v)=(2\pi v_0^2)^{-3/2}\,e^{-v^2/2v_0^2}\,\theta(v_{\rm esc}-v),
\label{eq:fesc}
\end{equation}
with $v_0=\sigma_{\rm 1D}(r)$, $v_{\rm esc}(r)$ the local escape speed and $\theta$ the step function; unbound particles are removed and the distribution is not renormalized. For the FIRE-2 hosts $v_{\rm esc}(r)$ is tabulated from the simulations; for the analytic halos $v_{\rm esc}^2(r)=2\int_r^{r_{\rm t}}GM(<r')\,r'^{-2}dr'+2GM(<r_{\rm t})/r_{\rm t}$, with $M$ the enclosed mass of the model of \cref{eq:jeans} and no mass beyond $r_{\rm t}=\XArvir$\,kpc, where the profiles are truncated. Writing a pair in terms of its center-of-momentum velocity $\vec V$ and the velocity $\vec u$ of each particle in that frame, integrating over $\vec V$ with both particles bound, and inserting the resonant term of \cref{eq:nwa} with $\delta(E-E_R)=\delta(u-\vR)/(2m_\chi\vR)$ gives
\begin{align}
\sv(r)-\svz&=\frac{2\sqrt\pi\,\sigma_R\Gamma\,\vR^2}{m_\chi v_0^3}\,e^{-\vR^2/v_0^2}\,F\Big(\frac{\vR}{v_0},\frac{v_{\rm esc}}{v_0}\Big),
\label{eq:svesc}\\
F(y,z)&={\rm erf}(z-y)-\frac{e^{-(z-y)^2}-e^{-(z^2-y^2)}}{\sqrt\pi\,y}\nonumber
\end{align}
for $\vR<v_{\rm esc}$, and zero otherwise. Without $F$ this is $A\,w(r)$ of \cref{eq:svMB}; the fits use $wF$ in place of $w$ in the template $K$ of \cref{eq:templates}.

$F$ lies between zero and one, tends to one for $v_{\rm esc}-\vR\gg v_0$, and vanishes for $\vR\ge v_{\rm esc}$, where bound particles cannot reach the resonance. Since $v_{\rm esc}$ falls outward, the resonance is switched off first in the outer halo: for \XAnQinf\ scanned pairs, all at $\vR\ge\XAvRinfQmin\kms$ and none accepted, it vanishes everywhere in the halo region. Just below these velocities the weight in the halo region is exponentially small, which is why $Q$ in \cref{fig:Q} leaves the plotted range at the upper end of the scan. For the accepted models with baryons, replacing $wF$ by $w$ changes $Q$ by at most \XAuntrFIRE\ (FIRE-2) and \XAuntrANA\ percent (analytic). In halos without baryons the accepted $\vR$ reach $\SvRaccmaxDMO\kms$, comparable to the escape speed in the halo region (\XAvescDMOeight\kms\ at \XAvescrA\,kpc from the GC), and without truncation $Q$ would be lower by up to \XAuntrDMO\ percent: the truncation weakens the suppression of the GC in this class. Renormalizing \cref{eq:fesc} changes $Q$ by at most \XArenormANA\ percent in any class.

\subsection{FIRE-2 profiles inside the innermost resolved radius}\label{app:fireinner}

Inside the innermost resolved radius $r_{\rm min}$ (\Srminrange\,kpc, seen at $\Srmindeg$) the fits hold the density and the dispersion at their values at $r_{\rm min}$. A constant density is a lower bound on $\rho^2$ for any density that does not decrease inward. A constant dispersion does not bound the weight, because in the \asword{\XAnhostsinner} accepted hosts the dispersion rises inward at $r_{\rm min}$ ($-d\ln\sigma_{\rm 1D}/d\ln r$ of \XAsigslopeloc) and $w$ falls with $v_0$ above its maximum. Inside $r_{\rm min}$ the fits therefore use
\begin{equation}
w_{\rm in}(r)=\min\big[\,w(v_0(r_{\rm min})),\;w(v_{\rm up}(r))\,\big],\qquad
v_{\rm up}(r)=\XAenvsafety\,\max\big[v_0(r_{\rm min}),\,v_{\rm ext}(r)\big],
\label{eq:wenv}
\end{equation}
with the factor $F$ in both terms, where $v_{\rm ext}$ continues the measured dispersion inward with its slope at $r_{\rm min}$ and the factor \XAenvsafety\ allows for an inner dispersion up to 50 percent above the larger of the two. Since $w$ has a single maximum in $v_0$, \cref{eq:wenv} is a lower bound on the weight for any inner dispersion between $v_0(r_{\rm min})$ and $v_{\rm up}$; just inside $r_{\rm min}$ it is \XAenvmin--\XAenvmax\ of the weight at the held dispersion. The halo fit is not affected: its lines of sight stay at $r\ge R_0\sin10^\circ=\XArhalomin$\,kpc.

To bracket what an unresolved cusp could add, I recompute the accepted FIRE-2 pairs with five alternatives inside $r_{\rm min}$: the held profiles without the reduction of \cref{eq:wenv}; the density continued with its slope over the three innermost points, alone or together with the dispersion; a density $\propto r^{-1}$; and the density continued with its slope between 1 and 3\,kpc. Over the \XAnfitsFIRE\ accepted FIRE-2 models the predicted intensity rises by at most a factor \XAIonemax\ at $1^\circ$ from the GC and \XAItwomax\ at $2^\circ$, is unchanged at $5^\circ$ and beyond, and $Q$ for the box changes by at most \XAQvarmax\ percent. The ratio $I(5^\circ)/I(1^\circ)$ is \XAIfiveoneCzero\ for the FIRE-2 models and at least \XAIfiveonevarmin\ for any alternative, against \XAIfiveoneANAcusp\ (median \XAIfiveoneANAcuspmed) for the cusped analytic halos with baryons. Only the steepest continuations reach the upper end of the analytic range: the difference between the classes is set mainly by the resolved FIRE-2 profiles, not by the treatment inside $r_{\rm min}$.

For \asword{\XAgcnmodels} FIRE-2 models I repeated the GC test with the \asword{\XAgcnalt} continuations of the density: m12w at $\XAgcratiomaxvR\kms$ and Thelma at $\XAgcvRgal\kms$ (\cref{tab:bench}), and Thelma at $\XAgcvRalt\kms$ with $W_TZ_T$ at 828\,GeV, the least-excluded FIRE-2 model of the ring-based fit with substructured bubbles, both bulges and \SgrA\ fitted (\cref{sec:verdicts}). The test was repeated in \asword{\XAgcndesc} fits with substructured bubbles and both bulges: ring-based with \SgrA\ fitted, and ring-based and GALPROP-based with the inner $1^\circ$ masked. Relative to the profiles of the fits, the tension changes by factors of \XAgcratioRingF, \XAgcratioRingM\ and \XAgcratioGalM\ in these three fits.\footnote{The largest change, from \XAgcTmaxstd\ to \XAgcTmaxalt, is for m12w in the masked ring-based fit with the 1--3\,kpc slope. With \SgrA\ fitted the tension can also fall; \cref{app:validation:resolution} shows, for the \rhosq\ reference, that a cusp and the source at the center exchange counts when the source is fitted.} Two cases were calibrated in each fit, the continuation and model with the lowest tension and the continuation of the $\XAgcvRalt\kms$ model with the highest. All \asword{\XAgcncal} are excluded, with $p$ between \XAgcprestmin\ and \XAgcprestmax\ from \XAgcNrest\ realizations and $p=\XAgcpgal$ from \XAgcNgal\ for Thelma at $\XAgcvRgal\kms$ in the GALPROP-based fit. These are statements about single models: the verdict of a class is set by its models with the lowest tensions (\cref{sec:stat}), and the class verdicts were obtained with the profiles of the fits only.

\subsection{Computation of the GC-to-halo ratio}\label{app:Q}

In \cref{eq:Q} each template $t=J_0,K$ is averaged over the GC region $\mathcal R$ of solid angle $\Omega_{\mathcal R}$ after folding with the point-spread function $P_E$,
\begin{equation}
\braket{t\otimes P_E}_{\mathcal R}=\frac{1}{\Omega_{\mathcal R}}\int d\Omega'\,t(\Omega')\,W_{\mathcal R}(\Omega'),\qquad
W_{\mathcal R}(\Omega')=\int_{\mathcal R}d\Omega\,P_E(\Omega,\Omega'),
\label{eq:Qfold}
\end{equation}
where $W_{\mathcal R}$ is the probability that a photon emitted at $\Omega'$ is detected inside $\mathcal R$. The average is not weighted by the exposure, so $Q$ depends on the model and the region alone. Because $J_0$ and $K$ depend only on the angle from the GC, the integral is done in rings about the GC with $W_{\mathcal R}$ computed from the radial profile of $P_E$, without pixelizing the masks, so the cusps are integrated exactly. $P_E$ is the point-spread function of the GC fit (\cref{app:gc:data}): the function tabulated for the event selection of the GC analysis at the energy nearest the geometric mean of the bin edges, cut at 99.9 percent containment and renormalized. \Cref{tab:app_psf} lists it with the effect of the folding.

Over the full box the folding conserves the flux up to the edges and changes $Q$ by less than $\XAboxfoldmax$. With the inner $1^\circ$ masked, photons from the center leak past the mask, most at \XAlowbin\,GeV, where \XAoutonelow\ percent of the photons of a point source at the GC land beyond $1^\circ$. The halo average is taken without folding; folding it as well would change $Q$ by at most $\XAhalofoldDMO$. On a pixel grid without folding, $Q$ of the cusped profiles depends on the pixel size, by up to \XAresshiftANAmax\ percent between $0.1^\circ$ and $0.02^\circ$ pixels for analytic pairs with baryons and \XAresshiftDMOmax\ percent without; all values of $Q$ in this paper use the ring integral. The dependence of the tensions on the resolution of the signal maps of the GC fit is the subject of \cref{app:validation:resolution}.

\begin{table}[t]
\centering
\small\setlength{\tabcolsep}{4.5pt}
\input{sections/tab_app_psf}
\caption{Point-spread function and folded $Q$ in the 13 energy bins of the GC fit. $\theta_{68}$, $\theta_{95}$ and $\theta_{99.9}$ are containment radii in degrees; ``out'' is the percentage of photons from a point source at the GC detected beyond $1^\circ$. The next two columns give the range of $Q$ over the accepted analytic pairs with baryons and the accepted pairs without baryons, with the inner $1^\circ$ masked, the region in which the folding matters most; for the FIRE-2 pairs the range is \XAQmaskFIRE\ in every bin. $\delta_{\rm halo}$ is the largest change of $Q$ over all accepted pairs if the halo average were folded as well. The last bin is wider than the others.}
\label{tab:app_psf}
\end{table}

The largest analytic value in the unmasked box, $Q=\XAQtopANA$, belongs to the profile with $\gamma=\XAQtopANAgamma$ in MWPotential2014 at $\vR=\XAQtopANAvR\kms$; apart from the same profile in the McMillan 2017 potential (\XAQsecANA), all accepted pairs have $Q\le\XAQthirdANA$. It comes from the innermost few hundred parsecs, where the cusp is cooler than the outer halo and the weight, $\propto v_0^{-3}$ for $v_0\gg\vR$, is largest. It depends on how these radii are treated: the class maximum is \XAQmaxANAcutA\ or \XAQmaxANAcutB\ if $r<\XAcutA$ or $r<\XAcutB$\,kpc is excluded from the line-of-sight integrals (which otherwise start at $\XAlosrmin$\,kpc), and \XAQmaxANAholdlo\ or \XAQmaxANAholdhi\ if density and dispersion are held constant inside \XAholdlo\ or \XAholdhi\,kpc, the range of $r_{\rm min}$ of the FIRE-2 hosts. With the inner $1^\circ$ masked the maximum, without folding, is \XAQmaskANArange\ under the same treatments, and with the plane masked it stays at \XAQplaneANAfit. The verdicts of the analytic class do not rest on these profiles: they are set by its models with the lowest tensions.

%% file: sections/tab_app_psf.tex
\begin{tabular}{cccccccc}
\toprule
 & \multicolumn{4}{c}{point-spread function} & \multicolumn{2}{c}{$Q$, inner $1^\circ$ masked} & \\
\cmidrule(lr){2-5}\cmidrule(lr){6-7}
$E$ [GeV] & $\theta_{68}$ & $\theta_{95}$ & $\theta_{99.9}$ & out [\%] & analytic & no baryons & $10^4\,\delta_{\rm halo}$ \\
\midrule
1.19--1.58 & 0.61 & 1.97 & 6.2 & 17 & 0.89--1.41 & 0.12--1.00 & 24 \\
1.58--2.11 & 0.45 & 1.61 & 5.3 & 12 & 0.89--1.34 & 0.13--1.00 & 16 \\
2.11--2.81 & 0.37 & 1.36 & 4.6 & 9 & 0.89--1.30 & 0.14--1.00 & 11 \\
2.81--3.75 & 0.31 & 1.20 & 4.2 & 7 & 0.89--1.28 & 0.14--1.00 & 9 \\
3.75--5.00 & 0.25 & 1.02 & 3.7 & 5 & 0.89--1.25 & 0.14--1.00 & 6 \\
5.00--6.67 & 0.20 & 0.85 & 3.2 & 4 & 0.89--1.23 & 0.14--1.00 & 4 \\
6.67--8.89 & 0.17 & 0.74 & 2.8 & 3 & 0.89--1.22 & 0.14--1.00 & 3 \\
8.89--11.86 & 0.15 & 0.67 & 2.6 & 2 & 0.89--1.21 & 0.14--1.00 & 3 \\
11.86--15.81 & 0.13 & 0.59 & 2.4 & 1 & 0.89--1.20 & 0.14--1.00 & 2 \\
15.81--21.08 & 0.12 & 0.56 & 2.3 & 1 & 0.89--1.20 & 0.14--1.00 & 2 \\
21.08--28.12 & 0.11 & 0.51 & 2.1 & 1 & 0.89--1.20 & 0.14--1.00 & 2 \\
28.12--37.49 & 0.11 & 0.49 & 2.0 & 1 & 0.89--1.19 & 0.14--1.00 & 1 \\
37.49--158.11 & 0.10 & 0.43 & 1.6 & $<1$ & 0.89--1.19 & 0.14--1.00 & 1 \\
\bottomrule
\end{tabular}

%% file: sections/app_halo.tex
\section{Details of the halo fit}\label{app:halo}

\subsection{Data, foregrounds and likelihood}\label{app:halodata}

The halo data are the front- and back-converting Fermi-LAT events of the ULTRACLEANVETO class of Pass~8, with the instrument response functions \texttt{P8R3\_ULTRACLEANVETO\_V3} and zenith angles below $\XBzenith^\circ$, recorded between \XBdatastart\ and \XBdataend, the \XBdatayears\ years covered by the FL16Y list. They are selected as in ref.~\cite{Stenhouse:2026nve} and binned in Galactic coordinates on a grid of $\XBpixdeg^\circ$ pixels. Sources of the FL16Y catalog~\cite{FL16Y:2026} with a photon flux above \XBmaskEmin\,GeV of at least \XBmaskflux\,cm$^{-2}$\,s$^{-1}$ are masked by discs of $\XBmaskradius^\circ$ radius, extended sources are masked as well, and the fainter sources are described by a single point-source template. The \XBnbins\ logarithmic energy bins are each a factor \XBbinratio\ wide. In each bin the likelihood is the Poisson likelihood of all unmasked pixels, the halo template and the diffuse templates are folded with the point-spread function of the bin, and every foreground component has its own normalization in each bin~\cite{Stenhouse:2026nve}. The dark-matter component is free in each bin only in the measurement of the halo spectrum (\cref{fig:halospec}); in the fit of a model its spectrum is fixed by \cref{eq:halosignal}. The amplitude of the \rhosq\ template in the lowest bin is positive, at \XBgiemzero\ standard deviations, only in the \giem-only foreground; I exclude the bin in all five foregrounds, so that all are fitted over the same energies. The next bin, \XBEonelo--\XBEonehi\,GeV, is negative in \XBnnegone\ foregrounds by at most \XBnegonemax\ standard deviations and is kept.

All five foreground models contain the isotropic component, the point-source template and the masks. In the \emph{baseline}~\cite{totani202520gevhalolikeexcess,Stenhouse:2026nve} the interstellar emission consists of two GALPROP templates~\cite{Strong:1998}, one for inverse-Compton scattering and one for the gas, in which pion decay and bremsstrahlung enter with a fixed ratio; Loop~I is a model of two shells of uniform emissivity, and the bubbles are described by separate positive and negative residual templates~\cite{totani202520gevhalolikeexcess}. The \emph{\giem-only} model replaces the GALPROP templates, Loop~I and the bubbles by the single map of \giem~\cite{Abdollahi:2019,Acero:2016}, which contains these structures itself; replacing only the gas and inverse-Compton templates would describe them twice~\cite{Stenhouse:2026nve}. The \emph{flat-bubbles} model replaces the residual templates by one template of uniform brightness inside the boundary of the bubbles, and the \emph{no-Loop~I} model omits the two shells. The \emph{substructured-bubbles} model replaces the flat template by the three components of ref.~\cite{Cholis:2026}, each free in every bin, as in the GC fits with substructured bubbles (\cref{sec:gcmodels}).

For each (profile, $\vR$) pair and channel, the likelihood is maximized over $A$, with $\svz$ fixed by \cref{eq:A}, and over $m_\chi$ on a grid with steps of \XBgridstep\%. The scan uses, in every bin, a quadratic approximation of the log-likelihood in the two template coefficients of \cref{eq:halosignal}, with the foreground profiled, and every pair whose approximate $d$ is above \XBcandcut\ is fitted again with the full likelihood. This changes $d$ by at most \XBrsdeltamax\ and the acceptance of at most \XBrsaccmax\ pairs in any foreground and class; the cut lies 10 below the acceptance threshold, more than twice the largest change found.

\begin{table}[t]
\centering
\small\setlength{\tabcolsep}{4.5pt}
\input{sections/tab_app_halo_acc}
\caption{Halo-accepted pairs ($d\ge-4$, $\vR\ge51\kms$) by class and foreground. The header of each block gives the number of scanned pairs with $\vR\ge51\kms$. Accepted: number of pairs, as in \cref{tab:halo}. Profiles: number of FIRE-2 hosts or analytic profiles that contribute. $\vR$ and $m_\chi$: range over the accepted pairs. Channel: the best-fit channel of most accepted pairs and, if not all, their share. The last row of each class counts the pairs accepted in at least one foreground.}
\label{tab:haloacc}
\end{table}

\Cref{tab:haloacc} breaks the accepted pairs of \cref{tab:halo} down by the number of hosts or profiles that contribute, the range of $\vR$ and of the mass, and the channel (\cref{sec:haloacc}).

\subsection{The lowest energy bin: the published fit and the fit with all 13 bins}\label{app:haloallbins}\label{app:halorepro}

Ref.~\cite{Stenhouse:2026nve} fits annihilation spectra to its halo spectrum by weighted least squares and finds $m_\chi=\XBpubWWm$\,GeV for $W^+W^-$ and $\XBpubbbm$\,GeV for $b\bar b$. The same fit to the baseline spectrum and errors produced by the pipeline of ref.~\cite{Stenhouse:2026nve} gives \XBrepWWm\,GeV ($\Delta\chi^2\le1$ for \XBrepWWlo--\XBrepWWhi\,GeV) and \XBrepbbm\,GeV (\XBrepbblo--\XBrepbbhi\,GeV) without the lowest bin, and \XBrepWWallm\,GeV for $W^+W^-$ with it. The published fit is therefore reproduced when the lowest bin is left out. The same fit to the halo spectrum measured in the baseline foreground of this paper gives \XBmineWWm\,GeV for $W^+W^-$, the same mass as the \rhosq\ reference of the likelihood fit in this foreground, whose channel is $W_TZ_T$ (\cref{tab:halo}).

\begin{table}[t]
\centering
\small\setlength{\tabcolsep}{3.5pt}
\input{sections/tab_app_halo_allbins}
\caption{The halo fit with all 13 energy bins and with the lowest bin excluded (the fit of this paper). \rhosq\ reference: best channel, mass in GeV, and $\sv$ in $10^{-25}\cmcs$. Accepted pairs: number of pairs with $\vR\ge51\kms$ and $d\ge-4$, with all 13 bins $\to$ without the lowest bin.}
\label{tab:haloallbins}
\end{table}

Including the lowest bin moves the fit to heavier masses in the \XBnnegzero\ foregrounds where the amplitude in that bin is negative, and to a lighter mass with \giem\ only (\cref{tab:haloallbins}). With baryons, the median mass of the pairs accepted in both fits is lower by a factor \XBmratstdmin--\XBmratstdmax\ and the median $A$ by \XBaratstdmin--\XBaratstdmax\ when the bin is excluded, except with \giem\ only, where both rise.

\begin{table}[t]
\centering
\footnotesize\setlength{\tabcolsep}{4pt}
\input{sections/tab_app_halo_verdicts}
\caption{GC verdicts with the channel spectrum that differ between the halo fit with all 13 bins and the fit of this paper, which excludes the lowest bin. Interstellar emission: ring-based (ring), GALPROP-based (GALPROP) or \giem; bubbles substructured (substr.) or inpainted; GC excess as in \cref{tab:gcmodels}. Region: \SgrA\ fitted, inner $1^\circ$ masked and plane masked refer to the $40^\circ$ box; the $10^\circ$ circle has the plane masked, without or with the source mask. $T$: tension of the least-excluded model of the class in each halo fit. Last column: (a) the least-excluded model of the fit with 13 bins is not accepted without the lowest bin; (b) the least-excluded model is the same pair, or the \rhosq\ reference, in both fits; (c) another model that is accepted in both fits is least excluded. $^\dagger$: the fit coincides with the one in the row above (\cref{app:gc:masks}).}
\label{tab:haloverdicts}
\end{table}

Every GC fit was also made with the models accepted with all 13 bins, with their channel spectra, tensions evaluated as in \cref{eq:stack} and the calibration rule of \cref{sec:stat}. Of the \XBncells\ verdicts (three classes and the \rhosq\ reference in 75 fits), \XBnflip\ differ (\cref{tab:haloverdicts}): in \XBnnotexcl\ a class not excluded with all 13 bins is excluded without the lowest bin, \XBnflipDMO\ of them for halos without baryons, and in \XBnexclnot\ the change goes the other way. For \XBnopenrows\ further classes, all analytic in ring-based fits, the calibrations made for the fit with all 13 bins do not include every model below the largest threshold of the fit (\cref{sec:stat}), so that it gives no verdict; they are not counted among the differences. In \XBnwhysame\ of the differing verdicts the least-excluded pair is the same in both fits, and its tension is higher without the lowest bin, where its mass and rate are lower.

\subsection{The lowered spectrum: size of the shift, and the spectra in the Galactic Center bins}\label{app:haloshift}

Let $R_i\pm\sigma_i$ be the halo amplitude measured along the template of a model in bin $i$, in units of its channel spectrum (\cref{fig:halospec}b). The overall level of the spectrum is the weighted mean $\bar R$, with weights $\sigma_i^{-2}$ and error $\sigma_{\bar R}=(\sum_i\sigma_i^{-2})^{-1/2}$. Replacing every $R_i$ by $R_i-\sigma_i$ lowers it by
\begin{equation}
\frac{\Delta\bar R}{\sigma_{\bar R}}=\frac{\sum_i1/\sigma_i}{\big(\sum_i1/\sigma_i^2\big)^{1/2}}\le\sqrt N
\label{eq:cohshift}
\end{equation}
standard deviations, for $N$ bins. Over the \XBshifthighnb\ bins from \XBshiftElo\ to \XBshifthighEhi\,GeV (the bin below is zero in the anchored and lowered spectra, and the highest is not constrained), \cref{eq:cohshift} gives \XBshifthighmean\ for each of the \XBnbench\ models of \cref{tab:bench} and the \rhosq\ reference, and \XBshiftlowmean\ if only the bins up to \XBshiftlowEhi\,GeV are used.

In the energy bins of the GC test (\cref{sec:halofix}), the anchored spectrum of the four benchmark models is zero below \SHanchzeroE\,GeV, exceeds the channel spectrum between \SHanchaboveElo\ and \SHanchaboveEhi\,GeV by up to a factor \SHanchmax, and is \SHanchlastmin--\SHanchlastmax\ of it in the highest bin, 37.5--158\,GeV. The lowered spectrum is \SHanchlorefmin--\SHanchlorefmax\ of the channel spectrum at 15.8--21.1\,GeV and \SHanchlolastmin--\SHanchlolastmax\ in the highest bin.

%% file: sections/tab_app_halo_acc.tex
\begin{tabular}{lrrccl}
\toprule
foreground & accepted & profiles & $\vR$ [km\,s$^{-1}$] & $m_\chi$ [GeV] & channel \\
\midrule
\multicolumn{6}{l}{\emph{FIRE-2}: 1140 pairs from 12 hosts} \\
\quad baseline & 59 & 4 & 51--263 & 565--729 & $W_TZ_T$ (76\%) \\
\quad \giem\ only & 62 & 4 & 51--273 & 203--246 & $gg$ \\
\quad flat bubbles & 48 & 4 & 51--233 & 530--641 & $W_TZ_T$ \\
\quad no Loop~I & 56 & 4 & 51--253 & 530 & $W_TZ_T$ \\
\quad substructured bubbles & 33 & 3 & 51--203 & 602--684 & $W_TZ_T$ \\
\quad any foreground & 62 & 4 & 51--273 &  &  \\
\midrule
\multicolumn{6}{l}{\emph{analytic with baryons}: 1624 pairs from 14 profiles} \\
\quad baseline & 40 & 2 & 51--243 & 565 & $W_TZ_T$ \\
\quad \giem\ only & 49 & 4 & 51--253 & 217--231 & $gg$ \\
\quad flat bubbles & 61 & 4 & 51--223 & 602--641 & $W_TZ_T$ \\
\quad no Loop~I & 50 & 4 & 51--233 & 530 & $W_TZ_T$ \\
\quad substructured bubbles & 124 & 8 & 51--263 & 641--684 & $W_TZ_T$ \\
\quad any foreground & 125 & 8 & 51--263 &  &  \\
\midrule
\multicolumn{6}{l}{\emph{without baryons}: 728 pairs from 7 profiles} \\
\quad baseline & 78 & 7 & 142--470 & 565--729 & $b\bar b$ (64\%) \\
\quad \giem\ only & 141 & 7 & 142--490 & 138--641 & $gg$ (59\%) \\
\quad flat bubbles & 242 & 7 & 142--526 & 17--1003 & $gg$ (45\%) \\
\quad no Loop~I & 101 & 7 & 142--472 & 530--641 & $W_TZ_T$ (57\%) \\
\quad substructured bubbles & 33 & 3 & 132--506 & 60--684 & $gg$ (64\%) \\
\quad any foreground & 264 & 7 & 132--526 &  &  \\
\bottomrule
\end{tabular}

%% file: sections/tab_app_halo_allbins.tex
\begin{tabular}{lcrrcrrccc}
\toprule
 & \multicolumn{3}{c}{\rhosq, all 13 bins} & \multicolumn{3}{c}{\rhosq, lowest bin excluded} & \multicolumn{3}{c}{accepted pairs} \\
\cmidrule(lr){2-4}\cmidrule(lr){5-7}\cmidrule(lr){8-10}
foreground & channel & $m_\chi$ & $\sv$ & channel & $m_\chi$ & $\sv$ & FIRE-2 & analytic & no baryons \\
\midrule
baseline & $W_TZ_T$ & 729 & 12.7 & $W_TZ_T$ & 565 & 10.0 & 62$\,\to\,$59 & 41$\,\to\,$40 & 73$\,\to\,$78 \\
\giem\ only & $gg$ & 114 & 0.8 & $gg$ & 217 & 1.6 & 87$\,\to\,$62 & 55$\,\to\,$49 & 126$\,\to\,$141 \\
flat bubbles & $W_TZ_T$ & 828 & 9.8 & $W_TZ_T$ & 641 & 7.9 & 48$\,\to\,$48 & 62$\,\to\,$61 & 247$\,\to\,$242 \\
no Loop~I & $W_TZ_T$ & 684 & 12.7 & $W_TZ_T$ & 530 & 10.0 & 56$\,\to\,$56 & 51$\,\to\,$50 & 96$\,\to\,$101 \\
substructured & $W_TZ_T$ & 828 & 8.0 & $W_TZ_T$ & 684 & 6.8 & 43$\,\to\,$33 & 144$\,\to\,$124 & 21$\,\to\,$33 \\
\bottomrule
\end{tabular}

%% file: sections/tab_app_halo_verdicts.tex
\begin{tabular}{llllcccc}
\toprule
 & & & & & \multicolumn{2}{c}{$T$} & \\
\cmidrule(lr){6-7}
interstellar & bubbles & GC excess & region & class & 13 bins & 12 bins & model \\
\midrule
\multicolumn{8}{l}{\emph{not excluded with all 13 bins, excluded without the lowest bin}} \\
ring & substr. & bulges + sph. & $10^\circ$ circle & FIRE-2 & 3.08 & 3.60 & a \\
ring & substr. & bulges & $10^\circ$ circle & no baryons & 1.85 & 2.87 & c \\
ring & substr. & bulges & $10^\circ$ circle & FIRE-2 & 2.34 & 2.85 & b \\
ring & substr. & boxy bulge & $10^\circ$ circle & no baryons & 1.77 & 2.75 & c \\
ring & substr. & boxy bulge & $10^\circ$ circle & FIRE-2 & 2.32 & 2.82 & b \\
ring & substr. & bulges + sph. & $10^\circ$, sources masked & \rhosq\ ref. & 3.50 & 3.97 & b \\
GALPROP & inpainted & bulges & plane masked & analytic & 0.96 & 1.35 & a \\
GALPROP & inpainted & bulges & $10^\circ$, sources masked & analytic & 0.80 & 1.24 & a \\
\giem & inpainted & bulges & \SgrA\ fitted & no baryons & 1.05 & 1.36 & a \\
\giem & inpainted & bulges & inner $1^\circ$ masked & no baryons & 1.12 & 1.50 & a \\
\giem & substr. & spherical & plane masked & no baryons & 0.94 & 1.18 & b \\
\giem & substr. & bulges + sph. & $10^\circ$ circle & no baryons & 1.88 & 2.55 & b \\
\giem & substr. & bulges & $10^\circ$ circle & no baryons & 1.64 & 2.27 & b \\
\giem & substr. & boxy bulge$^\dagger$ & $10^\circ$ circle & no baryons & 1.64 & 2.27 & b \\
\giem & substr. & bulges & $10^\circ$, sources masked & no baryons & 1.25 & 1.63 & c \\
\giem & substr. & boxy bulge$^\dagger$ & $10^\circ$, sources masked & no baryons & 1.25 & 1.63 & c \\
\multicolumn{8}{l}{\emph{excluded with all 13 bins, not excluded without the lowest bin}} \\
GALPROP & substr. & bulges & \SgrA\ fitted & FIRE-2 & 1.12 & 1.03 & a \\
\bottomrule
\end{tabular}

%% file: sections/app_gc.tex
\section{The Galactic Center fit: data, templates, masks and fits without the resonant signal}\label{app:gc}

\subsection{Data and templates}\label{app:gc:data}

I use the front- and back-converting events of the ULTRACLEANVETO class of Pass~8, with the instrument response functions \XCirf, in the time window, region and pixels of \cref{sec:gcdata}; the $\XCboxsize^\circ\times\XCboxsize^\circ$ box holds \XCcountstotal\ counts. A template is the intensity of a component multiplied by the exposure, averaged over the energy bin with a weight $E^{-\XCwindex}$, and convolved with the point-spread function of the bin, taken at the tabulated energy nearest the geometric mean of its edge energies (\cref{tab:app_psf}). Its radius of \XCcontain\% containment, $r_{95}$, falls from $\XCrmax^\circ$ in the lowest bin to $\XCrmin^\circ$ in the highest. The convolution is done on a grid that extends $\XCmargin^\circ$ beyond the region, so that emission from just outside enters the region as in the data.

The gas and dust templates of the ring-based model have the same shape at all energies, while its inverse-Compton templates change with energy and are averaged over each bin with the weight above. Every description contains the Loop~I template of the set of ref.~\cite{Pohl:2022} and an isotropic template.

The FL16Y catalog~\cite{FL16Y:2026} lists \XCnROI\ sources in the region. The \XCnFloat\ brightest positions, ranked by energy flux between \XCefluxlo\ and \XCefluxhi\,GeV, have one template each: the point-spread function at the catalog position, scaled by the exposure there. One of these positions carries two catalog entries, so that the individual templates hold \XCnFloatSrc\ sources. Two further templates are shared: one for the other \XCnPop\ sources in the region, and one for the \XCnMargin\ sources within $\XCmargin^\circ$ outside it, which takes up the photons that the point-spread function carries into the region. In both, each source is weighted in each bin by its flux there, obtained from its catalog band fluxes with an $E^{-\XCwindex}$ spectrum within each band. The \XCnExt\ extended catalog sources in the region are treated as point sources. The source at the position of \SgrA, $(l,b)=(\XCsgral^\circ,\XCsgrab^\circ)$, is one of the individually fitted ones in every region: ``\SgrA\ fitted'' denotes the box without a mask, and with the inner degree masked the template of this source is constrained by its photons outside the mask.

The numbers of templates given in \cref{sec:gcdata} are the sum of the interstellar templates (sixteen for the ring-based model, two for the GALPROP-based model, one for \giem), the three components of the substructured bubbles, Loop~I, the isotropic template, the two bulges and the \XCnFloat\ individual and two shared source templates. The inpainted bubbles are one template instead of three. Replacing both bulges by the spherical template, or removing the nuclear bulge, lowers the number by one; adding the spherical template to both bulges raises it by one. A component without emission in the region, such as one of the bubble components (\cref{app:gc:bubbles}), is counted here although it contributes nothing to the fit.

\subsection{Fermi bubbles and excess templates}\label{app:gc:bubbles}

The substructured bubbles are the model of ref.~\cite{Cholis:2026}, with the maps of its public release~\cite{CholisZenodo:2026}, as in the substructured-bubbles foreground of \cref{sec:halodata}. Of its \asword{\XCnBubSub} components, the one of nearly uniform intensity is nonzero in the region only at $|b|\ge\XCflatminb^\circ$, the cocoons only at $|b|\ge\XCcocminb^\circ$, and the component named inner bubbles in ref.~\cite{Cholis:2026} has no emission in the region. This description therefore enters the GC fit with two templates and puts almost no bubble emission near the plane, where ref.~\cite{Cholis:2026} does not identify the morphology of the bubbles. The inpainted bubbles are the template distributed with the set of ref.~\cite{Pohl:2022} (\cref{sec:gcmodels}), which goes back to a spectral-component analysis~\cite{Ackermann:2014,Ackermann:2017jbi}. It extends to the plane and brightens toward it: at $|l|\le\XCbcutlcen^\circ$ its mean intensity at $|b|<\XCbcuttwo^\circ$ is \XCinpratio\ times that at $\XCbbandlo^\circ\le|b|\le\XCbbandhi^\circ$.

The boxy bulge is the reconstruction of the stellar bulge from red-clump giants of ref.~\cite{Coleman:2020} and the nuclear bulge the map of ref.~\cite{Nishiyama:2013}, both from the set of ref.~\cite{Pohl:2022}. The spherical template is, up to its normalization, the intensity
\begin{equation}
J_{\rm sph}(\psi)=\int_{\rm l.o.s.}\!ds\,\rho_\gamma^2(r),\qquad \rho_\gamma(r)\propto\Big(\frac{r}{r_s}\Big)^{-\gamma}\Big(1+\frac{r}{r_s}\Big)^{\gamma-3},
\label{eq:app:sph}
\end{equation}
the profile of \cref{eq:gnfw} with $\gamma=\XCgamma$ and a scale radius $r_s=\XCrs$\,kpc (the halos of \cref{sec:kin} have 21\,kpc), where $r$ is the Galactocentric radius at distance $s$ along the line of sight, $\psi$ the angle from the GC, and the Sun is at $R_0=\XCRzero$\,kpc.

\subsection{Masks and coinciding fits}\label{app:gc:masks}

The inner degree is masked around the catalog position of \SgrA. In the $\XCcircrad^\circ$ circle with sources masked I remove, in addition and separately in each energy bin, the pixels within $r_{95}$ of every catalog source whose photon flux between \XCfluxlo\ and \XCfluxhi\,GeV is at least $\XCfcut\,{\rm cm^{-2}\,s^{-1}}$, including sources outside the circle whose discs reach into it. Of the pixels of the circle left by the plane mask, \XCcirckeptmin\% remain in the lowest bin and \XCcirckeptmax\% in the highest. Masks leave the templates unchanged on the remaining pixels, including those of masked sources. A template that keeps less than a fraction $\XCsupport$ of its counts in the region is removed from the bin, since its normalization is then unconstrained.

\Asword{\XCncoincide} of the \SGndesc\ fits coincide with another fit, because the template that distinguishes the two has zero normalization in every energy bin (they are marked in \cref{tab:gcmodels}). Under \giem\ the nuclear bulge is fitted to zero, so that the fit with the boxy bulge only coincides with the fit with both bulges in all five regions; the same holds under the GALPROP-based model in the $10^\circ$ circle with sources masked. Under the GALPROP-based model with the plane masked, in the box and in the $10^\circ$ circle, both bulges are fitted to zero when the spherical template is present, so that the fit with the spherical template only coincides with the fit with both bulges and the spherical template. In each pair the likelihoods without the resonant signal agree, every model tested in both fits has the same tension, and the calibrations are shared. The test thus rests on \XCndistinct\ distinct fits.

\subsection{Spectrum of the spherical template}\label{app:gc:spherical}

\begin{figure}[tbp]
\centering
\includegraphics{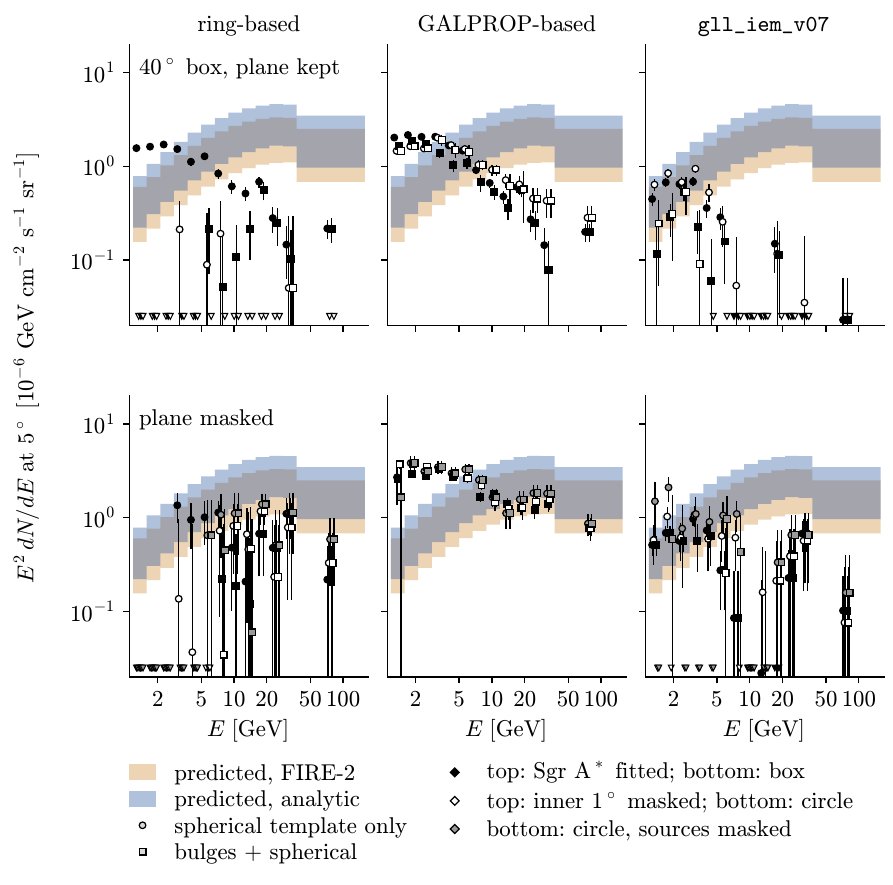}
\caption{Spectrum of the spherical template fitted without the resonant signal, as its intensity at $\XCpsiref^\circ$ from the GC, in every fit that contains it. Top: the $\XCboxsize^\circ\times\XCboxsize^\circ$ box with \SgrA\ fitted (filled) or the inner $\XCmaskrad^\circ$ masked (open). Bottom: the plane masked, in the box (filled), in the $\XCcircrad^\circ$ circle (open) and in the circle with sources masked (gray); fits that coincide with another are shown once. Circles: spherical template in place of the bulges; squares: together with both bulges. The diamonds in the legend show the three fills. Error bars are one standard deviation. A downward triangle, filled like the symbols of its region, marks a bin in which the template has zero normalization. The bands span the predicted signal at $\XCpsiref^\circ$, with the channel spectrum, of all accepted models with FIRE-2 halos and with analytic halos with baryons; where they overlap they appear gray.}
\label{fig:appgc:spherical}
\end{figure}

Fitted without the resonant signal, the spherical template traces the spectrum of whatever roughly spherical emission the other templates leave. \Cref{fig:appgc:spherical} shows its intensity at $\XCpsiref^\circ$ from the GC in the \XCnsphfitsall\ fits that contain it (\XCnsphdistinct\ distinct ones), together with the range of the predicted signal, with the channel spectrum, of all \XCnpredFIRE\ FIRE-2 and \XCnpredANA\ analytic accepted models with baryons (\cref{sec:prediction}). The ranges include the models of all five halo foregrounds, although the template appears only in fits with substructured bubbles. In each energy bin I call the smallest of these predictions the faintest prediction and their median the median prediction; \cref{fig:prediction} shows the largest template values of the \XCnsphfits\ fits in the box with the plane kept.

With the plane kept, the template lies below the faintest prediction above \XCsphbelowEGal\,GeV under all three emission models. At 15.8--21.1\,GeV it reaches at most \SPsphratioring\ (ring-based), \SPsphratiogalprop\ (GALPROP-based) and \SPsphratiogiem\ (\giem) of the faintest prediction, and at most \SPsphratioabove\ of it above 21\,GeV. With the plane masked the largest ratios are \XCsphratioRefAllRing, \XCsphratioRefAllGal\ and \XCsphratioRefAllGiem\ at 15.8--21.1\,GeV and \XCsphratioAboveAllRing, \XCsphratioAboveAllGal\ and \XCsphratioAboveAllGiem\ above 21\,GeV, in the same order: there the template exceeds the faintest prediction under the ring-based and GALPROP-based models. Above \XCsphbelowmedE\,GeV it is below the median prediction in every fit. Under the ring-based model with the plane kept the template is zero below \XCsphRingBSFfrom\,GeV when the bulges are present, and under \giem\ it is nonzero in only \XCsphnzGiemAll\ of the \XCnsphcellsGiemAll\ combinations of fit and bin. These ratios are for the channel spectrum; at 15.8--21.1\,GeV the anchored and lowered spectra of the benchmark models are brighter than the channel spectrum (\cref{app:haloshift}), which makes the ratios smaller there. The comparison is indicative only: the template does not have the morphology of a predicted signal, is read off at one angle, and competes with the bulge templates; the test uses the full map of each model.

\subsection{Fit quality in one energy bin}\label{app:gc:resid}

\begin{figure}[t]
\centering
\includegraphics{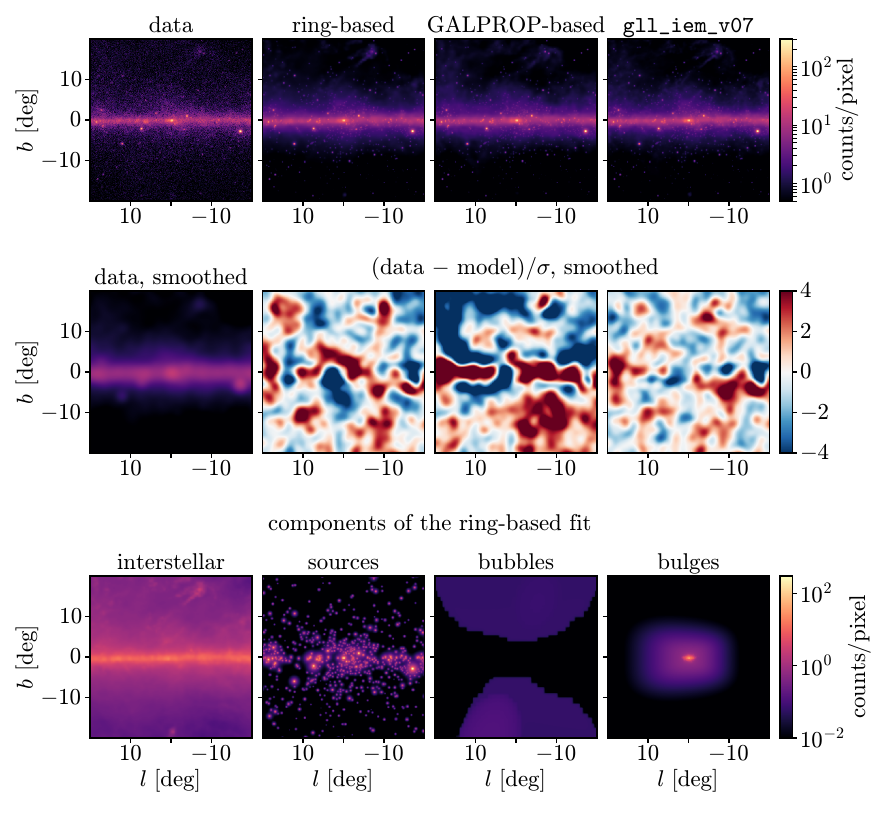}
\caption{The observed sky and the fitted model at 3.75--5.00\,GeV. Top: the observed counts and the full fitted model under each interstellar-emission model, with substructured bubbles, both bulges and \SgrA\ fitted. Middle: the data smoothed with a Gaussian of width $\sigma=1^\circ$ (same color scale as the top row), and the difference between data and model after the same smoothing, in units of its statistical error. Bottom: the components of the ring-based fit, on a color scale that extends two decades lower: the interstellar emission, the catalog sources, the two components of the substructured bubbles that reach the region, and the sum of the boxy and nuclear bulges. All color scales of counts are logarithmic.}
\label{fig:gcresid}
\end{figure}

\Cref{fig:gcresid} compares the observed sky with the fitted model in one energy bin, 3.75--5.00\,GeV, for the three interstellar-emission models with substructured bubbles, both bulges and \SgrA\ fitted. The bin is the one of \cref{fig:gcmaps}; it holds \SRncounts\ counts, about ten times as many as the bin at 15.8--21.1\,GeV. In the ring-based fit the interstellar emission carries \SRshareInterstellar\% of the counts, the catalog sources \SRshareSources\%, the bulges \SRshareBulges\% and the bubbles \SRshareBubbles\%; Loop~I and the isotropic template are fitted to zero in this bin. I smooth data and model with a Gaussian of width $\sigma=1^\circ$. The rms over the pixels at $|b|<5^\circ$ of their difference, relative to the model, is \SRfracRing\%, \SRfracGal\% and \SRfracGiem\% for the three models, in the order of \cref{sec:gcmodels}. In units of the statistical error of the smoothed difference, computed from the model counts, its rms over the box is \SRrmszRing, \SRrmszGal\ and \SRrmszGiem, where skies drawn from the fitted model give \SRrmszMock. None of these three fits reproduces the data to within the Poisson fluctuations at this scale. The calibration of \cref{sec:stat} draws its realizations from the fitted model, and this is why it is complemented by the tests with a different true sky of \cref{sec:checks}.

%% file: sections/app_calib.tex
\section{Calibration, expectation and tests with a different true sky}\label{app:calib}

This appendix gives the details of the calibration of the tension (\cref{sec:stat}) and defines the quantities of \cref{sec:checks,sec:expected,sec:mismatch}. \Cref{tab:calib-expected,tab:calib-sky} list every run behind \cref{sec:expected,sec:mismatch}.

\subsection{Why the uncalibrated limit is too tight}\label{app:calib:bias}

The normalization of every background template is bounded below by zero, and many sit at this bound in the fit to the data (\cref{sec:stat}). In a sky drawn from the fitted model with the signal at $\lambda=1$, such a template can rise to take up an upward fluctuation but cannot follow a downward one, and the deficit is met by components free to decrease, the signal among them. The fitted strength $\hat\lambda$ is therefore biased low. The condition $S(\lambda_{95})=1.355$ assumes a Gaussian likelihood in unbounded parameters, so the limit falls below the true strength in more than 5\% of the realizations and \Tcrit\ exceeds one. In the \XDNlamruns\ calibrations marked in \cref{tab:calib-expected}, for which $\hat\lambda$ of every realization is recorded, the median of $\hat\lambda$ is \XDlammedmin--\XDlammedmax\ and \XDlambelowmin--\XDlambelowmax\% of the realizations have $\hat\lambda<1$; of the \SGnnull\ calibrations of the channel spectrum, \XDnTabove\ give $\Tcrit>1$.

The removal of templates with zero normalization (\cref{sec:gcdata}) is applied to every realization according to its own background-only fit. It does not reduce the bias. For the least-excluded FIRE-2 model in the fits with substructured bubbles, both bulges and \SgrA\ fitted, calibrations on the same \XNrmN\ realizations with and without the removal give the same tension, threshold and $p$ under the GALPROP-based model and \giem. Under the ring-based model the tension of the data is \XNrmPTw\ with the removal and \XNrmPTn\ without, the threshold \XNrmPcritw\ and \XNrmPcritn, and $p=\XNrmPpw$ in both.

\subsection{The calibration rule}\label{app:calib:rule}

For a model under test in a given fit, the description of the GC emission is fitted to the data in every energy bin with the signal held at $\lambda=1$; the expected counts of this fit, signal included, are the true sky. Each realization draws Poisson counts from it and is analyzed as the data: background-only fit, removal of templates at zero, profile in $\lambda$ per bin (\cref{eq:Sb}), stacking (\cref{eq:stack}) and $T$. The order in which the models of a class are calibrated and the cases decided without a calibration are those of \cref{sec:stat}; for the anchored and lowered spectra they are applied to each spectrum separately. With the channel spectrum, \SGngapmodels\ models in \asword{\SGngapcells} cells were not calibrated although their tension lies below a threshold found in the same fit for another class or for the \rhosq\ reference (\SGngapmodelsref\ of them below that of the reference only); each lies above every threshold calibrated for its own class in that fit.

With \XDNbase\ realizations the standard error of $p$ near 0.05 is \XDseone, so a calibration whose first \XDNbase\ realizations give $\XDpextlo\le p\le\XDpexthi$ is extended to \XDNfull, continuing the same random sequence (standard error \XDsethree). Of the \SGnnull\ calibrations of the channel spectrum, \XDnthousand\ have \XDNfull\ realizations: all \XDninrange\ with $p$ in this range, and \XDnthousandother\ others, which either have $p$ in this range in the test without the two lowest GC bins (\cref{app:restricted}) or were made with \XDNfull\ realizations from the start. Of the \XDancal\ calibrations of the anchored and lowered spectra, \XDanext\ have \XDNfull; \XDanextskip\ with $p$ in the range were not extended, because their class is not excluded through another model with $p\ge0.05$. In \XDnfailone\ calibrations of the channel spectrum and \XDanfail\ of the other spectra one realization could not be analyzed, and $N$ is smaller by one.

\subsection{Signal spectra other than the channel spectrum}\label{app:calib:spectra}

If the signal in bin $b$ is multiplied by $r_b$, the model adds $\lambda r_b\mu_b$ counts, $\mu_b$ being the channel-spectrum map. Background normalizations are fitted separately in every bin, and the likelihood of bin $b$ depends on $\lambda$ and $r_b$ only through $\lambda r_b$, so the profile of \cref{eq:Sb} becomes
\begin{equation}
S_b^{(r)}(\lambda)=S_b(r_b\lambda)
\label{eq:rescale}
\end{equation}
exactly; the removal of templates is decided without the signal and is unaffected. Fits of all bins of one FIRE-2 model in the ring-based fit with both bulges and \SgrA\ fitted, made with two sets of ratios, the anchored one and one alternating between \XDrsoscmin\ and \XDrsoscmax, agree with \cref{eq:rescale} in limit, best-fit strength and likelihood ratio to better than $10^{\XDrsdev}$ in every bin.

A FIRE-2 model receives the ratio $r_b$ of m12w ($\vR=\XDvloF\kms$) if its $\vR$ is below \XDmidF\kms\ and that of Thelma ($\XDvhiF\kms$) otherwise; an analytic model receives that of the cored halo at $\XDvloA\kms$ below \XDmidA\kms\ and at $\XDvhiA\kms$ otherwise (\cref{tab:bench}). The added models with other channels and masses (\cref{sec:spectra}) receive the ratio of the same benchmark, so their anchored and lowered spectra keep the ratio of their channel spectrum to that of the benchmark. In the fits with the inpainted bubbles the anchored and lowered spectra are applied to the models of the flat-bubbles foreground only (\cref{sec:spectra}), which are \XDninpanc\ of the \XDninpall\ combinations of a model with baryons and a fit there.

\subsection{Refined likelihood profiles}\label{app:calib:refine}

Each likelihood profile $S_b$ is scanned adaptively in $\lambda$. Where the scan points of a bin are sparse near the limit, interpolation between them overstates $T$. The tension of the data therefore always uses profiles refined with additional scan points around $\lambda_{95}$, over a range in $\lambda$ that is widened until the limit lies inside it. The realizations use refined profiles where the refinement matters: for the analytic class in the four ring-based fits in the $10^\circ$ circle that contain the spherical template (\XDndenseana\ calibrations of the channel spectrum) and in \XDndenseother\ further calibrations that decide verdicts.\footnote{For one analytic model in these fits, the tension of the data is \XDonedatasp\ without the refinement and \XDonedatade\ with it, and the median over \XDonen\ realizations falls from \XDonemedsp\ to \XDonemedde. Of the \XDnspboth\ analytic thresholds of these fits that were evaluated both ways, \XDnspten\ would be more than \XDsptenpct\% larger without the refinement, by up to a factor \XDspmax.} The other calibrations of the channel spectrum use unrefined profiles for the realizations; for \XDnval\ of them, the data and \XDnvalrec\ realizations analyzed both ways differ in $T$ by at most \XDvalmax\%.

For the anchored and lowered spectra the refined range has to contain the limit of the rescaled profile. The first fit of each calibration of these spectra is a fit of the data with the modified signal. In the \XDnanew\ calibrations of the fits with the $40^\circ$ box and of four fits with the $10^\circ$ circle, whose realizations use unrefined profiles, it reproduces the rescaled tension to within \XDrealpassmax\%. The \XDnaref\ calibrations of the other fits with the circle use refined profiles throughout. In \XDstackflag\ of the \XDstackn\ combinations of a model with baryons, a spectrum and a fit, the rescaled limit lies outside the range refined for the channel spectrum. For the \XDstacknrefit\ of them that could bear on a verdict, the data were fitted with profiles refined around the new limit: every least-excluded or deciding model, every model of an excluded class with a tension below \XDstackfac\ times the largest threshold of its fit, and in the $10^\circ$ circle the models whose tension lies within 20\% of the lowest of their class. In the $40^\circ$ box the tension changes by at most \XDstackboxmax\%. In the $10^\circ$ circle it is lower by up to \XDstackcircmax\% for analytic models, all in fits that do not exclude the class. No verdict changes.

\subsection{Realizations without the resonant signal}\label{app:calib:expected}

For the expected limits the true sky is the background-only fit of the description, GC-excess templates included. Each realization is analyzed with the signal of the model under test, giving $T_i$ and $\hat\lambda_i$. The quantile $q$ is the fraction of realizations with $T_i<T_{\rm obs}$; a small $q$ means a limit weaker than expected without the signal. Here $T_{\rm obs}$ and $\hat\lambda_{\rm obs}$ are the values found on the data. The exclusion rate is the fraction with $T_i>\Tcrit$, the threshold of the model in the fit, and $p_\lambda$ is \cref{eq:p} with $k$ the number of realizations with $\hat\lambda_i\ge\hat\lambda_{\rm obs}$, the probability of a best-fit strength as large as the one found if the signal is absent.

For the selection-corrected comparison, in each realization of a run the tension of every model of the class in that fit is computed and the minimum taken; $q$ is then the fraction of realizations whose minimum lies below the observed minimum. Models of the same (density profile, $\vR$) pair with different channels and masses share one fit per bin and realization: the one with the lowest $T$ on the data is fitted, and the others follow from \cref{eq:rescale}. Because they mix the two terms of \cref{eq:halosignal} differently, their maps differ slightly; on the data the rescaled tensions agree with direct fits to within \XDselrsmax\%.

\input{sections/tab_app_calib_expected}

\subsection{Realizations of a different true sky}\label{app:calib:sky}

An alternative description A is fitted to the data in every bin, in the region, pixels and signal map of the description B of the fit, with the signal held at $\lambda_{\rm t}=0$ or 1. Realizations drawn from this fit are analyzed with B as the data. For $\lambda_{\rm t}=1$, the $p$-value of the observed tension is
\begin{equation}
p_\times=\frac{k_\times+1}{N+1},
\label{eq:pcross}
\end{equation}
with $k_\times$ the number of the $N$ realizations with $T_i\ge T_{\rm obs}$; an exclusion persists under sky A if $p_\times<0.05$. The fraction of these realizations with $T_i$ above the threshold calibrated in fit B is the rate at which a model that is present is excluded; it is 5\% if that threshold holds also for sky A. For $\lambda_{\rm t}=0$ I quote $q$, the exclusion rate and the median $\hat\lambda$, the signal that the mismatch alone produces. How well A describes the data is measured by
\begin{equation}
\Delta\ln\mathcal{L}_\times=\sum_b\Big[\ln\mathcal{L}_b^{\rm A}\big(\hat{\boldsymbol\theta}_b^{\rm A}\big)-\ln\mathcal{L}_b^{\rm B}\big(\hat{\boldsymbol\theta}_b^{\rm B}\big)\Big],
\label{eq:dlnLx}
\end{equation}
where $\mathcal{L}_b^{\rm A}$ and $\mathcal{L}_b^{\rm B}$ are the likelihoods of the two descriptions in bin $b$, both fitted without the resonant signal and with all their templates, on the data and on every realization of sky A with $\lambda_{\rm t}=1$. If A were the true sky, the value on the data would be typical of its realizations. A value on the data that is a fraction of their median, as quoted in \cref{sec:mismatch}, means that A is preferred over B by less than it would be if A were true; a value above the median means that B misses more of the data than it misses of realizations drawn from A.

\input{sections/tab_app_calib_sky}

%% file: sections/tab_app_calib_expected.tex
\begin{table}[t]
\centering
\small
\setlength{\tabcolsep}{3pt}\renewcommand{\arraystretch}{0.92}
\begin{tabular}{llcccccc}
\toprule
fit & model & $T_{\rm obs}$ & $\Tcrit$ & $q$ & excl. & $\hat\lambda_{\rm obs}$ & $p_\lambda$ \\
\midrule
\multicolumn{8}{l}{ring-based} \\
\hspace{0.5em}\SgrA\ fitted & Thelma, 81.7, $W_TZ_T$ 828 & 2.10 & 1.41 & 0.003 & 1.00 & 0.25 & 0.007 \\
\hspace{0.5em}inner $1^\circ$ masked & Thelma, 81.7, $W_TZ_T$ 828 & 2.23 & 1.31$^\ast$ & 0.017 & 1.00 & 0.22 & 0.017 \\
\hspace{0.5em}plane masked & m12w, 51.5, $W_TZ_T$ 641 & 5.79 & 1.24 & 0.663 & 1.00 & 0.00 & -- \\
\hspace{0.5em}inpainted bubbles & Thelma, 81.7, $W_TZ_T$ 565$^\dagger$ & 28.45 & 1.44$^\ast$ & 1.000 & 1.00 & 0.00 & -- \\
\hspace{0.5em}$10^\circ$ circle & m12w, 51.5, $W_TZ_T$ 641 & 2.85 & 2.16 & 0.373 & 0.79 & 0.00 & -- \\
\hspace{0.5em}$10^\circ$, sources masked & m12w, 51.5, $W_TZ_T$ 641 & 1.23 & 2.09 & 0.010 & 0.75 & 0.25 & 0.017 \\
\hspace{0.5em}\SgrA\ fitted & cored, MW14, 253.3, $W_TZ_T$ 684 & 5.74 & 1.21 & 0.360 & 1.00 & 0.00 & -- \\
\hspace{0.5em}inner $1^\circ$ masked & cored, MW14, 253.3, $W_TZ_T$ 684 & 6.81 & 1.21$^\ast$ & 0.513 & 1.00 & 0.00 & -- \\
\hspace{0.5em}plane masked & NFW, McM17, 51.5, $W_TZ_T$ 641 & 3.90 & 1.15 & 0.033 & 1.00 & 0.11 & 0.033 \\
\multicolumn{8}{l}{\giem} \\
\hspace{0.5em}with spherical & Thelma, 51.5, $t\bar t$ 883 & 1.74 & 1.11$^\ast$ & 0.000 & 1.00 & 0.47 & 0.003 \\
\hspace{0.5em}with spherical & cored, McM17, 51.5, $W_TZ_T$ 641 & 3.62 & 1.08 & 0.000 & 1.00 & 0.20 & 0.003 \\
\multicolumn{8}{l}{GALPROP-based} \\
\hspace{0.5em}with spherical & m12w, 51.5, $W^+W^-$ 466 & 1.73 & 1.10 & 0.000 & 1.00 & 0.45 & 0.003 \\
\hspace{0.5em}with spherical & cored, MW14, 253.3, $W_TZ_T$ 684 & 2.15 & 1.06 & 0.000 & 1.00 & 0.37 & 0.003 \\
\hspace{0.5em}\SgrA\ fitted & m12w, 51.5, $W^+W^-$ 466 & 1.03 & 1.09 & 0.000 & 1.00 & 0.85 & 0.003 \\
\hspace{0.5em}\SgrA\ fitted & NFW, MW14, 243.2, $W_TZ_T$ 684 & 1.39 & 1.08 & 0.000 & 1.00 & 0.65 & 0.003 \\
\hspace{0.5em}inner $1^\circ$ masked & m12w, 51.5, $W^+W^-$ 466 & 0.94 & 1.10$^\ast$ & 0.000 & 1.00 & 0.96 & 0.003 \\
\hspace{0.5em}inner $1^\circ$ masked & cored, MW14, 253.3, $W_TZ_T$ 684 & 1.24 & 1.07 & 0.000 & 1.00 & 0.70 & 0.003 \\
\hspace{0.5em}$10^\circ$ circle & m12w, 51.5, $W^+W^-$ 466 & 0.48 & 1.20$^\ast$ & 0.000 & 0.92 & 1.90 & 0.003 \\
\midrule
\multicolumn{8}{l}{\emph{smallest tension of the class}} \\
\multicolumn{8}{l}{ring-based} \\
\hspace{0.5em}\SgrA\ fitted & FIRE-2 (798) & 2.10 & -- & 0.007 & -- & 0.25 & 0.007 \\
\hspace{0.5em}inner $1^\circ$ masked & FIRE-2 (51) & 2.23 & -- & 0.023 & -- & 0.22 & 0.020 \\
\hspace{0.5em}\SgrA\ fitted & analytic (124) & 5.75 & -- & 0.383 & -- & 0.00 & -- \\
\multicolumn{8}{l}{\giem} \\
\hspace{0.5em}with spherical & FIRE-2 (51) & 1.74 & -- & 0.000 & -- & 0.47 & 0.003 \\
\multicolumn{8}{l}{GALPROP-based} \\
\hspace{0.5em}with spherical & FIRE-2 (53) & 1.73 & -- & 0.000 & -- & 0.45 & 0.003 \\
\bottomrule
\end{tabular}
\caption{Runs without the resonant signal (\cref{app:calib:expected}), 300 realizations each, grouped by interstellar-emission model. Unless noted, a fit uses the $40^\circ$ box with \SgrA\ fitted, both bulges and substructured bubbles; ``with spherical'' adds the spherical template. Model: halo (MW14: MWPotential2014, McM17: McMillan 2017 potential), $\vR$ in \kms, channel and mass in GeV; $^\dagger$: flat-bubbles foreground. $T_{\rm obs}$, $\hat\lambda_{\rm obs}$: tension and best-fit strength found on the data. \Tcrit: threshold of the model in the fit, from 300 realizations with the signal; \cref{tab:appchA,tab:appchB} list the threshold of the deciding calibration, which can be that of another model or use 1000 realizations. $q$: fraction of realizations with $T<T_{\rm obs}$; excl.: fraction with $T>\Tcrit$; $p_\lambda$: \cref{eq:p} with $k$ the number of realizations with $\hat\lambda\ge\hat\lambda_{\rm obs}$ (--: $\hat\lambda_{\rm obs}=0$). $^\ast$: threshold from a separate calibration of this model in which $\hat\lambda$ of every realization is recorded (\cref{app:calib:bias}); its $p$-value is 0.003, except 0.681 (GALPROP-based, inner $1^\circ$ masked) and 1.000 (GALPROP-based, $10^\circ$ circle). Lower block: smallest tension of the class over the number of models given in parentheses; $q$ is the fraction of realizations whose smallest tension lies below the observed one, and $\hat\lambda_{\rm obs}$ and $p_\lambda$ refer to the model that attains the observed minimum.}
\label{tab:calib-expected}
\end{table}

%% file: sections/tab_app_calib_sky.tex
\begin{table}[tp]
\centering
\small
\setlength{\tabcolsep}{3.5pt}\renewcommand{\arraystretch}{0.92}
\begin{tabular}{lcccccccc}
\toprule
 & \multicolumn{3}{c}{$\lambda_{\rm t}=0$} & \multicolumn{3}{c}{$\lambda_{\rm t}=1$} & \multicolumn{2}{c}{$\Delta\ln\mathcal{L}_\times$} \\
\cmidrule(lr){2-4}\cmidrule(lr){5-7}\cmidrule(lr){8-9}
true sky & $q$ & excl. & $\hat\lambda$ & $T$ & $p_\times$ & excl. & data & real. \\
\midrule
\multicolumn{9}{l}{ring-based, \SgrA\ fitted; Thelma, 81.7, $W_TZ_T$ 828; $T_{\rm obs}=2.10$, $\Tcrit=1.41$} \\
\hspace{0.5em}\giem\ + sph. & 0.037 & 1.000 & 0.00 & 0.93 & 0.003 & 0.007 & 3{,}980 & 7{,}405 \\
\hspace{0.5em}ring + sph. & 0.027 & 1.000 & 0.00 & 1.00 & 0.003 & 0.007 & 27.9 & 27.3 \\
\hspace{0.5em}ring, bar & 0.007 & 1.000 & 0.00 & 1.05 & 0.003 & 0.030 & 65.3 & 7.9 \\
\multicolumn{9}{l}{ring-based, \SgrA\ fitted; cored, MW14, 253.3, $W_TZ_T$ 684; $T_{\rm obs}=5.74$, $\Tcrit=1.21$} \\
\hspace{0.5em}\giem\ + sph. & 0.030 & 1.000 & 0.00 & 1.15 & 0.003 & 0.380 & 3{,}980 & 7{,}360 \\
\hspace{0.5em}ring + sph. & 0.637 & 1.000 & 0.00 & 0.97 & 0.003 & 0.027 & 27.9 & 24.4 \\
\hspace{0.5em}ring, bar & 0.347 & 1.000 & 0.00 & 1.01 & 0.003 & 0.053 & 65.3 & 8.4 \\
\multicolumn{9}{l}{ring-based, plane masked; m12w, 51.5, $W_TZ_T$ 641; $T_{\rm obs}=5.79$, $\Tcrit=1.24$} \\
\hspace{0.5em}\giem\ + sph. & -- & -- & -- & 1.09 & 0.003 & 0.260 & 2{,}198 & 3{,}527 \\
\hspace{0.5em}ring + sph. & -- & -- & -- & 0.96 & 0.003 & 0.020 & 4.4 & 13.3 \\
\hspace{0.5em}ring, bar & -- & -- & -- & 1.00 & 0.003 & 0.080 & 30.0 & 5.7 \\
\multicolumn{9}{l}{ring-based, plane masked; m12w, 51.5, $W_TZ_T$ 641, lowered spectrum; $T_{\rm obs}=2.33$, $\Tcrit=1.28$} \\
\hspace{0.5em}\giem\ + sph. & -- & -- & -- & 0.82 & 0.003 & 0.013 & 2{,}198 & -- \\
\hspace{0.5em}ring + sph. & -- & -- & -- & 0.91 & 0.003 & 0.020 & 4.4 & -- \\
\hspace{0.5em}ring, bar & -- & -- & -- & 0.97 & 0.003 & 0.050 & 30.0 & -- \\
\multicolumn{9}{l}{\giem, with spherical; Thelma, 51.5, $t\bar t$ 883; $T_{\rm obs}=1.74$, $\Tcrit=1.11$} \\
\hspace{0.5em}ring & 0.027 & 1.000 & 0.31 & 1.50 & 0.110 & 1.000 & $-$3{,}980 & 8{,}464 \\
\multicolumn{9}{l}{\giem, with spherical; cored, McM17, 51.5, $W_TZ_T$ 641; $T_{\rm obs}=3.62$, $\Tcrit=1.08$} \\
\hspace{0.5em}ring & 0.207 & 1.000 & 0.14 & 2.29 & 0.003 & 1.000 & $-$3{,}980 & 8{,}481 \\
\multicolumn{9}{l}{GALPROP-based, with spherical; m12w, 51.5, $W^+W^-$ 466; $T_{\rm obs}=1.73$, $\Tcrit=1.10$} \\
\hspace{0.5em}ring & 0.020 & 1.000 & 0.23 & 1.50 & 0.150 & 1.000 & 11{,}961 & 20{,}313 \\
\multicolumn{9}{l}{GALPROP-based, with spherical; cored, MW14, 253.3, $W_TZ_T$ 684; $T_{\rm obs}=2.15$, $\Tcrit=1.06$} \\
\hspace{0.5em}ring & 0.050 & 1.000 & 0.25 & 1.55 & 0.007 & 1.000 & 11{,}961 & 20{,}334 \\
\multicolumn{9}{l}{GALPROP-based, inner $1^\circ$ masked; m12w, 51.5, $W^+W^-$ 466; $T_{\rm obs}=0.94$, $\Tcrit=1.10$} \\
\hspace{0.5em}ring & 0.003 & 0.553 & 0.77 & 0.91 & 0.326 & 0.007 & 11{,}962 & 20{,}471 \\
\hspace{0.5em}\giem\ + sph. & 1.000 & 0.000 & 1.18 & 0.49 & 0.003 & 0.000 & 15{,}884 & 18{,}809 \\
\hspace{0.5em}GALPROP + sph. & 0.000 & 1.000 & 0.57 & 0.80 & 0.007 & 0.000 & 200 & 109 \\
\bottomrule
\end{tabular}
\caption{Runs with a different true sky (\cref{app:calib:sky}), 300 realizations each. Each block is one fit and one model, named as in \cref{tab:calib-expected}; the true sky is a different description fitted to the same data in the same region (ring: ring-based; GALPROP: GALPROP-based; + sph.: both bulges and the spherical template; bar: a stellar bar in place of the boxy bulge; otherwise both bulges), with the resonant signal at strength $\lambda_{\rm t}$. For $\lambda_{\rm t}=0$: quantile $q$ of $T_{\rm obs}$, fraction excluded by \Tcrit\ of the fit, median $\hat\lambda$. For $\lambda_{\rm t}=1$: median $T$, $p_\times$ of \cref{eq:pcross}, and the rate at which \Tcrit\ excludes the model although it is present. $\Delta\ln\mathcal{L}_\times$ of \cref{eq:dlnLx} on the data and its median over the realizations with $\lambda_{\rm t}=1$. --: not evaluated; with the plane masked no realizations without the signal were drawn, and for the lowered spectrum $\Delta\ln\mathcal{L}_\times$ was not evaluated on the realizations.}
\label{tab:calib-sky}
\end{table}

%% file: sections/app_verdicts.tex
\section{Verdicts of every fit}\label{app:verdicts}

This appendix lists the numbers behind every cell of \cref{fig:verdicts} and behind \cref{tab:counts}: the channel spectrum for the 75 descriptions of the GC emission and the four classes (\cref{tab:appchA,tab:appchB}), and the halo-anchored and lowered spectra for the two classes tested with them (\cref{tab:appanc}). The rows follow \cref{tab:gcmodels}: interstellar-emission model, then bubbles and excess templates, then region.

Each entry is one class in one fit. $T$ is the tension of the least-excluded model, the lowest among the accepted models of the class tested in that fit. For the anchored and lowered spectra the minimum is taken for each spectrum separately, and in the fits with the inpainted bubbles over the models of the flat-bubbles foreground only (\cref{sec:spectra}). The threshold \Tcrit\ and $p$ are those of the deciding model (\cref{sec:stat}), the calibrated model with the largest $p$; among calibrated models with equal $p$ it is the one with the lowest tension. Where the deciding model is not the least-excluded one, its tension is listed as $T_{\rm d}$; this happens in \XEndiffch\ cells with the channel spectrum, in \XEndiffanc\ with the anchored spectrum (marked $d$ in \cref{tab:appanc}; $T_{\rm d}$ is \XEdiffanclist\ in the order of the table) and in none with the lowered one. The color of \cref{fig:verdicts} is the ratio $T/\Tcrit$ of the deciding model.

Calibrations use 300 realizations, or 1000 where $p$ is marked $\dagger$ (\cref{app:calib:rule}); $p$ and \Tcrit\ then use all realizations, except in \XEnthreeh\ cells of the anchored spectrum, where \Tcrit\ is that of the first 300. A verdict symbol in parentheses marks a deciding $p$ within two sampling errors of 0.05 (\cref{sec:stat}). This is the case for \XEnnearch\ of the \XEncalch\ calibrated verdicts with the channel spectrum, \XEnnearchex\ excluded and \XEnnearchnot\ not excluded, of which the classes with baryons account for \XEnnearchbar\ and two belong to a pair of coinciding fits; for \XEnnearanc\ of the \XEncalanc\ with the anchored spectrum; and for \XEnnearlow\ of the \XEncallow\ with the lowered one.

Cells marked $T<1$ or $T>6$ have no calibration of their own (\cref{sec:stat}). In \XEnsubcal\ cells with the channel spectrum the least-excluded model has $T<1$ and was calibrated nevertheless, as a check of the first rule; the calibration is then listed, and all of them give $p\ge\XEsubcalpmin$. In the $10^\circ$ circle the mark $T>6$ stands for a tension above every threshold calibrated there, the largest of which is \XEtcircmax; it applies to \XEncircsix\ cells, with $T\ge\XEcircsixTmin$, and the other classes with $T>6$ in the circle are calibrated. The \XEnshareddesc\ fits that coincide with another one use the calibrations of their twin (\cref{app:gc:masks}). With the anchored and lowered spectra the tension of two twins can differ slightly, because the fit with both bulges and \SgrA\ fitted tests all models with other channels and masses and its twin only twenty of them (\cref{sec:spectra}).

\input{sections/tab_app_verdicts_channel_a}
\input{sections/tab_app_verdicts_channel_b}
\input{sections/tab_app_verdicts_anch}

%% file: sections/tab_app_verdicts_channel_a.tex
{\footnotesize\setlength{\tabcolsep}{2pt}
\begin{longtable}{llrrrrcrrrrc}
\caption{Channel spectrum, classes with baryons, in the 75 descriptions of the GC emission. Templates: bulges, both bulges; boxy, boxy bulge only; sph., spherical template only; bulges + sph., both; all with substructured bubbles; inpainted, both bulges with the inpainted bubbles. Regions of the $40^\circ$ box: \SgrA, with \SgrA\ fitted; $1^\circ$, inner $1^\circ$ masked; plane, plane masked. Regions of the $10^\circ$ circle: circle, with the plane masked; circle, src., also with the bright sources masked. $T$: least-excluded model; $T_{\rm d}$: deciding model, where it is a different one; \Tcrit, $p$: deciding calibration ($\dagger$: 1000 realizations; $s$: shared with a coinciding fit, \cref{app:gc:masks}). $\times$: excluded; $\circ$: not excluded, in parentheses where $p$ lies within two sampling errors of 0.05 (\cref{sec:stat}); $T<1$, $T>6$: decided without calibration.}\label{tab:appchA}\\
\toprule
 & \multicolumn{5}{c}{FIRE-2} & \multicolumn{5}{c}{analytic with baryons} \\
\cmidrule(lr){3-7}\cmidrule(lr){8-12}
templates & region & $T$ & $T_{\rm d}$ & \Tcrit & $p$ &  & $T$ & $T_{\rm d}$ & \Tcrit & $p$ \\
\midrule
\endfirsthead
\toprule
 & \multicolumn{5}{c}{FIRE-2} & \multicolumn{5}{c}{analytic with baryons} \\
\cmidrule(lr){3-7}\cmidrule(lr){8-12}
templates & region & $T$ & $T_{\rm d}$ & \Tcrit & $p$ &  & $T$ & $T_{\rm d}$ & \Tcrit & $p$ \\
\midrule
\endhead
\bottomrule
\endfoot
\multicolumn{12}{l}{\emph{ring-based}}\\
bulges & \SgrA & 2.10 &  & 1.41 & 0.003 & $\times$ & 5.74 &  & 1.21 & 0.003 & $\times$ \\
 & $1^\circ$ & 2.23 & 2.57 & 1.35 & 0.003 & $\times$ & 6.81 & \multicolumn{3}{c}{$T>6$} & $\times$ \\
 & plane & 5.79 &  & 1.24 & 0.003 & $\times$ & 3.90 &  & 1.15 & 0.003 & $\times$ \\
 & circle & 2.85 &  & 2.33 & 0.025$^\dagger$ & $\times$ & 2.33 & 2.40 & 1.67 & 0.007 & $\times$ \\
 & circle, src. & 1.23 &  & 2.09 & 0.332 & $\circ$ & 1.37 &  & 1.54 & 0.116 & $\circ$ \\[2pt]
boxy & \SgrA & 2.29 &  & 1.32 & 0.003 & $\times$ & 1.66 &  & 1.12 & 0.003 & $\times$ \\
 & $1^\circ$ & 2.21 & 2.53 & 1.35 & 0.003 & $\times$ & 6.37 & \multicolumn{3}{c}{$T>6$} & $\times$ \\
 & plane & 5.66 &  & 1.26 & 0.003 & $\times$ & 3.78 &  & 1.14 & 0.003 & $\times$ \\
 & circle & 2.82 &  & 2.34 & 0.018$^\dagger$ & $\times$ & 2.30 & 2.33 & 1.60 & 0.007 & $\times$ \\
 & circle, src. & 1.21 &  & 2.16 & 0.399 & $\circ$ & 1.36 &  & 1.51 & 0.123 & $\circ$ \\[2pt]
sph. & \SgrA & 8.42 & \multicolumn{3}{c}{$T>6$} & $\times$ & 6.93 & \multicolumn{3}{c}{$T>6$} & $\times$ \\
 & $1^\circ$ & 2.01 &  & 1.42 & 0.002$^\dagger$ & $\times$ & 4.83 &  & 1.45 & 0.003 & $\times$ \\
 & plane & 18.2 & \multicolumn{3}{c}{$T>6$} & $\times$ & 3.80 &  & 1.57 & 0.003 & $\times$ \\
 & circle & 5.27 &  & 4.08 & 0.002$^\dagger$ & $\times$ & 3.88 & 4.14 & 3.07 & 0.007$^\dagger$ & $\times$ \\
 & circle, src. & 3.22 & 3.55 & 4.23 & 0.150 & $\circ$ & 2.21 & 2.67 & 2.87 & 0.088$^\dagger$ & $\circ$ \\[2pt]
bulges + sph. & \SgrA & 2.10 & 2.41 & 1.36 & 0.003 & $\times$ & 7.60 & \multicolumn{3}{c}{$T>6$} & $\times$ \\
 & $1^\circ$ & 2.23 &  & 1.38 & 0.003 & $\times$ & 6.84 & \multicolumn{3}{c}{$T>6$} & $\times$ \\
 & plane & 8.03 & \multicolumn{3}{c}{$T>6$} & $\times$ & 7.70 & \multicolumn{3}{c}{$T>6$} & $\times$ \\
 & circle & 3.60 & 3.61 & 3.60 & 0.04995$^\dagger$ & ($\times$) & 4.37 &  & 3.48 & 0.007$^\dagger$ & $\times$ \\
 & circle, src. & 2.58 & 2.76 & 3.85 & 0.262 & $\circ$ & 2.55 &  & 2.91 & 0.137 & $\circ$ \\[2pt]
inpainted & \SgrA & 28.5 & \multicolumn{3}{c}{$T>6$} & $\times$ & 12.1 & \multicolumn{3}{c}{$T>6$} & $\times$ \\
 & $1^\circ$ & 29.7 & \multicolumn{3}{c}{$T>6$} & $\times$ & 58.3 & \multicolumn{3}{c}{$T>6$} & $\times$ \\
 & plane & 10.2 & \multicolumn{3}{c}{$T>6$} & $\times$ & 36.9 & \multicolumn{3}{c}{$T>6$} & $\times$ \\
 & circle & 6.76 &  & 4.34 & 0.003 & $\times$ & 10.0 & 10.8 & 1.34 & 0.003 & $\times$ \\
 & circle, src. & 3.71 &  & 4.20 & 0.103 & $\circ$ & 4.85 &  & 1.31 & 0.003 & $\times$ \\
\midrule
\multicolumn{12}{l}{\emph{GALPROP-based}}\\
bulges & \SgrA & 1.03 &  & 1.10 & 0.211$^\dagger$ & $\circ$ & 1.39 &  & 1.08 & 0.003 & $\times$ \\
 & $1^\circ$ & 0.94 &  & 1.09 & 0.718 & $\circ$ & 1.24 &  & 1.07 & 0.003 & $\times$ \\
 & plane & 0.59 & \multicolumn{3}{c}{$T<1$} & $\circ$ & 0.80 & \multicolumn{3}{c}{$T<1$} & $\circ$ \\
 & circle & 0.48 & \multicolumn{3}{c}{$T<1$} & $\circ$ & 0.61 & \multicolumn{3}{c}{$T<1$} & $\circ$ \\
 & circle, src. & 0.49 & \multicolumn{3}{c}{$T<1$} & $\circ$ & 0.62 & \multicolumn{3}{c}{$T<1$} & $\circ$ \\[2pt]
boxy & \SgrA & 1.00 &  & 1.09 & 0.276$^\dagger$ & $\circ$ & 1.22 &  & 1.05 & 0.003 & $\times$ \\
 & $1^\circ$ & 0.94 &  & 1.09 & 0.658 & $\circ$ & 1.24 &  & 1.05 & 0.007 & $\times$ \\
 & plane & 0.59 & \multicolumn{3}{c}{$T<1$} & $\circ$ & 0.80 & \multicolumn{3}{c}{$T<1$} & $\circ$ \\
 & circle & 0.48 & \multicolumn{3}{c}{$T<1$} & $\circ$ & 0.61 & \multicolumn{3}{c}{$T<1$} & $\circ$ \\
 & circle, src. & 0.49 & \multicolumn{3}{c}{$T<1$} & $\circ$ & 0.62 & \multicolumn{3}{c}{$T<1$} & $\circ$ \\[2pt]
sph. & \SgrA & 2.05 & 2.16 & 1.03 & 0.003 & $\times$ & 2.28 &  & 1.01 & 0.003 & $\times$ \\
 & $1^\circ$ & 1.38 & 1.63 & 1.07 & 0.003 & $\times$ & 1.78 &  & 1.04 & 0.003 & $\times$ \\
 & plane & 1.76 & 2.23 & 1.03$^{s}$ & 0.003 & $\times$ & 1.63 &  & 1.13$^{s}$ & 0.003 & $\times$ \\
 & circle & 0.95 & 1.06 & 1.32$^{s}$ & 0.193 & $\circ$ & 1.10 &  & 1.51$^{s}$ & 0.299 & $\circ$ \\
 & circle, src. & 1.64 & 1.68 & 1.84 & 0.070$^\dagger$ & $\circ$ & 1.28 &  & 1.34 & 0.071$^\dagger$ & $\circ$ \\[2pt]
bulges + sph. & \SgrA & 1.73 &  & 1.10 & 0.003 & $\times$ & 2.15 &  & 1.06 & 0.003 & $\times$ \\
 & $1^\circ$ & 1.38 & 1.64 & 1.13 & 0.003 & $\times$ & 1.79 &  & 1.06 & 0.003 & $\times$ \\
 & plane & 1.76 & 2.23 & 1.03 & 0.003 & $\times$ & 1.63 &  & 1.13 & 0.003 & $\times$ \\
 & circle & 0.95 & 1.06 & 1.32 & 0.193 & $\circ$ & 1.10 &  & 1.51 & 0.299 & $\circ$ \\
 & circle, src. & 1.63 & 1.68 & 2.15 & 0.106 & $\circ$ & 1.28 &  & 1.82 & 0.279 & $\circ$ \\[2pt]
inpainted & \SgrA & 52.1 & \multicolumn{3}{c}{$T>6$} & $\times$ & 4.88 &  & 1.06 & 0.003 & $\times$ \\
 & $1^\circ$ & 37.2 & \multicolumn{3}{c}{$T>6$} & $\times$ & 43.5 & \multicolumn{3}{c}{$T>6$} & $\times$ \\
 & plane & 0.97 &  & 1.03 & 0.216 & $\circ$ & 1.35 &  & 1.06 & 0.003 & $\times$ \\
 & circle & 0.87 &  & 1.38 & 0.654 & $\circ$ & 1.09 &  & 1.25 & 0.174$^\dagger$ & $\circ$ \\
 & circle, src. & 0.96 &  & 1.35 & 0.266 & $\circ$ & 1.24 &  & 1.12 & 0.021$^\dagger$ & $\times$ \\
\midrule
\multicolumn{12}{l}{\emph{\giem}}\\
bulges & \SgrA & 1.68 &  & 1.11 & 0.003 & $\times$ & 3.45 &  & 1.06 & 0.003 & $\times$ \\
 & $1^\circ$ & 1.89 & 2.12 & 1.12 & 0.003 & $\times$ & 3.90 &  & 1.08 & 0.003 & $\times$ \\
 & plane & 1.53 & 1.66 & 1.06 & 0.003 & $\times$ & 3.16 &  & 1.04 & 0.003 & $\times$ \\
 & circle & 4.74 &  & 1.54 & 0.003 & $\times$ & 5.27 &  & 1.34 & 0.003 & $\times$ \\
 & circle, src. & 3.68 &  & 1.47 & 0.003 & $\times$ & 3.60 &  & 1.19 & 0.003 & $\times$ \\[2pt]
boxy & \SgrA & 1.68 &  & 1.11$^{s}$ & 0.003 & $\times$ & 3.45 &  & 1.06$^{s}$ & 0.003 & $\times$ \\
 & $1^\circ$ & 1.89 & 2.12 & 1.12$^{s}$ & 0.003 & $\times$ & 3.90 &  & 1.08$^{s}$ & 0.003 & $\times$ \\
 & plane & 1.53 & 1.66 & 1.06$^{s}$ & 0.003 & $\times$ & 3.16 &  & 1.04$^{s}$ & 0.003 & $\times$ \\
 & circle & 4.74 &  & 1.54$^{s}$ & 0.003 & $\times$ & 5.27 &  & 1.34$^{s}$ & 0.003 & $\times$ \\
 & circle, src. & 3.68 &  & 1.47$^{s}$ & 0.003 & $\times$ & 3.60 &  & 1.19$^{s}$ & 0.003 & $\times$ \\[2pt]
sph. & \SgrA & 1.54 & 1.70 & 1.06 & 0.003 & $\times$ & 2.98 &  & 1.04 & 0.003 & $\times$ \\
 & $1^\circ$ & 1.94 & 2.17 & 1.11 & 0.003 & $\times$ & 3.89 &  & 1.08 & 0.003 & $\times$ \\
 & plane & 1.89 & 2.06 & 1.10 & 0.003 & $\times$ & 4.29 &  & 1.07 & 0.003 & $\times$ \\
 & circle & 3.91 &  & 1.58 & 0.003 & $\times$ & 4.59 &  & 1.50 & 0.003 & $\times$ \\
 & circle, src. & 5.68 &  & 3.48 & 0.003 & $\times$ & 5.37 &  & 3.15 & 0.003 & $\times$ \\[2pt]
bulges + sph. & \SgrA & 1.74 & 1.90 & 1.10 & 0.003 & $\times$ & 3.62 &  & 1.08 & 0.003 & $\times$ \\
 & $1^\circ$ & 1.95 & 2.18 & 1.13 & 0.003 & $\times$ & 4.05 &  & 1.09 & 0.003 & $\times$ \\
 & plane & 1.84 & 2.01 & 1.11 & 0.003 & $\times$ & 4.22 &  & 1.10 & 0.003 & $\times$ \\
 & circle & 5.83 &  & 3.07 & 0.003 & $\times$ & 8.21 &  & 2.78 & 0.003 & $\times$ \\
 & circle, src. & 6.66 &  & 4.23 & 0.003 & $\times$ & 6.77 &  & 3.45 & 0.003 & $\times$ \\[2pt]
inpainted & \SgrA & 68.7 & \multicolumn{3}{c}{$T>6$} & $\times$ & 142 & \multicolumn{3}{c}{$T>6$} & $\times$ \\
 & $1^\circ$ & 74.9 & \multicolumn{3}{c}{$T>6$} & $\times$ & 149 & \multicolumn{3}{c}{$T>6$} & $\times$ \\
 & plane & 35.0 & \multicolumn{3}{c}{$T>6$} & $\times$ & 82.7 & \multicolumn{3}{c}{$T>6$} & $\times$ \\
 & circle & 9.80 &  & 1.83 & 0.003 & $\times$ & 17.2 & \multicolumn{3}{c}{$T>6$} & $\times$ \\
 & circle, src. & 7.87 &  & 1.92 & 0.003 & $\times$ & 11.9 & \multicolumn{3}{c}{$T>6$} & $\times$ \\
\end{longtable}}

%% file: sections/tab_app_verdicts_channel_b.tex
{\footnotesize\setlength{\tabcolsep}{2pt}
\begin{longtable}{llrrrrcrrrrc}
\caption{Channel spectrum, halos without baryons and the \rhosq\ reference. Columns and abbreviations as in \cref{tab:appchA}.}\label{tab:appchB}\\
\toprule
 & \multicolumn{5}{c}{without baryons} & \multicolumn{5}{c}{\rhosq\ reference} \\
\cmidrule(lr){3-7}\cmidrule(lr){8-12}
templates & region & $T$ & $T_{\rm d}$ & \Tcrit & $p$ &  & $T$ & $T_{\rm d}$ & \Tcrit & $p$ \\
\midrule
\endfirsthead
\toprule
 & \multicolumn{5}{c}{without baryons} & \multicolumn{5}{c}{\rhosq\ reference} \\
\cmidrule(lr){3-7}\cmidrule(lr){8-12}
templates & region & $T$ & $T_{\rm d}$ & \Tcrit & $p$ &  & $T$ & $T_{\rm d}$ & \Tcrit & $p$ \\
\midrule
\endhead
\bottomrule
\endfoot
\multicolumn{12}{l}{\emph{ring-based}}\\
bulges & \SgrA & 2.07 &  & 1.30 & 0.003 & $\times$ & 4.40 &  & 1.11 & 0.003 & $\times$ \\
 & $1^\circ$ & 2.39 & 2.43 & 1.39 & 0.003 & $\times$ & 37.8 & \multicolumn{3}{c}{$T>6$} & $\times$ \\
 & plane & 6.78 & \multicolumn{3}{c}{$T>6$} & $\times$ & 4.97 &  & 1.19 & 0.003 & $\times$ \\
 & circle & 2.87 &  & 2.32 & 0.013 & $\times$ & 2.28 &  & 1.49 & 0.003 & $\times$ \\
 & circle, src. & 0.76 & \multicolumn{3}{c}{$T<1$} & $\circ$ & 1.43 &  & 1.40 & 0.042$^\dagger$ & ($\times$) \\[2pt]
boxy & \SgrA & 0.44 & \multicolumn{3}{c}{$T<1$} & $\circ$ & 1.44 &  & 1.09 & 0.003 & $\times$ \\
 & $1^\circ$ & 2.39 & 2.45 & 1.36 & 0.003 & $\times$ & 40.4 & \multicolumn{3}{c}{$T>6$} & $\times$ \\
 & plane & 6.71 & \multicolumn{3}{c}{$T>6$} & $\times$ & 4.75 &  & 1.18 & 0.003 & $\times$ \\
 & circle & 2.75 &  & 2.35 & 0.026$^\dagger$ & $\times$ & 2.25 &  & 1.51 & 0.003 & $\times$ \\
 & circle, src. & 0.73 & \multicolumn{3}{c}{$T<1$} & $\circ$ & 1.43 &  & 1.37 & 0.030$^\dagger$ & $\times$ \\[2pt]
sph. & \SgrA & 10.2 & \multicolumn{3}{c}{$T>6$} & $\times$ & 41.1 & \multicolumn{3}{c}{$T>6$} & $\times$ \\
 & $1^\circ$ & 5.33 &  & 1.32 & 0.003 & $\times$ & 13.0 & \multicolumn{3}{c}{$T>6$} & $\times$ \\
 & plane & 8.34 & \multicolumn{3}{c}{$T>6$} & $\times$ & 15.3 & \multicolumn{3}{c}{$T>6$} & $\times$ \\
 & circle & 4.95 &  & 4.26 & 0.017$^\dagger$ & $\times$ & 5.81 &  & 3.76 & 0.007 & $\times$ \\
 & circle, src. & 2.72 &  & 3.96 & 0.425 & $\circ$ & 3.93 &  & 3.42 & 0.012$^\dagger$ & $\times$ \\[2pt]
bulges + sph. & \SgrA & 2.14 &  & 1.34 & 0.003 & $\times$ & 40.9 & \multicolumn{3}{c}{$T>6$} & $\times$ \\
 & $1^\circ$ & 2.39 &  & 1.34 & 0.003 & $\times$ & 38.2 & \multicolumn{3}{c}{$T>6$} & $\times$ \\
 & plane & 7.84 & \multicolumn{3}{c}{$T>6$} & $\times$ & 13.8 & \multicolumn{3}{c}{$T>6$} & $\times$ \\
 & circle & 3.23 &  & 3.61 & 0.110 & $\circ$ & 5.44 &  & 4.58 & 0.010 & $\times$ \\
 & circle, src. & 1.98 &  & 3.74 & 0.641 & $\circ$ & 3.97 &  & 3.71 & 0.032$^\dagger$ & $\times$ \\[2pt]
inpainted & \SgrA & 0.71 & \multicolumn{3}{c}{$T<1$} & $\circ$ & 48.8 & \multicolumn{3}{c}{$T>6$} & $\times$ \\
 & $1^\circ$ & 0.79 & \multicolumn{3}{c}{$T<1$} & $\circ$ & 133 & \multicolumn{3}{c}{$T>6$} & $\times$ \\
 & plane & 0.32 & \multicolumn{3}{c}{$T<1$} & $\circ$ & 46.9 & \multicolumn{3}{c}{$T>6$} & $\times$ \\
 & circle & 1.79 &  & 2.43 & 0.342 & $\circ$ & 10.8 &  & 1.59 & 0.003 & $\times$ \\
 & circle, src. & 0.91 & \multicolumn{3}{c}{$T<1$} & $\circ$ & 5.24 &  & 1.55 & 0.003 & $\times$ \\
\midrule
\multicolumn{12}{l}{\emph{GALPROP-based}}\\
bulges & \SgrA & 0.38 & \multicolumn{3}{c}{$T<1$} & $\circ$ & 1.76 &  & 1.07 & 0.003 & $\times$ \\
 & $1^\circ$ & 0.48 & \multicolumn{3}{c}{$T<1$} & $\circ$ & 1.80 &  & 1.13 & 0.003 & $\times$ \\
 & plane & 0.25 & \multicolumn{3}{c}{$T<1$} & $\circ$ & 0.95 &  & 1.03 & 0.449$^\dagger$ & $\circ$ \\
 & circle & 0.15 & \multicolumn{3}{c}{$T<1$} & $\circ$ & 0.83 & \multicolumn{3}{c}{$T<1$} & $\circ$ \\
 & circle, src. & 0.16 & \multicolumn{3}{c}{$T<1$} & $\circ$ & 0.82 & \multicolumn{3}{c}{$T<1$} & $\circ$ \\[2pt]
boxy & \SgrA & 0.29 & \multicolumn{3}{c}{$T<1$} & $\circ$ & 1.40 &  & 1.03 & 0.003 & $\times$ \\
 & $1^\circ$ & 0.48 & \multicolumn{3}{c}{$T<1$} & $\circ$ & 1.80 &  & 1.12 & 0.003 & $\times$ \\
 & plane & 0.25 & \multicolumn{3}{c}{$T<1$} & $\circ$ & 0.95 &  & 1.03 & 0.437$^\dagger$ & $\circ$ \\
 & circle & 0.15 & \multicolumn{3}{c}{$T<1$} & $\circ$ & 0.82 & \multicolumn{3}{c}{$T<1$} & $\circ$ \\
 & circle, src. & 0.16 & \multicolumn{3}{c}{$T<1$} & $\circ$ & 0.82 & \multicolumn{3}{c}{$T<1$} & $\circ$ \\[2pt]
sph. & \SgrA & 1.25 &  & 1.22 & 0.040$^\dagger$ & ($\times$) & 3.34 &  & 1.04 & 0.003 & $\times$ \\
 & $1^\circ$ & 0.89 &  & 1.16 & 0.468 & $\circ$ & 2.54 &  & 1.09 & 0.003 & $\times$ \\
 & plane & 0.91 &  & 0.94$^{s}$ & 0.077$^\dagger$ & $\circ$ & 1.68 &  & 1.10$^{s}$ & 0.003 & $\times$ \\
 & circle & 0.30 & \multicolumn{3}{c}{$T<1$} & $\circ$ & 1.20 &  & 1.91$^{s}$ & 0.422 & $\circ$ \\
 & circle, src. & 0.40 & \multicolumn{3}{c}{$T<1$} & $\circ$ & 1.29 &  & 1.36 & 0.064$^\dagger$ & ($\circ$) \\[2pt]
bulges + sph. & \SgrA & 1.00 &  & 1.75 & 0.608 & $\circ$ & 3.36 &  & 1.13 & 0.003 & $\times$ \\
 & $1^\circ$ & 0.89 &  & 1.20 & 0.591 & $\circ$ & 2.54 &  & 1.21 & 0.003 & $\times$ \\
 & plane & 0.91 &  & 0.94 & 0.077$^\dagger$ & $\circ$ & 1.68 &  & 1.10 & 0.003 & $\times$ \\
 & circle & 0.30 & \multicolumn{3}{c}{$T<1$} & $\circ$ & 1.20 &  & 1.91 & 0.422 & $\circ$ \\
 & circle, src. & 0.40 & \multicolumn{3}{c}{$T<1$} & $\circ$ & 1.29 &  & 1.98 & 0.279 & $\circ$ \\[2pt]
inpainted & \SgrA & 0.39 & \multicolumn{3}{c}{$T<1$} & $\circ$ & 8.42 & \multicolumn{3}{c}{$T>6$} & $\times$ \\
 & $1^\circ$ & 0.53 & \multicolumn{3}{c}{$T<1$} & $\circ$ & 97.8 & \multicolumn{3}{c}{$T>6$} & $\times$ \\
 & plane & 0.26 & \multicolumn{3}{c}{$T<1$} & $\circ$ & 2.45 &  & 1.05 & 0.003 & $\times$ \\
 & circle & 0.12 & \multicolumn{3}{c}{$T<1$} & $\circ$ & 2.10 &  & 1.19 & 0.003 & $\times$ \\
 & circle, src. & 0.11 & \multicolumn{3}{c}{$T<1$} & $\circ$ & 2.06 &  & 1.14 & 0.003 & $\times$ \\
\midrule
\multicolumn{12}{l}{\emph{\giem}}\\
bulges & \SgrA & 0.95 &  & 1.14 & 0.491$^\dagger$ & $\circ$ & 38.4 & \multicolumn{3}{c}{$T>6$} & $\times$ \\
 & $1^\circ$ & 0.93 &  & 1.17 & 0.705$^\dagger$ & $\circ$ & 10.1 & \multicolumn{3}{c}{$T>6$} & $\times$ \\
 & plane & 0.88 &  & 1.07 & 0.496$^\dagger$ & $\circ$ & 4.28 &  & 1.07 & 0.003 & $\times$ \\
 & circle & 2.27 &  & 1.88 & 0.021$^\dagger$ & $\times$ & 5.40 &  & 1.32 & 0.003 & $\times$ \\
 & circle, src. & 1.63 &  & 1.55 & 0.045$^\dagger$ & ($\times$) & 3.57 &  & 1.21 & 0.003 & $\times$ \\[2pt]
boxy & \SgrA & 0.95 &  & 1.14$^{s}$ & 0.491$^\dagger$ & $\circ$ & 38.4 & \multicolumn{3}{c}{$T>6$} & $\times$ \\
 & $1^\circ$ & 0.93 &  & 1.17$^{s}$ & 0.705$^\dagger$ & $\circ$ & 10.1 & \multicolumn{3}{c}{$T>6$} & $\times$ \\
 & plane & 0.88 &  & 1.07$^{s}$ & 0.496$^\dagger$ & $\circ$ & 4.28 &  & 1.07$^{s}$ & 0.003 & $\times$ \\
 & circle & 2.27 &  & 1.88$^{s}$ & 0.021$^\dagger$ & $\times$ & 5.40 &  & 1.32$^{s}$ & 0.003 & $\times$ \\
 & circle, src. & 1.63 &  & 1.55$^{s}$ & 0.045$^\dagger$ & ($\times$) & 3.57 &  & 1.21$^{s}$ & 0.003 & $\times$ \\[2pt]
sph. & \SgrA & 0.87 &  & 1.08 & 0.841 & $\circ$ & 31.8 & \multicolumn{3}{c}{$T>6$} & $\times$ \\
 & $1^\circ$ & 0.94 &  & 1.17 & 0.706$^\dagger$ & $\circ$ & 9.29 & \multicolumn{3}{c}{$T>6$} & $\times$ \\
 & plane & 1.18 &  & 1.11 & 0.024$^\dagger$ & $\times$ & 6.34 & \multicolumn{3}{c}{$T>6$} & $\times$ \\
 & circle & 1.10 &  & 1.62 & 0.196 & $\circ$ & 4.97 &  & 1.91 & 0.003 & $\times$ \\
 & circle, src. & 1.48 &  & 2.61 & 0.429 & $\circ$ & 5.81 &  & 2.51 & 0.003 & $\times$ \\[2pt]
bulges + sph. & \SgrA & 1.02 &  & 1.16 & 0.272 & $\circ$ & 69.8 & \multicolumn{3}{c}{$T>6$} & $\times$ \\
 & $1^\circ$ & 0.95 &  & 1.24 & 0.756$^\dagger$ & $\circ$ & 11.3 & \multicolumn{3}{c}{$T>6$} & $\times$ \\
 & plane & 1.16 &  & 1.17 & 0.055$^\dagger$ & ($\circ$) & 6.29 & \multicolumn{3}{c}{$T>6$} & $\times$ \\
 & circle & 2.55 & 2.97 & 2.82 & 0.038$^\dagger$ & ($\times$) & 8.51 &  & 3.21 & 0.003 & $\times$ \\
 & circle, src. & 2.55 &  & 2.91 & 0.106$^\dagger$ & $\circ$ & 7.57 &  & 3.33 & 0.003 & $\times$ \\[2pt]
inpainted & \SgrA & 1.36 &  & 1.21 & 0.013 & $\times$ & 333 & \multicolumn{3}{c}{$T>6$} & $\times$ \\
 & $1^\circ$ & 1.50 &  & 1.20 & 0.003 & $\times$ & 284 & \multicolumn{3}{c}{$T>6$} & $\times$ \\
 & plane & 1.01 &  & 1.12 & 0.232$^\dagger$ & $\circ$ & 126 & \multicolumn{3}{c}{$T>6$} & $\times$ \\
 & circle & 1.40 &  & 2.28 & 0.419 & $\circ$ & 24.9 & \multicolumn{3}{c}{$T>6$} & $\times$ \\
 & circle, src. & 0.95 & \multicolumn{3}{c}{$T<1$} & $\circ$ & 14.0 & \multicolumn{3}{c}{$T>6$} & $\times$ \\
\end{longtable}}

%% file: sections/tab_app_verdicts_anch.tex
{\scriptsize\setlength{\tabcolsep}{1.6pt}
\begin{longtable}{llrrrcrrrcrrrcrrrc}
\caption{Halo-anchored and lowered spectra, classes with baryons, in the 75 descriptions of the GC emission. Abbreviations as in \cref{tab:appchA}; $s$: the threshold is that of the coinciding fit (\cref{app:gc:masks}); $d$: threshold and $p$ of the deciding model, which is not the least-excluded one (its tension is given in the text).}\label{tab:appanc}\\
\toprule
 & \multicolumn{4}{c}{FIRE-2, anchored} & \multicolumn{4}{c}{FIRE-2, lowered} & \multicolumn{4}{c}{analytic, anchored} & \multicolumn{4}{c}{analytic, lowered} \\
\cmidrule(lr){3-6}\cmidrule(lr){7-10}\cmidrule(lr){11-14}\cmidrule(lr){15-18}
templates & region & $T$ & \Tcrit & $p$ &  & $T$ & \Tcrit & $p$ &  & $T$ & \Tcrit & $p$ &  & $T$ & \Tcrit & $p$ \\
\midrule
\endfirsthead
\toprule
 & \multicolumn{4}{c}{FIRE-2, anchored} & \multicolumn{4}{c}{FIRE-2, lowered} & \multicolumn{4}{c}{analytic, anchored} & \multicolumn{4}{c}{analytic, lowered} \\
\cmidrule(lr){3-6}\cmidrule(lr){7-10}\cmidrule(lr){11-14}\cmidrule(lr){15-18}
templates & region & $T$ & \Tcrit & $p$ &  & $T$ & \Tcrit & $p$ &  & $T$ & \Tcrit & $p$ &  & $T$ & \Tcrit & $p$ \\
\midrule
\endhead
\bottomrule
\endfoot
\multicolumn{18}{l}{\emph{ring-based}}\\
bulges & \SgrA & 1.47 & 1.39 & 0.021$^\dagger$ & $\times$ & 1.18 & 1.32 & 0.163 & $\circ$ & 2.29 & 1.23 & 0.003 & $\times$ & 1.86 & 1.21 & 0.003 & $\times$ \\
 & $1^\circ$ & 1.51 & 1.33 & 0.014$^\dagger$ & $\times$ & 1.21 & 1.37 & 0.110 & $\circ$ & 2.36 & 1.20 & 0.003 & $\times$ & 1.91 & 1.19 & 0.003 & $\times$ \\
 & plane & 2.81 & 1.27 & 0.003 & $\times$ & 2.33 & 1.28 & 0.003 & $\times$ & 2.94 & 1.16 & 0.003 & $\times$ & 2.42 & 1.16 & 0.003 & $\times$ \\
 & circle & 1.61 & 2.15 & 0.164$^\dagger$ & $\circ$ & 1.29 & 2.18 & 0.332 & $\circ$ & 1.75 & 1.53 & 0.031$^\dagger$ & $\times$ & 1.41 & 1.67 & 0.156 & $\circ$ \\
 & circle, src. & 1.12 & 1.99 & 0.485 & $\circ$ & 0.92 & \multicolumn{2}{c}{$T<1$} & $\circ$ & 1.27 & 1.43 & 0.176 & $\circ$ & 1.03 & 1.60 & 0.515 & $\circ$ \\[2pt]
boxy & \SgrA & 1.54 & 1.38 & 0.020 & $\times$ & 1.23 & 1.39 & 0.147$^\dagger$ & $\circ$ & 1.61 & 1.20 & 0.003 & $\times$ & 1.31 & 1.19 & 0.017 & $\times$ \\
 & $1^\circ$ & 1.49 & 1.32 & 0.010 & $\times$ & 1.20 & 1.36 & 0.166 & $\circ$ & 2.30 & 1.20 & 0.003 & $\times$ & 1.86 & 1.20 & 0.003 & $\times$ \\
 & plane & 2.75 & 1.29 & 0.003 & $\times$ & 2.27 & 1.27 & 0.003 & $\times$ & 2.87 & 1.16 & 0.003 & $\times$ & 2.36 & 1.18 & 0.003 & $\times$ \\
 & circle & 1.59 & 2.11 & 0.163 & $\circ$ & 1.28 & 2.57 & 0.322 & $\circ$ & 1.72 & 1.59$^{d}$ & 0.032$^\dagger$ & $\times$ & 1.39 & 1.76 & 0.136 & $\circ$ \\
 & circle, src. & 1.11 & 1.92 & 0.522 & $\circ$ & 0.91 & \multicolumn{2}{c}{$T<1$} & $\circ$ & 1.26 & 1.55 & 0.176 & $\circ$ & 1.03 & 1.58 & 0.515 & $\circ$ \\[2pt]
sph. & \SgrA & 2.29 & 1.36 & 0.003 & $\times$ & 1.83 & 1.43 & 0.003 & $\times$ & 5.67 & 1.26 & 0.003 & $\times$ & 4.56 & 1.27 & 0.003 & $\times$ \\
 & $1^\circ$ & 1.35 & 1.37 & 0.064$^\dagger$ & ($\circ$) & 1.10 & 1.44 & 0.352 & $\circ$ & 2.81 & 1.25 & 0.003 & $\times$ & 2.26 & 1.24 & 0.003 & $\times$ \\
 & plane & 12.0 & \multicolumn{2}{c}{$T>6$} & $\times$ & 9.90 & \multicolumn{2}{c}{$T>6$} & $\times$ & 3.30 & 2.18 & 0.003 & $\times$ & 2.71 & 1.97 & 0.007 & $\times$ \\
 & circle & 4.00 & 4.11 & 0.063$^\dagger$ & ($\circ$) & 3.19 & 3.64 & 0.119$^\dagger$ & $\circ$ & 2.46 & 2.78$^{d}$ & 0.079$^\dagger$ & $\circ$ & 2.01 & 2.37 & 0.126 & $\circ$ \\
 & circle, src. & 3.24 & 4.14 & 0.239 & $\circ$ & 2.65 & 3.82 & 0.319 & $\circ$ & 1.85 & 2.14 & 0.166 & $\circ$ & 1.53 & 2.38 & 0.292 & $\circ$ \\[2pt]
bulges + sph. & \SgrA & 1.50 & 1.33 & 0.013 & $\times$ & 1.22 & 1.42 & 0.203 & $\circ$ & 2.65 & 1.23 & 0.003 & $\times$ & 2.16 & 1.23 & 0.003 & $\times$ \\
 & $1^\circ$ & 1.51 & 1.46 & 0.024$^\dagger$ & $\times$ & 1.21 & 1.44 & 0.166 & $\circ$ & 2.36 & 1.27 & 0.003 & $\times$ & 1.91 & 1.26 & 0.003 & $\times$ \\
 & plane & 5.01 & 1.46 & 0.003 & $\times$ & 4.26 & 1.61 & 0.003 & $\times$ & 3.88 & 2.29 & 0.003 & $\times$ & 3.17 & 2.23 & 0.003 & $\times$ \\
 & circle & 2.65 & 3.63 & 0.289 & $\circ$ & 2.14 & 3.07 & 0.379 & $\circ$ & 2.76 & 3.36$^{d}$ & 0.176 & $\circ$ & 2.25 & 2.85 & 0.146 & $\circ$ \\
 & circle, src. & 2.63 & 4.10 & 0.352 & $\circ$ & 2.15 & 3.45 & 0.449 & $\circ$ & 2.07 & 2.47 & 0.146 & $\circ$ & 1.72 & 2.77 & 0.306 & $\circ$ \\[2pt]
inpainted & \SgrA & 17.4 & \multicolumn{2}{c}{$T>6$} & $\times$ & 14.6 & \multicolumn{2}{c}{$T>6$} & $\times$ & 12.4 & \multicolumn{2}{c}{$T>6$} & $\times$ & 10.1 & \multicolumn{2}{c}{$T>6$} & $\times$ \\
 & $1^\circ$ & 17.6 & \multicolumn{2}{c}{$T>6$} & $\times$ & 14.6 & \multicolumn{2}{c}{$T>6$} & $\times$ & 40.5 & \multicolumn{2}{c}{$T>6$} & $\times$ & 33.3 & \multicolumn{2}{c}{$T>6$} & $\times$ \\
 & plane & 5.96 & 1.45 & 0.003 & $\times$ & 5.10 & 1.40 & 0.003 & $\times$ & 27.8 & \multicolumn{2}{c}{$T>6$} & $\times$ & 23.0 & \multicolumn{2}{c}{$T>6$} & $\times$ \\
 & circle & 5.81 & 3.86 & 0.003 & $\times$ & 4.82 & 3.83 & 0.017 & $\times$ & 8.49 & 1.32 & 0.003 & $\times$ & 7.01 & 1.38 & 0.003 & $\times$ \\
 & circle, src. & 4.11 & 4.05 & 0.047$^\dagger$ & ($\times$) & 3.45 & 3.83 & 0.083$^\dagger$ & $\circ$ & 4.65 & 1.26 & 0.003 & $\times$ & 3.92 & 1.32 & 0.003 & $\times$ \\
\midrule
\multicolumn{18}{l}{\emph{GALPROP-based}}\\
bulges & \SgrA & 1.29 & 1.08 & 0.003 & $\times$ & 1.06 & 1.11 & 0.120 & $\circ$ & 1.63 & 1.07 & 0.003 & $\times$ & 1.32 & 1.06 & 0.003 & $\times$ \\
 & $1^\circ$ & 1.21 & 1.09 & 0.007 & $\times$ & 1.00 & 1.09 & 0.246 & $\circ$ & 1.48 & 1.06 & 0.003 & $\times$ & 1.20 & 1.08 & 0.007 & $\times$ \\
 & plane & 0.76 & \multicolumn{2}{c}{$T<1$} & $\circ$ & 0.65 & \multicolumn{2}{c}{$T<1$} & $\circ$ & 0.98 & \multicolumn{2}{c}{$T<1$} & $\circ$ & 0.80 & \multicolumn{2}{c}{$T<1$} & $\circ$ \\
 & circle & 0.50 & \multicolumn{2}{c}{$T<1$} & $\circ$ & 0.40 & \multicolumn{2}{c}{$T<1$} & $\circ$ & 0.63 & \multicolumn{2}{c}{$T<1$} & $\circ$ & 0.49 & \multicolumn{2}{c}{$T<1$} & $\circ$ \\
 & circle, src. & 0.47 & \multicolumn{2}{c}{$T<1$} & $\circ$ & 0.39 & \multicolumn{2}{c}{$T<1$} & $\circ$ & 0.59 & \multicolumn{2}{c}{$T<1$} & $\circ$ & 0.47 & \multicolumn{2}{c}{$T<1$} & $\circ$ \\[2pt]
boxy & \SgrA & 1.26 & 1.09 & 0.003 & $\times$ & 1.04 & 1.11 & 0.203 & $\circ$ & 1.48 & 1.06 & 0.003 & $\times$ & 1.22 & 1.09 & 0.003 & $\times$ \\
 & $1^\circ$ & 1.21 & 1.10 & 0.007 & $\times$ & 1.00 & 1.12 & 0.259 & $\circ$ & 1.48 & 1.05 & 0.003 & $\times$ & 1.20 & 1.05 & 0.003 & $\times$ \\
 & plane & 0.76 & \multicolumn{2}{c}{$T<1$} & $\circ$ & 0.65 & \multicolumn{2}{c}{$T<1$} & $\circ$ & 0.98 & \multicolumn{2}{c}{$T<1$} & $\circ$ & 0.80 & \multicolumn{2}{c}{$T<1$} & $\circ$ \\
 & circle & 0.50 & \multicolumn{2}{c}{$T<1$} & $\circ$ & 0.41 & \multicolumn{2}{c}{$T<1$} & $\circ$ & 0.63 & \multicolumn{2}{c}{$T<1$} & $\circ$ & 0.49 & \multicolumn{2}{c}{$T<1$} & $\circ$ \\
 & circle, src. & 0.47 & \multicolumn{2}{c}{$T<1$} & $\circ$ & 0.39 & \multicolumn{2}{c}{$T<1$} & $\circ$ & 0.59 & \multicolumn{2}{c}{$T<1$} & $\circ$ & 0.47 & \multicolumn{2}{c}{$T<1$} & $\circ$ \\[2pt]
sph. & \SgrA & 1.99 & 1.00 & 0.003 & $\times$ & 1.64 & 1.00 & 0.003 & $\times$ & 2.22 & 1.00 & 0.003 & $\times$ & 1.81 & 1.00 & 0.003 & $\times$ \\
 & $1^\circ$ & 1.70 & 1.12 & 0.003 & $\times$ & 1.40 & 1.14 & 0.003 & $\times$ & 2.01 & 1.08 & 0.003 & $\times$ & 1.63 & 1.09 & 0.003 & $\times$ \\
 & plane & 2.51 & 1.06$^{s}$ & 0.003 & $\times$ & 1.98 & 1.05$^{s}$ & 0.003 & $\times$ & 1.78 & 1.16$^{s}$ & 0.007 & $\times$ & 1.45 & 1.19$^{s}$ & 0.010 & $\times$ \\
 & circle & 1.23 & 1.51$^{s}$ & 0.146 & $\circ$ & 1.00 & \multicolumn{2}{c}{$T<1$} & $\circ$ & 1.10 & 1.67$^{s}$ & 0.449 & $\circ$ & 0.88 & \multicolumn{2}{c}{$T<1$} & $\circ$ \\
 & circle, src. & 1.89 & 1.85 & 0.049$^\dagger$ & ($\times$) & 1.52 & 1.99 & 0.126 & $\circ$ & 1.24 & 1.40 & 0.140 & $\circ$ & 1.01 & 1.29 & 0.296 & $\circ$ \\[2pt]
bulges + sph. & \SgrA & 1.97 & 1.08 & 0.003 & $\times$ & 1.62 & 1.15 & 0.003 & $\times$ & 2.31 & 1.05 & 0.003 & $\times$ & 1.87 & 1.06 & 0.003 & $\times$ \\
 & $1^\circ$ & 1.71 & 1.16 & 0.003 & $\times$ & 1.40 & 1.18 & 0.003 & $\times$ & 2.02 & 1.16 & 0.003 & $\times$ & 1.63 & 1.18 & 0.003 & $\times$ \\
 & plane & 2.51 & 1.06 & 0.003 & $\times$ & 1.98 & 1.05 & 0.003 & $\times$ & 1.78 & 1.16 & 0.007 & $\times$ & 1.45 & 1.19 & 0.010 & $\times$ \\
 & circle & 1.23 & 1.51 & 0.146 & $\circ$ & 1.00 & \multicolumn{2}{c}{$T<1$} & $\circ$ & 1.10 & 1.67 & 0.449 & $\circ$ & 0.88 & \multicolumn{2}{c}{$T<1$} & $\circ$ \\
 & circle, src. & 1.89 & 2.36 & 0.113 & $\circ$ & 1.52 & 1.85 & 0.146 & $\circ$ & 1.24 & 1.96 & 0.419 & $\circ$ & 1.01 & 1.84 & 0.701 & $\circ$ \\[2pt]
inpainted & \SgrA & 84.4 & \multicolumn{2}{c}{$T>6$} & $\times$ & 68.3 & \multicolumn{2}{c}{$T>6$} & $\times$ & 12.4 & \multicolumn{2}{c}{$T>6$} & $\times$ & 10.1 & \multicolumn{2}{c}{$T>6$} & $\times$ \\
 & $1^\circ$ & 74.1 & \multicolumn{2}{c}{$T>6$} & $\times$ & 60.1 & \multicolumn{2}{c}{$T>6$} & $\times$ & 109 & \multicolumn{2}{c}{$T>6$} & $\times$ & 88.1 & \multicolumn{2}{c}{$T>6$} & $\times$ \\
 & plane & 2.39 & 1.04 & 0.003 & $\times$ & 2.02 & 1.05 & 0.003 & $\times$ & 3.42 & 1.06 & 0.003 & $\times$ & 2.83 & 1.06 & 0.003 & $\times$ \\
 & circle & 1.94 & 1.24 & 0.003 & $\times$ & 1.64 & 1.60 & 0.046$^\dagger$ & ($\times$) & 2.38 & 1.35 & 0.003 & $\times$ & 1.98 & 1.33 & 0.003 & $\times$ \\
 & circle, src. & 1.50 & 1.47 & 0.045$^\dagger$ & ($\times$) & 1.26 & 1.54 & 0.133 & $\circ$ & 1.91 & 1.26 & 0.003 & $\times$ & 1.60 & 1.23 & 0.007 & $\times$ \\
\midrule
\multicolumn{18}{l}{\emph{\giem}}\\
bulges & \SgrA & 2.63 & 1.11 & 0.003 & $\times$ & 2.19 & 1.13 & 0.003 & $\times$ & 4.90 & 1.08 & 0.003 & $\times$ & 4.07 & 1.09 & 0.003 & $\times$ \\
 & $1^\circ$ & 3.24 & 1.12 & 0.003 & $\times$ & 2.77 & 1.16 & 0.003 & $\times$ & 6.05 & \multicolumn{2}{c}{$T>6$} & $\times$ & 5.03 & 1.10 & 0.003 & $\times$ \\
 & plane & 2.79 & 1.08 & 0.003 & $\times$ & 2.42 & 1.05 & 0.003 & $\times$ & 5.09 & 1.06 & 0.003 & $\times$ & 4.31 & 1.07 & 0.003 & $\times$ \\
 & circle & 4.51 & 1.54 & 0.003 & $\times$ & 3.58 & 1.78 & 0.003 & $\times$ & 5.04 & 1.35 & 0.003 & $\times$ & 4.02 & 1.46 & 0.003 & $\times$ \\
 & circle, src. & 3.79 & 1.33 & 0.003 & $\times$ & 3.07 & 1.56 & 0.003 & $\times$ & 3.70 & 1.20 & 0.003 & $\times$ & 3.02 & 1.26 & 0.003 & $\times$ \\[2pt]
boxy & \SgrA & 2.66 & 1.11$^{s}$ & 0.003 & $\times$ & 2.26 & 1.13$^{s}$ & 0.003 & $\times$ & 4.90 & 1.08$^{s}$ & 0.003 & $\times$ & 4.07 & 1.09$^{s}$ & 0.003 & $\times$ \\
 & $1^\circ$ & 3.24 & 1.12$^{s}$ & 0.003 & $\times$ & 2.77 & 1.16$^{s}$ & 0.003 & $\times$ & 6.05 & \multicolumn{2}{c}{$T>6$} & $\times$ & 5.03 & 1.10$^{s}$ & 0.003 & $\times$ \\
 & plane & 2.79 & 1.08$^{s}$ & 0.003 & $\times$ & 2.42 & 1.05$^{s}$ & 0.003 & $\times$ & 5.09 & 1.06$^{s}$ & 0.003 & $\times$ & 4.31 & 1.07$^{s}$ & 0.003 & $\times$ \\
 & circle & 4.51 & 1.54$^{s}$ & 0.003 & $\times$ & 3.58 & 1.78$^{s}$ & 0.003 & $\times$ & 5.04 & 1.35$^{s}$ & 0.003 & $\times$ & 4.02 & 1.46$^{s}$ & 0.003 & $\times$ \\
 & circle, src. & 3.79 & 1.33$^{s}$ & 0.003 & $\times$ & 3.07 & 1.56$^{s}$ & 0.003 & $\times$ & 3.70 & 1.20$^{s}$ & 0.003 & $\times$ & 3.02 & 1.26$^{s}$ & 0.003 & $\times$ \\[2pt]
sph. & \SgrA & 2.44 & 1.08 & 0.003 & $\times$ & 2.09 & 1.10 & 0.003 & $\times$ & 4.29 & 1.04 & 0.003 & $\times$ & 3.60 & 1.05 & 0.003 & $\times$ \\
 & $1^\circ$ & 3.11 & 1.13 & 0.003 & $\times$ & 2.66 & 1.13 & 0.003 & $\times$ & 5.56 & 1.09 & 0.003 & $\times$ & 4.63 & 1.08 & 0.003 & $\times$ \\
 & plane & 3.32 & 1.12 & 0.003 & $\times$ & 2.88 & 1.08 & 0.003 & $\times$ & 6.59 & \multicolumn{2}{c}{$T>6$} & $\times$ & 5.64 & 1.08 & 0.003 & $\times$ \\
 & circle & 4.31 & 1.74 & 0.003 & $\times$ & 3.44 & 1.90 & 0.007 & $\times$ & 4.97 & 1.61 & 0.003 & $\times$ & 3.98 & 1.81 & 0.003 & $\times$ \\
 & circle, src. & 6.47 & 3.34 & 0.003 & $\times$ & 5.24 & 3.20 & 0.003 & $\times$ & 5.69 & 2.36 & 0.003 & $\times$ & 4.73 & 1.93 & 0.003 & $\times$ \\[2pt]
bulges + sph. & \SgrA & 2.73 & 1.11 & 0.003 & $\times$ & 2.33 & 1.12 & 0.003 & $\times$ & 5.07 & 1.07 & 0.003 & $\times$ & 4.22 & 1.08 & 0.003 & $\times$ \\
 & $1^\circ$ & 3.24 & 1.14 & 0.003 & $\times$ & 2.77 & 1.15 & 0.003 & $\times$ & 6.07 & \multicolumn{2}{c}{$T>6$} & $\times$ & 5.04 & 1.12 & 0.003 & $\times$ \\
 & plane & 3.25 & 1.13 & 0.003 & $\times$ & 2.82 & 1.12 & 0.003 & $\times$ & 6.50 & \multicolumn{2}{c}{$T>6$} & $\times$ & 5.56 & 1.11 & 0.003 & $\times$ \\
 & circle & 6.23 & 2.87 & 0.003 & $\times$ & 4.94 & 3.03 & 0.003 & $\times$ & 7.76 & 2.71 & 0.003 & $\times$ & 6.17 & 3.08 & 0.003 & $\times$ \\
 & circle, src. & 7.27 & 3.65 & 0.003 & $\times$ & 5.89 & 3.52 & 0.003 & $\times$ & 6.89 & 2.58 & 0.003 & $\times$ & 5.69 & 2.51 & 0.003 & $\times$ \\[2pt]
inpainted & \SgrA & 137 & \multicolumn{2}{c}{$T>6$} & $\times$ & 114 & \multicolumn{2}{c}{$T>6$} & $\times$ & 208 & \multicolumn{2}{c}{$T>6$} & $\times$ & 174 & \multicolumn{2}{c}{$T>6$} & $\times$ \\
 & $1^\circ$ & 150 & \multicolumn{2}{c}{$T>6$} & $\times$ & 126 & \multicolumn{2}{c}{$T>6$} & $\times$ & 225 & \multicolumn{2}{c}{$T>6$} & $\times$ & 187 & \multicolumn{2}{c}{$T>6$} & $\times$ \\
 & plane & 82.3 & \multicolumn{2}{c}{$T>6$} & $\times$ & 69.4 & \multicolumn{2}{c}{$T>6$} & $\times$ & 127 & \multicolumn{2}{c}{$T>6$} & $\times$ & 106 & \multicolumn{2}{c}{$T>6$} & $\times$ \\
 & circle & 11.4 & 1.66 & 0.003 & $\times$ & 9.43 & 1.96 & 0.003 & $\times$ & 16.9 & 1.34 & 0.003 & $\times$ & 13.9 & 1.44 & 0.003 & $\times$ \\
 & circle, src. & 10.4 & 1.67 & 0.003 & $\times$ & 8.73 & 1.80 & 0.003 & $\times$ & 14.2 & 1.38 & 0.003 & $\times$ & 11.8 & 1.34 & 0.003 & $\times$ \\
\end{longtable}}

%% file: sections/app_further.tex
\section{Single energy bins, the test without the two lowest bins, and further descriptions}\label{app:further}

This appendix resolves \cref{fig:energies} into single energy bins, gives the full outcome of the test without the two lowest GC bins (\cref{sec:energies}), and reports the descriptions of the GC that were fitted with the benchmark models only (\cref{tab:allmodels}).

\subsection{Contribution of each energy bin to the stacked profile}\label{app:perbin}

\Cref{tab:apppb} gives the share of each of the \XFnbins\ GC bins in $S(1)$ (\cref{sec:energies}) for the fits and models of \cref{fig:energies}. In the ring-based fits that keep the plane, no single bin carries the exclusion with the channel spectrum: each of the six bins between \XFeLow\ and \XFeSix\,GeV contributes between \XFlowbinmin\ and \XFlowbinmax\ of $S(1)$, for both classes. The negative share of the band \XFeFifteen--\XFeThirtySeven\,GeV comes from its two upper bins, which contribute between \XFupexcmin\ and \XFupexcmax\ each. In the GALPROP-based fit with both bulges and \SgrA\ fitted, positive and negative contributions of the FIRE-2 model nearly cancel: every bin below \XFeSix\,GeV has a negative share (\XFgalFlowmin\ to \XFgalFlowmax), and the share of the highest bin is \XFgalFtop.

\input{sections/tab_app_perbin}

\subsection{The test without the two lowest Galactic Center bins}\label{app:restricted}

\Cref{tab:appres} gives, for the three classes and the \rhosq\ reference, the number of fits that exclude with the channel spectrum with and without the two GC bins below \XFeTwoOne\,GeV; \cref{sec:energies} describes the outcome. The two bins are left out of the stacked profile of the data and of every realization, and the rules of \cref{sec:stat} are applied with the thresholds obtained in this way. A class counted as excluded in the full test because its lowest tension exceeds 6 is excluded here if its tension without the two bins lies above every threshold of this test in its region, the largest of which is \SVresTcritmax\ in the $40^\circ$ box and \XFrestcircmax\ in the $10^\circ$ circle. Of the \XFncalres\ calibrated verdicts, \XFnnearres\ have a deciding $p$ within two sampling errors of 0.05 (\cref{sec:stat}), \XFnnearresex\ excluded and \XFnnearresnot\ not excluded; the classes with baryons account for \XFnnearresbar\ of them.\footnote{In up to \XDedgeresmax\ of the \XDedgeresN\ realizations of \XDedgeresn\ calibrations with $p\ge0.05$, the limit of this test lies at the end of the range of the refined profile (\cref{app:calib:refine}); $p$ stays above 0.05 in each of them when these realizations are removed.}

\input{sections/tab_app_restricted}

\subsection{Further descriptions of the Galactic Center}\label{app:moredesc}

Three further kinds of description were fitted with the five models of \cref{tab:bench}, without calibration: a stellar bar in place of the boxy bulge, with the bars of refs.~\cite{Freudenreich:1998} and~\cite{Dwek:1995}; no bulges and an NFW ($\gamma=1.0$) excess template; and the GALPROP-based fit in the $10^\circ$ circle with the plane kept. \Cref{tab:appmoredesc} compares their tensions with the channel spectrum with those of the matching description of \cref{tab:gcmodels}. With the bars the tensions change by factors between \XFbarratmin\ and \XFbarratmax, and none falls below \XFbarTmin; the log-likelihood of the fit without the signal is higher by \XFbardlmin\ to \XFbardlmax\ than with the boxy bulge. Without bulges and with an NFW template it changes by \XFnfwdlF\ with \SgrA\ fitted and by \XFnfwdlM\ with the inner $1^\circ$ masked; with \SgrA\ fitted the resonant benchmarks then reach $T=\XFnfwFmin$--$\XFnfwFmax$, and with the inner $1^\circ$ masked the tensions rise for Thelma and the cored halo and fall for m12w and the \rhosq\ reference. Keeping the plane in the $10^\circ$ circle raises the tensions from at most \XFcircrefmax\ to \XFcircTmin--\XFcircTmax. In these further descriptions the anchored spectrum lowers every tension of the resonant benchmarks, to no less than \XFmoreancmin, and the lowered spectrum lowers them further; all remain above one except m12w in the $10^\circ$ circle with the plane kept ($T=\XFmorelowbelow$).

The fit of \cref{sec:allmodels} without any template for the GC excess was made with three of the resonant benchmark models (the cored halo at $223.0\kms$ was not fitted) and the \rhosq\ reference. The direction in which its tension changes follows from the fit that includes the bulges. When the signal is added at $\lambda=1$ in that fit, the fitted counts of the boxy bulge, summed over the 13 bins, fall by \XNbaboxref\% for the \rhosq\ reference and by \XNbaboxmw\% for m12w; they rise by \XNbaboxcored\% for the cored halo at $253.3\kms$ and by \XNbaboxthelma\% for Thelma. In all four the sign of this response is the sign of the change of the tension when the bulges are removed. How strongly the signal resembles the bulges does not decide the sign. I measure the resemblance by the overlap $\langle s,b\rangle/\sqrt{\langle s,s\rangle\langle b,b\rangle}$ with $\langle x,y\rangle=\sum_k x_k y_k/\mu_k$, where the sum runs over the pixels of the bin 3.75--5.00\,GeV, $s$ is the map of the signal after the point-spread function, $b$ the sum of the boxy and nuclear bulge templates, and $\mu$ the counts expected from the ring-based fit with both bulges and \SgrA\ fitted. The overlap is \SOovlref\ for the \rhosq\ reference, \SOovlthelma\ for Thelma, and \SOovlcored\ for both the cored halo and m12w, whose tensions change in opposite directions.

\input{sections/tab_app_moredesc}

%% file: sections/tab_app_perbin.tex
\begin{table}[p]
\centering
\renewcommand{\arraystretch}{0.82}
{\scriptsize\setlength{\tabcolsep}{2.2pt}
\begin{tabular}{llrrrrrrrrrrrrr}
\toprule
 & $E$ [GeV] & 1.19 & 1.58 & 2.11 & 2.81 & 3.75 & 5.00 & 6.67 & 8.89 & 11.9 & 15.8 & 21.1 & 28.1 & 37.5 \\
 & & 1.58 & 2.11 & 2.81 & 3.75 & 5.00 & 6.67 & 8.89 & 11.9 & 15.8 & 21.1 & 28.1 & 37.5 & 158.1 \\
\midrule
\multicolumn{15}{l}{\emph{ring-based, both bulges, \SgrA\ fitted}}\\
\multicolumn{15}{l}{\quad FIRE-2: Thelma, $\vR=81.7\kms$, $W_TZ_T$ at 828\,GeV}\\
 & channel & 0.14 & 0.16 & 0.17 & 0.14 & 0.10 & 0.12 & $-$0.04 & 0.06 & 0.10 & $-$0.03 & $-$0.11 & $-$0.18 & 0.38 \\
 & anchored & -- & -- & 0.01 & 0.08 & 0.13 & 0.22 & $-$0.01 & 0.16 & 0.24 & 0.06 & $-$0.08 & $-$0.21 & 0.40 \\
 & lowered & -- & -- & 0.01 & 0.12 & 0.18 & 0.32 & $-$0.04 & 0.23 & 0.37 & 0.06 & $-$0.18 & $-$0.36 & 0.30 \\
\multicolumn{15}{l}{\quad analytic: cored, MWPotential2014, $\vR=253.3\kms$, $W_TZ_T$ at 684\,GeV}\\
 & channel & 0.15 & 0.16 & 0.18 & 0.15 & 0.13 & 0.12 & 0.01 & 0.07 & 0.10 & 0.02 & $-$0.08 & $-$0.12 & 0.12 \\
 & anchored & -- & -- & 0.01 & 0.10 & 0.19 & 0.21 & 0.07 & 0.15 & 0.22 & 0.12 & $-$0.06 & $-$0.13 & 0.13 \\
 & lowered & -- & -- & 0.01 & 0.12 & 0.23 & 0.26 & 0.07 & 0.18 & 0.27 & 0.13 & $-$0.12 & $-$0.19 & 0.05 \\
\midrule
\multicolumn{15}{l}{\emph{ring-based, both bulges, inner $1^\circ$ masked}}\\
\multicolumn{15}{l}{\quad FIRE-2: Thelma, $\vR=81.7\kms$, $W_TZ_T$ at 828\,GeV}\\
 & channel & 0.14 & 0.16 & 0.17 & 0.14 & 0.10 & 0.10 & $-$0.05 & 0.05 & 0.10 & $-$0.05 & $-$0.10 & $-$0.18 & 0.42 \\
 & anchored & -- & -- & 0.01 & 0.08 & 0.14 & 0.19 & $-$0.03 & 0.15 & 0.24 & 0.05 & $-$0.06 & $-$0.20 & 0.45 \\
 & lowered & -- & -- & 0.01 & 0.12 & 0.19 & 0.27 & $-$0.07 & 0.21 & 0.35 & 0.03 & $-$0.15 & $-$0.34 & 0.38 \\
\multicolumn{15}{l}{\quad analytic: cored, MWPotential2014, $\vR=253.3\kms$, $W_TZ_T$ at 684\,GeV}\\
 & channel & 0.14 & 0.16 & 0.18 & 0.15 & 0.14 & 0.11 & 0.01 & 0.06 & 0.10 & 0.01 & $-$0.07 & $-$0.11 & 0.14 \\
 & anchored & -- & -- & 0.01 & 0.10 & 0.20 & 0.20 & 0.06 & 0.15 & 0.22 & 0.10 & $-$0.06 & $-$0.13 & 0.16 \\
 & lowered & -- & -- & 0.01 & 0.12 & 0.25 & 0.24 & 0.06 & 0.18 & 0.27 & 0.10 & $-$0.11 & $-$0.19 & 0.08 \\
\midrule
\multicolumn{15}{l}{\emph{ring-based, both bulges, plane masked}}\\
\multicolumn{15}{l}{\quad FIRE-2: m12w, $\vR=51.5\kms$, $W_TZ_T$ at 641\,GeV}\\
 & channel & 0.10 & 0.10 & 0.15 & 0.09 & 0.09 & 0.04 & 0.05 & 0.11 & 0.17 & 0.04 & $-$0.04 & $-$0.12 & 0.22 \\
 & anchored & -- & -- & 0.01 & 0.05 & 0.11 & 0.07 & 0.11 & 0.21 & 0.30 & 0.12 & $-$0.04 & $-$0.14 & 0.18 \\
 & lowered & -- & -- & 0.01 & 0.05 & 0.13 & 0.08 & 0.13 & 0.26 & 0.37 & 0.14 & $-$0.08 & $-$0.20 & 0.11 \\
\multicolumn{15}{l}{\quad analytic: gNFW ($\gamma=1.0$), McMillan 2017, $\vR=51.5\kms$, $W_TZ_T$ at 641\,GeV}\\
 & channel & 0.05 & 0.05 & 0.07 & 0.04 & 0.05 & 0.03 & 0.04 & 0.08 & 0.13 & 0.05 & 0.08 & 0.00 & 0.34 \\
 & anchored & -- & -- & 0.00 & 0.02 & 0.06 & 0.05 & 0.07 & 0.13 & 0.19 & 0.13 & 0.14 & $-$0.01 & 0.23 \\
 & lowered & -- & -- & 0.00 & 0.02 & 0.07 & 0.06 & 0.07 & 0.16 & 0.25 & 0.14 & 0.14 & $-$0.04 & 0.14 \\
\midrule
\multicolumn{15}{l}{\emph{\giem, both bulges and spherical template, \SgrA\ fitted}}\\
\multicolumn{15}{l}{\quad FIRE-2: Thelma, $\vR=51.5\kms$, $t\bar t$ at 883\,GeV}\\
 & channel & $-$0.12 & $-$0.13 & $-$0.14 & $-$0.05 & $-$0.08 & 0.12 & 0.11 & 0.25 & 0.20 & 0.12 & 0.15 & 0.08 & 0.47 \\
 & anchored & -- & -- & 0.00 & $-$0.03 & $-$0.07 & 0.11 & 0.14 & 0.24 & 0.19 & 0.15 & 0.13 & 0.01 & 0.14 \\
 & lowered & -- & -- & $-$0.01 & $-$0.04 & $-$0.10 & 0.12 & 0.14 & 0.30 & 0.22 & 0.17 & 0.14 & $-$0.01 & 0.08 \\
\multicolumn{15}{l}{\quad analytic: cored, McMillan 2017, $\vR=51.5\kms$, $W_TZ_T$ at 641\,GeV}\\
 & channel & $-$0.03 & $-$0.04 & $-$0.04 & $-$0.01 & $-$0.02 & 0.06 & 0.09 & 0.15 & 0.14 & 0.11 & 0.13 & 0.09 & 0.36 \\
 & anchored & -- & -- & 0.00 & $-$0.01 & $-$0.02 & 0.07 & 0.11 & 0.17 & 0.16 & 0.14 & 0.13 & 0.05 & 0.20 \\
 & lowered & -- & -- & 0.00 & $-$0.01 & $-$0.03 & 0.07 & 0.11 & 0.19 & 0.18 & 0.16 & 0.15 & 0.04 & 0.15 \\
\midrule
\multicolumn{15}{l}{\emph{GALPROP-based, both bulges and spherical template, \SgrA\ fitted}}\\
\multicolumn{15}{l}{\quad FIRE-2: m12w, $\vR=51.5\kms$, $W^+W^-$ at 466\,GeV}\\
 & channel & $-$0.02 & $-$0.04 & $-$0.04 & $-$0.11 & $-$0.10 & $-$0.09 & 0.02 & $-$0.02 & 0.08 & 0.28 & 0.19 & 0.10 & 0.74 \\
 & anchored & -- & -- & 0.00 & $-$0.05 & $-$0.08 & $-$0.07 & 0.06 & 0.02 & 0.12 & 0.35 & 0.20 & 0.02 & 0.42 \\
 & lowered & -- & -- & 0.00 & $-$0.07 & $-$0.12 & $-$0.12 & 0.05 & $-$0.01 & 0.12 & 0.48 & 0.25 & 0.00 & 0.43 \\
\multicolumn{15}{l}{\quad analytic: cored, MWPotential2014, $\vR=253.3\kms$, $W_TZ_T$ at 684\,GeV}\\
 & channel & $-$0.01 & $-$0.02 & $-$0.02 & $-$0.06 & $-$0.06 & $-$0.04 & 0.03 & $-$0.01 & 0.07 & 0.19 & 0.15 & 0.09 & 0.71 \\
 & anchored & -- & -- & 0.00 & $-$0.04 & $-$0.06 & $-$0.03 & 0.05 & 0.01 & 0.10 & 0.26 & 0.18 & 0.04 & 0.48 \\
 & lowered & -- & -- & 0.00 & $-$0.05 & $-$0.09 & $-$0.06 & 0.05 & $-$0.02 & 0.11 & 0.35 & 0.21 & 0.02 & 0.48 \\
\midrule
\multicolumn{15}{l}{\emph{GALPROP-based, both bulges, \SgrA\ fitted}}\\
\multicolumn{15}{l}{\quad FIRE-2: m12w, $\vR=51.5\kms$, $W^+W^-$ at 466\,GeV}\\
 & channel & $-$0.66 & $-$0.78 & $-$0.83 & $-$0.76 & $-$0.59 & $-$0.57 & 0.01 & $-$0.19 & 0.18 & 0.55 & 0.89 & 0.76 & 2.99 \\
 & anchored & -- & -- & $-$0.01 & $-$0.17 & $-$0.24 & $-$0.24 & 0.05 & $-$0.06 & 0.12 & 0.38 & 0.40 & 0.09 & 0.68 \\
 & lowered & -- & -- & $-$0.02 & $-$0.34 & $-$0.52 & $-$0.58 & 0.06 & $-$0.20 & 0.16 & 0.70 & 0.73 & 0.06 & 0.96 \\
\multicolumn{15}{l}{\quad analytic: gNFW ($\gamma=1.0$), MWPotential2014, $\vR=243.2\kms$, $W_TZ_T$ at 684\,GeV}\\
 & channel & $-$0.14 & $-$0.18 & $-$0.22 & $-$0.20 & $-$0.18 & $-$0.18 & $-$0.08 & $-$0.07 & 0.13 & 0.17 & 0.39 & 0.37 & 1.19 \\
 & anchored & -- & -- & $-$0.01 & $-$0.08 & $-$0.13 & $-$0.14 & $-$0.06 & $-$0.04 & 0.15 & 0.23 & 0.34 & 0.16 & 0.58 \\
 & lowered & -- & -- & $-$0.01 & $-$0.13 & $-$0.22 & $-$0.25 & $-$0.12 & $-$0.11 & 0.18 & 0.33 & 0.50 & 0.19 & 0.63 \\
\bottomrule
\end{tabular}}
\caption{Share of each GC energy bin in $S(1)$, the stacked log-likelihood difference between the halo-fixed and the best-fit signal strength, for the fits and models of \cref{fig:energies}. The two header rows give the lower and upper edge of each bin. Each block is one fit, with substructured bubbles and the $40^\circ$ box; within it are the model of each class that is least excluded with the channel spectrum, and its shares with the channel, halo-anchored and lowered spectra. The anchored spectra carry no flux below \XFeTwoOne\,GeV (--). Negative shares belong to bins that are fitted better with the halo-fixed strength than with the best fit. The shares of each row add up to one.}
\label{tab:apppb}
\end{table}

%% file: sections/tab_app_restricted.tex
\begin{table}[t]
\centering
\footnotesize\setlength{\tabcolsep}{5pt}
\begin{tabular}{lccccc}
\toprule
 & \multicolumn{3}{c}{$40^\circ\times40^\circ$ box} & \multicolumn{2}{c}{$10^\circ$ circle} \\
\cmidrule(lr){2-4}\cmidrule(lr){5-6}
 & \SgrA & inner $1^\circ$ & plane & plane & plane and \\
 & fitted & masked & masked & masked & sources masked \\
\midrule
\multicolumn{6}{l}{\emph{FIRE-2}}\\
\quad ring-based & 5\,/\,5 & 5\,/\,5 & 5\,/\,5 & 5\,/\,2 & 0\,/\,0 \\
\quad GALPROP-based & 3\,/\,5 & 3\,/\,3 & 2\,/\,3 & 0\,/\,0 & 0\,/\,0 \\
\quad \giem & 5\,/\,5 & 5\,/\,5 & 5\,/\,5 & 5\,/\,5 & 5\,/\,5 \\
\addlinespace
\multicolumn{6}{l}{\emph{analytic}}\\
\quad ring-based & 5\,/\,5 & 5\,/\,5 & 5\,/\,5 & 5\,/\,3 & 1\,/\,1 \\
\quad GALPROP-based & 5\,/\,5 & 5\,/\,5 & 3\,/\,3 & 0\,/\,1 & 1\,/\,1 \\
\quad \giem & 5\,/\,5 & 5\,/\,5 & 5\,/\,5 & 5\,/\,5 & 5\,/\,5 \\
\addlinespace
\multicolumn{6}{l}{\emph{no baryons}}\\
\quad ring-based & 3\,/\,3 & 4\,/\,4 & 4\,/\,4 & 3\,/\,0 & 0\,/\,0 \\
\quad GALPROP-based & 1\,/\,0 & 0\,/\,0 & 0\,/\,2 & 0\,/\,0 & 0\,/\,0 \\
\quad \giem & 1\,/\,4 & 1\,/\,3 & 1\,/\,4 & 3\,/\,3 & 2\,/\,2 \\
\addlinespace
\multicolumn{6}{l}{\emph{\rhosq\ reference}}\\
\quad ring-based & 5\,/\,5 & 5\,/\,5 & 5\,/\,5 & 5\,/\,4 & 5\,/\,4 \\
\quad GALPROP-based & 5\,/\,5 & 5\,/\,5 & 3\,/\,3 & 1\,/\,1 & 1\,/\,1 \\
\quad \giem & 5\,/\,5 & 5\,/\,5 & 5\,/\,5 & 5\,/\,5 & 5\,/\,5 \\
\bottomrule
\end{tabular}
\caption{Number of fits, out of five in each column, that exclude each class with the channel spectrum when all GC bins are used (left of the slash) and without the two bins below \XFeTwoOne\,GeV (right). The five fits of a column are the five combinations of bubbles and excess templates of \cref{tab:gcmodels}.}
\label{tab:appres}
\end{table}

%% file: sections/tab_app_moredesc.tex
\begin{table}[t]
\centering
\footnotesize\setlength{\tabcolsep}{4pt}
\begin{tabular}{lrrrrrr}
\toprule
description & Thelma & m12w & cored, 253.3 & cored, 223.0 & \rhosq\ ref. & $\dlnL$ \\
\midrule
\multicolumn{7}{l}{\emph{ring-based, substructured bubbles, $40^\circ$ box, \SgrA\ fitted}}\\
\quad both bulges (\cref{tab:gcmodels}) & 2.45 & 2.85 & 5.74 & 6.24 & 4.40 & 0 \\
\quad bar of ref.~\cite{Freudenreich:1998} & 2.11 & 3.03 & 5.66 & 6.18 & 4.69 & $+$65 \\
\quad bar of ref.~\cite{Dwek:1995} & 1.94 & 1.55 & 3.38 & 3.75 & 2.83 & $+$66 \\
\quad no bulges, NFW template & 31.6 & 37.0 & 43.0 & 43.5 & 5.03 & $-$1{,}290 \\
\addlinespace
\multicolumn{7}{l}{\emph{ring-based, substructured bubbles, $40^\circ$ box, inner $1^\circ$ masked}}\\
\quad both bulges (\cref{tab:gcmodels}) & 2.61 & 3.04 & 6.81 & 7.22 & 37.7 & 0 \\
\quad bar of ref.~\cite{Freudenreich:1998} & 2.24 & 3.31 & 6.63 & 7.04 & 41.3 & $+$63 \\
\quad bar of ref.~\cite{Dwek:1995} & 1.80 & 1.73 & 3.66 & 3.96 & 19.8 & $+$107 \\
\quad no bulges, NFW template & 16.2 & 2.09 & 14.2 & 15.0 & 16.6 & $-$334 \\
\addlinespace
\multicolumn{7}{l}{\emph{GALPROP-based, substructured bubbles, both bulges, $10^\circ$ circle}}\\
\quad plane masked (\cref{tab:gcmodels}) & 0.53 & 0.54 & 0.61 & 0.63 & 0.83 & 0 \\
\quad plane kept & 12.3 & 1.16 & 2.98 & 3.78 & 1.73 & -- \\
\bottomrule
\end{tabular}
\caption{Tension $T$ of the benchmark models of \cref{tab:bench} with the channel spectrum in further descriptions of the GC emission, without calibration. Each block begins with the matching description of \cref{tab:gcmodels}. Bar: a stellar bar in place of the boxy bulge; NFW template: no bulges and an NFW ($\gamma=1.0$) excess template. Cored: the cored halo in MWPotential2014 at the $\vR$ given in \kms. $\dlnL$: log-likelihood of the fit without the resonant signal relative to the first row of the block, where the region is the same.}
\label{tab:appmoredesc}
\end{table}

%% file: sections/app_acceptance.tex
\section{Acceptance relative to the \texorpdfstring{$\rho^2$}{rho2} reference, and halos without baryons}\label{app:acceptance}

\subsection{Acceptance relative to the best fit of each foreground}\label{app:accrule}

The acceptance rule of \cref{sec:haloacc} compares each pair with the \rhosq\ reference of its foreground, that is, with velocity-independent annihilation in an NFW halo. It does not rank the accepted models, and it does not state that an accepted model is the best description of the halo.

\begin{table}[t]
\centering
\small\setlength{\tabcolsep}{4pt}
\input{sections/tab_app_acc_rules}
\caption{The acceptance rule of the paper compared with a rule relative to the best fit of each foreground. $d_{\max}$: largest $d$ of \cref{eq:d} over all scanned pairs, including $\vR<51\kms$, with the class and $\vR$ (in km\,s$^{-1}$) of that pair. $\delta$: $d$ of the best pair of the class with $\vR\ge51\kms$ minus $d_{\max}$. $N_4$: number of pairs of the class with $\vR\ge51\kms$ and $d\ge d_{\max}-4$.}
\label{tab:accrules}
\end{table}

\Cref{tab:accrules} compares this rule with one relative to the best fit of each foreground. In \XGnbestDMO\ foregrounds the best fit over all scanned pairs is a halo without baryons; in the baseline it is the FIRE-2 host \XGbasebesthost\ at $\vR=\XGbasebestvR\kms$, below the range used. A rule accepting only pairs within 4 of the best fit would accept no analytic halo with baryons, FIRE-2 halos only in the baseline (\XGniiFIREbase\ pairs), and \XGniiDMOmin\ to \XGniiDMOmax\ pairs without baryons in each foreground, so that the GC test would concern almost only the class without baryons.

In \XGnbestDMO\ foregrounds the halo data thus prefer some halos without baryons over every model with baryons. I do not use this preference to select models: it depends strongly on the foreground ($d_{\max}$ is at most \XGotherbestmax\ in the other foregrounds and \XGflatDMO\ with flat bubbles), it is not corrected for the number of models scanned, and the class without baryons serves only as a contrast to the classes that include the baryonic potential of the Milky Way (\cref{sec:kin}). Because a class is excluded only if all its accepted models are, a stricter acceptance rule could only add exclusions, never remove one.

\subsection{The models without baryons that decide the verdicts}\label{app:accdmo}

\begin{table}[t]
\centering
\small\setlength{\tabcolsep}{4pt}
\input{sections/tab_app_acc_dmo}
\caption{The models without baryons that decide the verdict in the fits in which this class is not excluded, with the channel spectrum, grouped by the halo foreground in which they are accepted. Profile: cored, NFW, or generalized NFW with inner slope $\gamma$. $\vR$ in km\,s$^{-1}$, $m_\chi$ in GeV. $A/A_{\max}$: rate parameter relative to its largest value allowed by the relic abundance (\cref{eq:A}). $Q$: ratio of \cref{eq:Q} for the $40^\circ$ box at \XGQbandlo--\XGQbandhi\,GeV, as in \cref{tab:bench}; \cref{tab:Q} gives the range of the class in the other regions. $d$ and $d-d_{\max}$: halo fit relative to the \rhosq\ reference and to the best fit of the foreground. Fits: number of GC fits decided by the model; interstellar: their interstellar-emission models (ring: ring-based; GALPROP: GALPROP-based).}
\label{tab:accdmo}
\end{table}

Halos without baryons are not excluded in \XGnnot\ of the \XGnfits\ fits with the channel spectrum (\cref{sec:verdicts}): \XGnnotbox\ with the $40^\circ$ box and \XGnnotcirc\ in the $10^\circ$ circle. In each of them one model decides the verdict: the least-excluded model if its tension is below one, otherwise the calibrated model with the largest $p$-value. \Cref{tab:accdmo} lists the \XGndec\ deciding models. Of these, \XGndecgluon\ annihilate to gluons at $\vR=\XGgvrmin$--$\XGgvrmax\kms$, where the centers of halos without baryons are much colder than $\vR$ and $Q$ is small (\cref{sec:Q}). The eighth, a cored halo at $\XGovr\kms$ with $Q=\XGoQ$, decides \XGon\ ring-based fits in the $10^\circ$ circle that contain the spherical template; its tensions of \XGoTmin--\XGoTmax\ there lie below thresholds of \XGoTcritmin--\XGoTcritmax\ ($p=\XGopmin$--$\XGopmax$).

The fits with substructured bubbles are decided by models accepted in the foreground with substructured bubbles, and the fits with the inpainted bubbles by models accepted in the flat-bubbles foreground. The former lie \XGsubbestmin--\XGsubbestmax\ below the best fit of their foreground and the latter \XGflatbestmin--\XGflatbestmax. The second range reflects the foreground more than the models: $d_{\max}=\XGflatDMO$ with flat bubbles (\cref{tab:accrules}), and these models have $d$ between \XGflatdmin\ and \XGflatdmax. The values of $d-d_{\max}$ are therefore not comparable between foregrounds.

\Cref{eq:A} is adequate for only part of these models (\cref{sec:kin}). The models of the flat-bubbles foreground, which decide \XGnfitsflat\ fits, have $A/A_{\max}=\XGflatafracmin$--$\XGflatafracmax$: the resonance sets their relic abundance, and \cref{eq:A} is only a rough substitute for a solution of the Boltzmann equation. In the two gluon models with $A/A_{\max}=\XGmidafracmin$--$\XGmidafracmax$, which decide \XGnmidafracfits\ fits, the resonance supplies that fraction of the rate at freeze-out, so that \cref{eq:A} is approximate for them as well, to a degree that I have not quantified. In the remaining \XGnlowafracmods\ models, which decide \XGnlowafracfits\ fits, $A/A_{\max}\le\XGlowafracmax$ and the resonance plays no role at freeze-out.

%% file: sections/tab_app_acc_rules.tex
\begin{tabular}{lrlrrrrrr}
\toprule
 & \multicolumn{2}{c}{best fit, all pairs} & \multicolumn{2}{c}{FIRE-2} & \multicolumn{2}{c}{analytic} & \multicolumn{2}{c}{no baryons} \\
\cmidrule(lr){2-3}\cmidrule(lr){4-5}\cmidrule(lr){6-7}\cmidrule(lr){8-9}
foreground & $d_{\max}$ & class, $\vR$ & $\delta$ & $N_4$ & $\delta$ & $N_4$ & $\delta$ & $N_4$ \\
\midrule
baseline & 40.7 & FIRE-2, 1 & $-$1.3 & 4 & $-$25.2 & 0 & $-$2.1 & 8 \\
\giem\ only & 48.7 & no baryons, 213 & $-$8.8 & 0 & $-$37.5 & 0 & 0 & 26 \\
flat bubbles & 397.8 & no baryons, 465 & $-$277.0 & 0 & $-$348.3 & 0 & 0 & 3 \\
no Loop~I & 90.4 & no baryons, 213 & $-$9.9 & 0 & $-$55.2 & 0 & 0 & 11 \\
substructured bubbles & 22.8 & no baryons, 485 & $-$12.6 & 0 & $-$10.3 & 0 & 0 & 3 \\
\bottomrule
\end{tabular}

%% file: sections/tab_app_acc_dmo.tex
\begin{tabular}{lrcrrrrrrl}
\toprule
profile & $\vR$ & channel & $m_\chi$ & $A/A_{\max}$ & $Q$ & $d$ & $d-d_{\max}$ & fits & interstellar \\
\midrule
\multicolumn{10}{l}{\emph{halo foreground: substructured bubbles}} \\
cored & 183 & $W_TZ_T$ & 641 & $<$0.01 & 0.68 & $-$3.1 & $-$25.9 & 3 & ring \\
NFW & 445 & $gg$ & 101 & 0.01 & 0.15 & $-$1.5 & $-$24.3 & 2 & ring \\
NFW & 506 & $gg$ & 60 & 0.40 & 0.14 & $+$4.5 & $-$18.3 & 8 & ring, GALPROP \\
cored & 506 & $gg$ & 60 & 0.41 & 0.16 & $+$12.7 & $-$10.1 & 26 & GALPROP, \giem \\
\midrule
\multicolumn{10}{l}{\emph{halo foreground: flat bubbles}} \\
$\gamma=1.4$ & 492 & $gg$ & 157 & 1.00 & 0.09 & $+$15.7 & $-$382.1 & 6 & ring, \giem \\
$\gamma=1.3$ & 502 & $gg$ & 60 & 0.98 & 0.12 & $+$50.3 & $-$347.5 & 1 & ring \\
NFW & 526 & $gg$ & 17 & 0.91 & 0.14 & $+$11.1 & $-$386.6 & 3 & GALPROP \\
cored & 526 & $gg$ & 17 & 0.91 & 0.16 & $+$14.0 & $-$383.7 & 3 & GALPROP, \giem \\
\bottomrule
\end{tabular}

%% file: sections/app_validation.tex
\section{Validation against published Galactic Center limits}\label{app:validation}

Ref.~\cite{Abazajian_2020} released, with its limits, the profile likelihood of the flux of a dark-matter template in each energy bin of its fit to the inner Galaxy. Reproducing them tests the parts of the GC fit that do not involve the resonant signal.

The published analysis uses \XHnyears\ years of Pass~8 \texttt{ULTRACLEANVETO} events with the \texttt{V2} instrument response functions and the 4FGL catalog~\cite{Abdollahi:2019}. Profiles are released for \XHnvariants\ variants of the interstellar emission, each with a generalized NFW (gNFW) template of inner slope $\gamma=\XHgamma$ and scale radius $r_s=\XHrs$\,kpc and with the cored profile of ref.~\cite{Read:2016} with core radius $r_c=\XHrc$\,kpc, and for the baseline variant also with other slopes.

I reproduce the limits on the same data, with the selection, pixels and bins of \cref{sec:gcdata} and the \texttt{V3} response functions. The background consists of the ring-based model, the inpainted bubbles, Loop~I, both bulges, the isotropic component and the 4FGL sources, of which the \XHnfloat\ brightest, the source at \SgrA\ among them, have one template each. This is the composition of the description with the ring-based model, inpainted bubbles, both bulges and \SgrA\ fitted in the $40^\circ$ box, with the same number of templates per bin, \XHntmpl. It is used because it is the description closest to the background of ref.~\cite{Abazajian_2020}; the choice implies nothing about which description fits the GC better. The fit is that of \cref{eq:mu,eq:like,eq:Sb} with $s_{bp}$ replaced by the dark-matter template of unit flux, so that $\lambda$ is the flux in the bin; the limit is where $S_b$ reaches 1.355 (\cref{sec:stat}), converted to $E^2\,dN/dE$ for a spectrum $\propto E^{-2}$ within the bin. The dark-matter templates are folded like the signals of the test, with the Sun at \XHRsun\,kpc from the GC in this comparison (8\,kpc in the test).

My gas maps~\cite{Pohl:2022} differ from the published ones, the first release of the 4FGL catalog used here lists \XHnsrc\ sources in the $40^\circ$ box against \XHpubnsrc\ in the published analysis, and I have no templates for the Sun and the Moon. I therefore compare my limit $U_b$ in bin $b$ with the range $[R_b^{\min},R_b^{\max}]$ of the released variants through the deviation factor $f_b=\max(U_b/R_b^{\max},\,R_b^{\min}/U_b,\,1)$, which is 1 inside the range; where only the baseline variant is released, $R_b^{\min}=R_b^{\max}$.

\begin{figure}[t]
\centering
\includegraphics{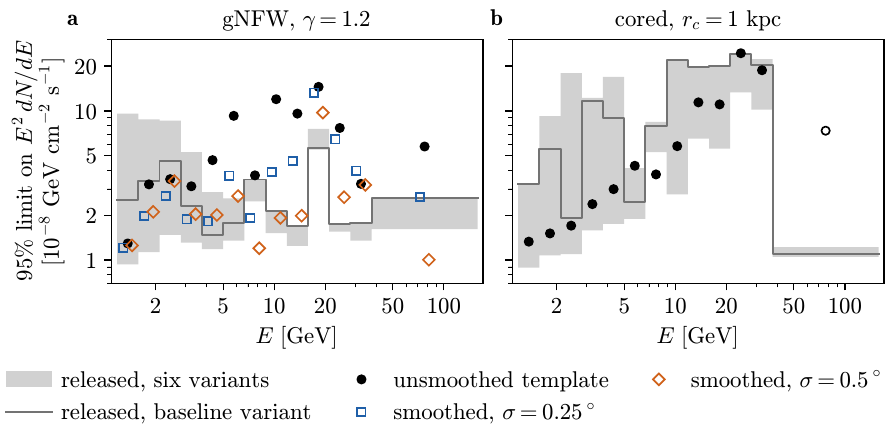}
\caption{Per-bin 95\% limits on the flux of a dark-matter template, as $E^2\,dN/dE$ integrated over the $40^\circ\times40^\circ$ box. Gray band: range of the limits released for \XHnvariants\ variants of the interstellar emission; gray line: baseline variant. Symbols: my limits for the unsmoothed template and, in panel a, for templates smoothed with a Gaussian of width $\sigma$. (a) gNFW profile with $\gamma=\XHgamma$; (b) cored profile, with the bin left out of the comparison as an open circle.}
\label{fig:validation}
\end{figure}

For the cored template the median of $f_b$ over \XHnbinsRead\ bins is \XHmedReadex\ and its 84th percentile \XHpReadex\ (\cref{fig:validation}b). The bin above \XHtopElo\,GeV is left out, because ref.~\cite{Abazajian_2020} found its cored limits there to be biased in tests with an injected signal. For the gNFW template with $\gamma=\XHgamma$ my limits lie within the released range up to \XHEinsideNFW\,GeV and are weaker above, by up to a factor \XHmaxNFWex\ (median of $f_b$ \XHmedNFWex, 84th percentile \XHpNFWex), and there the fit assigns a positive flux to the template, with a test statistic $2S_b(0)$ up to \XHtsmaxNFWex. From \XHEinsideNFW\,GeV upward the 68\% containment radius of the point-spread function is at most \XHsiga$^\circ$ (\cref{tab:app_psf}); an unsmoothed cusp then lies within it, and its template exchanges flux with the freely fitted source at \SgrA. Ref.~\cite{Abazajian_2020} also fits the normalizations of its \XHnfloat\ brightest sources in every energy bin, so the two analyses do not differ in this respect.

Smoothing the dark-matter template with a Gaussian of width $\sigma=\XHsiga^\circ$ or \XHsigb$^\circ$ before the folding brings the median and 84th percentile of $f_b$ to \XHmedNFWsa\ and \XHpNFWsa, or \XHmedNFWsb\ and \XHpNFWsb. With the larger width the remaining deviations are comparable to the spread of the released variants, whose largest and smallest limits in a bin differ by a median factor of \XHspreadNFW; with the smaller width they are larger. The slopes $\gamma=\XHgamlo$--\XHgamhi\ behave alike: with $\sigma=\XHsigb^\circ$ their unsmoothed limits exceed the smoothed ones by median factors of \XHratlo--\XHrathi. The released limits of a cusp thus correspond to a template with an effective resolution of a few tenths of a degree, which ref.~\cite{Abazajian_2020} does not state.

The comparison uses the likelihood, the profile scan and the construction of the templates of the GC test. The signal templates of the test, like the unsmoothed templates here, are not smoothed beyond the point-spread function. This choice gives cuspy templates weaker limits; \cref{app:validation:resolution} measures its effect on the tensions of the test. Not covered are the \XCyears\ years of data and the FL16Y catalog~\cite{FL16Y:2026} of the test, its removal of templates with zero normalization (\cref{sec:gcdata}), the other descriptions, and the stacked, calibrated statistic (\cref{sec:stat,app:calib}).

\subsection{Resolution of the signal map in the test}\label{app:validation:resolution}

I repeat the test, without calibration, for the \XHresNbench\ resonant benchmark models of \cref{tab:bench} and the \rhosq\ reference, with the channel spectrum, in fits with the $40^\circ$ box, after smoothing the signal map of each bin with a Gaussian of width $\sigma=\XHsiga^\circ$ or \XHsigb$^\circ$ and rescaling it to its unsmoothed counts (\cref{tab:valres}). The tensions of the resonant models change by at most \XHresBenchF\% with \SgrA\ fitted, \XHresBenchM\% with the inner degree masked and \XHresBenchPm\% with the plane masked. The \rhosq\ reference behaves like the cusp of the published comparison. With \SgrA\ fitted its tension rises under smoothing, by factors of \XHrefPFsa\ and \XHrefPFsb\ in the ring-based fit, because the unsmoothed cusp takes counts from the source at \SgrA: added at $\lambda=1$, it lowers the counts of that source in all \XHresNbins\ bins, whereas the map smoothed by \XHsiga$^\circ$ raises them in \XHsgraGain, and the cost of the signal, $-2\dlnL$ between $\lambda=1$ and $\lambda=0$ summed over bins, grows from \XHcostZero\ to \XHcostSiga. With the inner degree masked the reference changes by at most \XHrefMmax\%. Its tension with \SgrA\ fitted is thus the lowest of the three resolutions, by large factors under the ring-based model and \giem; with the inner degree masked it changes much less.

\input{sections/tab_app_validation_resolution}

%% file: sections/tab_app_validation_resolution.tex
\begin{table}[t]
\centering\small
\begin{tabular}{lcccc}
\toprule
 & \multicolumn{3}{c}{\rhosq\ reference} & resonant benchmarks\\
description & $T_0$ & $T_{\XHsiga^\circ}/T_0$ & $T_{\XHsigb^\circ}/T_0$ & largest change\\
\midrule
ring-based, \SgrA\ fitted & 4.40 & 4.29 & 7.23 & 1.9\%\\
GALPROP-based, \SgrA\ fitted & 1.76 & 1.08 & 1.10 & 0.4\%\\
\giem, \SgrA\ fitted & 38.31 & 2.14 & 2.24 & 0.5\%\\
ring-based, inner $1^\circ$ masked & 37.74 & 1.04 & 1.17 & 4.3\%\\
GALPROP-based, inner $1^\circ$ masked & 1.80 & 1.01 & 1.06 & 0.5\%\\
\giem, inner $1^\circ$ masked & 10.06 & 1.04 & 1.19 & 0.4\%\\
ring-based, plane masked & 4.96 & 0.99 & 0.96 & 10.3\%\\
\bottomrule
\end{tabular}
\caption{Dependence of the tension on the resolution of the signal map, in fits with the $40^\circ$ box, substructured bubbles and both bulges, without calibration; with the plane masked only the ring-based fit was repeated. $T_\sigma$ is the tension with the signal map smoothed by a Gaussian of width $\sigma$ before the folding and rescaled to its unsmoothed counts; $T_0$ is the tension of the \rhosq\ reference in the test. Last column: largest $|T_\sigma/T_0-1|$ of the \XHresNbench\ resonant benchmark models, for both widths.}
\label{tab:valres}
\end{table}